\documentclass[twocolumn]{aastex631}
\usepackage{amsmath, amssymb}
\usepackage{booktabs}
\usepackage{multirow}
\usepackage{xcolor}
\begin{document}
%\linenumbers

\title{ODIN: Stellar Populations in Lyman-$\alpha$ Emitters---A Composite Study across Environments and Redshifts}

\correspondingauthor{Eshwar Puvvada}
\email{epuvvada@purdue.edu} 

\author[0009-0006-2340-1845]{Eshwar Puvvada}
\affiliation{Department of Physics and Astronomy, Purdue University, 525 Northwestern Ave., West Lafayette, IN 47906, USA}

\author[0009-0008-1993-9794]{Zhuoran Gao}
\affiliation{Department of Physics and Astronomy, University of Delaware, Sharp Laboratory, Newark, DE 19716, USA}

\author[0000-0003-3004-9596]{Kyoung-Soo Lee}
\affiliation{Department of Physics and Astronomy, Purdue University, 525 Northwestern Ave., West Lafayette, IN 47906, USA}

\author[0000-0002-4928-4003]{Arjun Dey}
\affiliation{NSF NOIRLab, 950 N. Cherry Ave., Tucson, AZ 85719, USA}

\author[0000-0001-5999-7923]{Anand Raichoor}
\affiliation{Universit\'e Paris Cit\'e, CNRS, Astroparticule et Cosmologie, F-75013 Paris, France}
\affiliation{Lawrence Berkeley National Laboratory, 1 Cyclotron Road, Berkeley, CA 94720, USA}

\author[0000-0002-8925-9769]{Dustin Davis}
\affiliation{Department of Astronomy, The University of Texas at Austin, 2515 Speedway Boulevard, Austin, TX 78712, USA}

\author[0000-0002-9176-7252]{Vandana Ramakrishnan}
\affiliation{Department of Physics and Astronomy, Purdue University, 525 Northwestern Ave., West Lafayette, IN 47906, USA}

\author[0009-0008-3184-304X]{Ashley Ortiz}
\affiliation{Department of Physics and Astronomy, Purdue University, 525 Northwestern Ave., West Lafayette, IN 47906, USA}
\affiliation{Minnesota Institute for Astrophysics, University of Minnesota, Minneapolis, MN 55455, USA}

% Authors after the first eight (Puvvada ... Ortiz): ODIN and DESI co-authors in alphabetical order.
% DESI entries copied from DESI-2025-0714_author_list.tex (mkauthlist); A. Dey is listed in the main file.
\author{J.~Aguilar}
\affiliation{Lawrence Berkeley National Laboratory, 1 Cyclotron Road, Berkeley, CA 94720, USA}

\author[0000-0001-6098-7247]{S.~Ahlen}
\affiliation{Department of Physics, Boston University, 590 Commonwealth Avenue, Boston, MA 02215 USA}

\author[0000-0001-7600-5148]{E.~Armengaud}
\affiliation{IRFU, CEA, Universit\'{e} Paris-Saclay, F-91191 Gif-sur-Yvette, France}

\author[0000-0003-0570-785X]{Maria Celeste Artale} % #7
\affiliation{Universidad Andr\'es Bello, Facultad de Ciencias Exactas, Departamento de F\'{\i}sica y Astronom\'{\i}a, Instituto de Astrof\'{\i}sica, Fern\'andez Concha 700, Las Condes, Santiago RM, Chile}

\author[0000-0003-0467-5438]{F.~Beutler}
\affiliation{Institute for Astronomy, University of Edinburgh, Royal Observatory, Blackford Hill, Edinburgh EH9 3HJ, UK}

\author[0000-0001-9712-0006]{D.~Bianchi}
\affiliation{Dipartimento di Fisica ``Aldo Pontremoli'', Universit\`a degli Studi di Milano, Via Celoria 16, I-20133 Milano, Italy}
\affiliation{INAF-Osservatorio Astronomico di Brera, Via Brera 28, 20122 Milano, Italy}

\author{D.~Brooks}
\affiliation{Department of Physics \& Astronomy, University College London, Gower Street, London, WC1E 6BT, UK}

\author[0000-0003-3044-5150]{A.~Carnero Rosell}
\affiliation{Departamento de Astrof\'{\i}sica, Universidad de La Laguna (ULL), E-38206, La Laguna, Tenerife, Spain}
\affiliation{Instituto de Astrof\'{\i}sica de Canarias, C/ V\'{\i}a L\'{a}ctea, s/n, E-38205 La Laguna, Tenerife, Spain}

\author[0009-0005-4757-8285]{Cristian Castrejon} % #2
\affiliation{Department of Physics and Astronomy, Purdue University, 525 Northwestern Ave., West Lafayette, IN 47906, USA}

\author[0009-0000-9347-1933]{M. Candela Cerdosino}
\affiliation{Instituto de Astronom\'{\i}a Te\'orica y Experimental (IATE), CONICET--Universidad Nacional de C\'ordoba, C\'ordoba, Argentina}
\affiliation{Facultad de Matem\'atica, Astronom\'{\i}a, F\'{\i}sica y Computaci\'on (FaMAF), Universidad Nacional de C\'ordoba, C\'ordoba, Argentina}

\author[0000-0001-8996-4874]{E.~Chaussidon}
\affiliation{Lawrence Berkeley National Laboratory, 1 Cyclotron Road, Berkeley, CA 94720, USA}

\author[0000-0002-1328-0211]{Robin Ciardullo} % #11
\affiliation{Department of Astronomy \& Astrophysics, The Pennsylvania State University, University Park, PA 16802, USA}
\affiliation{Institute for Gravitation and the Cosmos, The Pennsylvania State University, University Park, PA 16802, USA}

\author{T.~Claybaugh}
\affiliation{Lawrence Berkeley National Laboratory, 1 Cyclotron Road, Berkeley, CA 94720, USA}

\author[0000-0002-2169-0595]{A.~Cuceu}
\affiliation{Lawrence Berkeley National Laboratory, 1 Cyclotron Road, Berkeley, CA 94720, USA}

\author[0000-0002-1769-1640]{A.~de la Macorra}
\affiliation{Instituto de F\'{\i}sica, Universidad Nacional Aut\'{o}noma de M\'{e}xico, Circuito de la Investigaci\'{o}n Cient\'{\i}fica, Ciudad Universitaria, Cd. de M\'{e}xico C.~P.~04510, M\'{e}xico}

\author[0000-0002-3033-7312]{A.~Font-Ribera}
\affiliation{Instituci\'{o} Catalana de Recerca i Estudis Avan\c{c}ats, Passeig de Llu\'{\i}s Companys, 23, 08010 Barcelona, Spain}
\affiliation{Institut de F\'{i}sica d’Altes Energies (IFAE), The Barcelona Institute of Science and Technology, Edifici Cn, Campus UAB, 08193 Bellaterra (Barcelona), Spain}

\author[0000-0002-2890-3725]{J.~E.~Forero-Romero}
\affiliation{Departamento de F\'isica, Universidad de los Andes, Cra. 1 No. 18A-10, Edificio Ip, CP 111711, Bogot\'a, Colombia}
\affiliation{Observatorio Astron\'omico, Universidad de los Andes, Cra. 1 No. 18A-10, Edificio H, CP 111711 Bogot\'a, Colombia}

\author[0000-0003-1530-8713]{Eric Gawiser} % #13
\affiliation{Department of Physics and Astronomy, Rutgers, the State University of New Jersey, Piscataway, NJ 08854, USA}

\author[0000-0001-9632-0815]{E.~Gazta\~{n}aga}
\affiliation{Institut d'Estudis Espacials de Catalunya (IEEC), c/ Esteve Terradas 1, Edifici RDIT, Campus PMT-UPC, 08860 Castelldefels, Spain}
\affiliation{Institute of Cosmology and Gravitation, University of Portsmouth, Dennis Sciama Building, Portsmouth, PO1 3FX, UK}
\affiliation{Institute of Space Sciences, ICE-CSIC, Campus UAB, Carrer de Can Magrans s/n, 08913 Bellaterra, Barcelona, Spain}

\author[0000-0003-3142-233X]{Satya~{Gontcho A Gontcho}}
\affiliation{University of Virginia, Department of Astronomy, Charlottesville, VA 22904, USA}

\author[0000-0001-6842-2371]{Caryl Gronwall} % #9
\affiliation{Department of Astronomy \& Astrophysics, The Pennsylvania State University, University Park, PA 16802, USA}
\affiliation{Institute for Gravitation and the Cosmos, The Pennsylvania State University, University Park, PA 16802, USA}

\author{G.~Gutierrez}
\affiliation{Fermi National Accelerator Laboratory, PO Box 500, Batavia, IL 60510, USA}

\author[0000-0001-9822-6793]{J.~Guy}
\affiliation{Lawrence Berkeley National Laboratory, 1 Cyclotron Road, Berkeley, CA 94720, USA}

\author[0000-0002-2312-3121]{B.~Hadzhiyska}
\affiliation{Institute of Astronomy, University of Cambridge, Madingley Road, Cambridge CB3 0HA, UK}
\affiliation{University of California, Berkeley, 110 Sproul Hall \#5800 Berkeley, CA 94720, USA}

\author[0000-0002-9136-9609]{H.~K.~Herrera-Alcantar}
\affiliation{Institut d'Astrophysique de Paris. 98 bis boulevard Arago. 75014 Paris, France}
\affiliation{Center for Cosmology and AstroParticle Physics, The Ohio State University, 191 West Woodruff Avenue, Columbus, OH 43210, USA}
\affiliation{Department of Astronomy, The Ohio State University, 4055 McPherson Laboratory, 140 W 18th Avenue, Columbus, OH 43210, USA}
\affiliation{IRFU, CEA, Universit\'{e} Paris-Saclay, F-91191 Gif-sur-Yvette, France}
\affiliation{The Ohio State University, Columbus, 43210 OH, USA}

\author[0000-0003-3428-7612]{Ho Seong Hwang}
\affiliation{Astronomy Program, Department of Physics and Astronomy, Seoul National University, 1 Gwanak-ro, Gwanak-gu, Seoul 08826, Republic of Korea}
\affiliation{SNU Astronomy Research Center, Seoul National University, 1 Gwanak-ro, Gwanak-gu, Seoul 08826, Republic of Korea}
\affiliation{Institute for Data Innovation in Science, Seoul National University, Seoul 08826, Republic of Korea}

\author[0000-0002-5652-8870]{T.~Karim}
\affiliation{Department of Astronomy \& Astrophysics, University of Toronto, Toronto, ON M5S 3H4, Canada}

\author{R.~Kehoe}
\affiliation{Department of Physics, Southern Methodist University, 3215 Daniel Avenue, Dallas, TX 75275, USA}

\author[0000-0002-8828-5463]{D.~Kirkby}
\affiliation{Department of Physics and Astronomy, University of California, Irvine, 92697, USA}

\author[0000-0001-6356-7424]{A.~Kremin}
\affiliation{Lawrence Berkeley National Laboratory, 1 Cyclotron Road, Berkeley, CA 94720, USA}

\author[0000-0003-1838-8528]{M.~Landriau}
\affiliation{Lawrence Berkeley National Laboratory, 1 Cyclotron Road, Berkeley, CA 94720, USA}

\author[0000-0002-6810-1778]{Jaehyun Lee}
\affiliation{Korea Astronomy and Space Science Institute, 776 Daedeokdae-ro, Yuseong-gu, Daejeon 34055, Republic of Korea}

\author[0000-0001-5342-8906]{Seong-Kook Lee}
\affiliation{SNU Astronomy Research Center, Seoul National University, 1 Gwanak-ro, Gwanak-gu, Seoul 08826, Republic of Korea}

\author[0000-0001-7178-8868]{L.~Le~Guillou}
\affiliation{Sorbonne Universit\'{e}, CNRS/IN2P3, Laboratoire de Physique Nucl\'{e}aire et de Hautes Energies (LPNHE), FR-75005 Paris, France}

\author[0000-0003-4962-8934]{M.~Manera}
\affiliation{Departament de F\'{i}sica, Serra H\'{u}nter, Universitat Aut\`{o}noma de Barcelona, 08193 Bellaterra (Barcelona), Spain}
\affiliation{Institut de F\'{i}sica d’Altes Energies (IFAE), The Barcelona Institute of Science and Technology, Edifici Cn, Campus UAB, 08193 Bellaterra (Barcelona), Spain}

\author[0000-0002-1125-7384]{A.~Meisner}
\affiliation{NSF NOIRLab, 950 N. Cherry Ave., Tucson, AZ 85719, USA}

\author[0000-0002-6610-4836]{R.~Miquel}
\affiliation{Instituci\'{o} Catalana de Recerca i Estudis Avan\c{c}ats, Passeig de Llu\'{\i}s Companys, 23, 08010 Barcelona, Spain}
\affiliation{Institut de F\'{i}sica d’Altes Energies (IFAE), The Barcelona Institute of Science and Technology, Edifici Cn, Campus UAB, 08193 Bellaterra (Barcelona), Spain}

\author[0000-0002-2733-4559]{J.~Moustakas}
\affiliation{Department of Physics and Astronomy, Siena University, 515 Loudon Road, Loudonville, NY 12211, USA}

\author[0000-0001-9070-3102]{S.~Nadathur}
\affiliation{Institute of Cosmology and Gravitation, University of Portsmouth, Dennis Sciama Building, Portsmouth, PO1 3FX, UK}

\author[0000-0001-9521-6397]{Changbom Park}
\affiliation{Korea Institute for Advanced Study, 85 Hoegi-ro, Dongdaemun-gu, Seoul 02455, Republic of Korea}

\author[0000-0002-0644-5727]{W.~J.~Percival}
\affiliation{Department of Physics and Astronomy, University of Waterloo, 200 University Ave W, Waterloo, ON N2L 3G1, Canada}
\affiliation{Perimeter Institute for Theoretical Physics, 31 Caroline St. North, Waterloo, ON N2L 2Y5, Canada}
\affiliation{Waterloo Centre for Astrophysics, University of Waterloo, 200 University Ave W, Waterloo, ON N2L 3G1, Canada}

\author[0000-0001-6979-0125]{I.~P\'erez-R\`afols}
\affiliation{Departament de F\'isica, EEBE, Universitat Polit\`ecnica de Catalunya, c/Eduard Maristany 10, 08930 Barcelona, Spain}

\author[0000-0001-7145-8674]{F.~Prada}
\affiliation{Instituto de Astrof\'{i}sica de Andaluc\'{i}a (CSIC), Glorieta de la Astronom\'{i}a, s/n, E-18008 Granada, Spain}

\author[0000-0002-3500-6635]{C.~Ravoux}
\affiliation{Universit\'{e} Clermont-Auvergne, CNRS, LPCA, 63000 Clermont-Ferrand, France}

\author{G.~Rossi}
\affiliation{Department of Physics and Astronomy, Sejong University, 209 Neungdong-ro, Gwangjin-gu, Seoul 05006, Republic of Korea}

\author[0000-0002-9646-8198]{E.~Sanchez}
\affiliation{CIEMAT, Avenida Complutense 40, E-28040 Madrid, Spain}

\author[0000-0002-0408-5633]{C.~Saulder}
\affiliation{Max Planck Institute for Extraterrestrial Physics, Gie\ss enbachstra\ss e 1, 85748 Garching, Germany}

\author{D.~Schlegel}
\affiliation{Lawrence Berkeley National Laboratory, 1 Cyclotron Road, Berkeley, CA 94720, USA}

\author[0000-0002-2949-2155]{M.~Siudek}
\affiliation{Institute of Space Sciences, ICE-CSIC, Campus UAB, Carrer de Can Magrans s/n, 08913 Bellaterra, Barcelona, Spain}
\affiliation{Instituto de Astrof\'{\i}sica de Canarias, C/ V\'{\i}a L\'{a}ctea, s/n, E-38205 La Laguna, Tenerife, Spain}

\author[0000-0002-4362-4070]{Hyunmi Song}
\affiliation{Department of Astronomy and Space Science, Chungnam National University, Daejeon 34134, Republic of Korea}

\author[0000-0003-1704-0781]{G.~Tarl\'{e}}
\affiliation{University of Michigan, 500 S. State Street, Ann Arbor, MI 48109, USA}

\author[0000-0001-6162-3023]{Paulina Troncoso Iribarren} % #15
\affiliation{Facultad de Ingenier\'{\i}a y Arquitectura, Universidad Central de Chile, Avenida Francisco de Aguirre 0405, 171-0614 La Serena, Coquimbo, Chile}

\author[0000-0001-9308-0449]{Ana Sof\'{\i}a M. Uzsoy}
\affiliation{Center for Astrophysics $|$ Harvard \& Smithsonian, 60 Garden St., Cambridge, MA 02138, USA}

\author{B.~A.~Weaver}
\affiliation{NSF NOIRLab, 950 N. Cherry Ave., Tucson, AZ 85719, USA}

\author[0000-0003-3078-2763]{Yujin Yang}
\affiliation{Korea Astronomy and Space Science Institute, 776 Daedeokdae-ro, Yuseong-gu, Daejeon 34055, Republic of Korea}

\begin{abstract}
We study the rest-frame ultraviolet spectra of $\approx$4,200 Ly$\alpha$-emitting galaxies (LAEs) at $z\approx2.4$ and 3.1. The sample, selected from the One-hundred-deg$^2$ DECam Imaging in Narrowbands (ODIN) survey and confirmed by the Dark Energy Spectroscopic Instrument, includes 252 LAEs in thirteen protoclusters. We stack the spectra to characterize how the average LAE properties vary with redshift and environment. The composites show nebular, photospheric, and stellar-wind features (including \ion{He}{2}~$\lambda1640$, \ion{C}{3}]~$\lambda\lambda1907,1909$, and \ion{C}{4}~$\lambda\lambda1548,1550$), interstellar absorption, and absorption blueward of Ly$\alpha$ by the intergalactic medium (IGM).
Compared with more UV-luminous $z\sim3$ Lyman-break galaxies, LAEs show stronger and narrower nebular lines.
FiCUS stellar-population fits favor young (3--15~Myr), metal-poor ($Z\sim0.1$--$0.3~Z_\odot$) populations. The nebular lines give a characteristic Ly$\alpha$ velocity offset of $\approx$210~km~s$^{-1}$, and the narrow \ion{C}{3}] doublet limits its galaxy-to-galaxy scatter to $\lesssim$150--200~km~s$^{-1}$.
At $z\approx3.1$, protocluster LAEs show deeper interstellar \ion{Si}{2}~$\lambda1260$ absorption, marginally higher Ly$\alpha$ equivalent widths ($\approx$27\%, $1.8\sigma$; consistent with earlier results from the same data), tentatively stronger Ly$\alpha$ forest absorption in the foreground IGM along their lines of sight, and younger FiCUS ages ($\approx$3--5 versus 7--13~Myr) than the full sample. These differences are weaker or absent at $z\approx2.4$, except for the deeper \ion{Si}{2} absorption. Large-scale environment may thus influence some observed properties of LAEs.
\end{abstract}


\section{Introduction}\label{sec:intro}

Galaxies are fundamental tracers of cosmic evolution, recording, in their structure and spectra, the imprint of the physical processes that shaped them \citep[e.g.,][]{Shapley2011, Conselice2014, MadauDickinson2014, SomervilleDave2015}. High-redshift star-forming galaxies, in particular, contain direct information about these processes in their rest-frame ultraviolet spectra: the ages and metallicities of their young stellar populations, the ionization state of their surrounding gas, and the strength of outflows driven by stellar and supernova feedback \citep{Steidel2016}. These same galaxies also trace the cosmic web in which they assemble hierarchically \citep{Bond1996,Springel2006}, and their properties are known to vary systematically with local environment, from the average field to the overdense protocluster regions marking the earliest stages of cluster assembly \citep{Steidel2005,Koyama2013, MadauDickinson2014, Overzier2016, Dey_Lee2016, Chiang2017}.

Among these high-redshift star-forming populations, Ly$\alpha$-emitting galaxies (LAEs) are particularly well suited to statistical studies: their number density is high enough to sample large-scale structure \citep{Steidel2000, Gronwall2007, Prescott2008}, and their discovery via narrow-band (NB) imaging simultaneously yields a precise redshift ($\Delta z\approx0.06$; \citealt{Gawiser2006, Lee23}). Their clustering is characterized by a modest linear bias of $b\approx1.7$--2.0 at $z\approx2.4$--3.1 \citep{White2024, Herrera2025}, or $b\approx1.8$--2.6 for samples selected with medium-band imaging \citep{Ebina2026, Ebina2025}, indicating that LAEs are hosted, on average, by comparatively low-mass dark matter halos, most of which contain a single LAE \citep{White2024, Cerdosino2026, Ebina2026, Ebina2025}. These properties have made LAEs a widely used tool for tracing large-scale structure, mapping filaments and protoclusters across cosmic time \citep{Prescott2008, Yamada2012, Dey_Lee2016, Higuchi2019, Gebhardt2021, Huang2022, Im2024, Ramakrishnan2023, Ramakrishnan2024, Ramakrishnan2025a, Andrews2025}.

Beyond their role as tracers of large-scale structure, spectroscopically confirmed LAEs provide insights into the physical conditions of these galaxies through their rest-frame ultraviolet (UV) spectra. Nebular emission lines such as \ion{He}{2}, \ion{C}{3}], and \ion{C}{4} trace the hardness of the ionizing radiation field and the youth of the underlying stellar population \citep{Steidel2016, Byler2018, Reddy2022MOSDEFLRIS}. Stellar wind features and interstellar absorption lines, in turn, record the mass-loss histories and outflow kinematics that link these galaxies to their surrounding gas \citep{Leitherer2001, Shapley2003}.

Despite their value as tracers of large-scale structure, individual LAEs are challenging to interpret: they can vary from one galaxy to the next in stellar population, dust content, and gas kinematics (see, e.g., the individual rest-UV spectra analyzed by \citealt{Topping2020Individual}, and the range of nebular attenuation curves among individual galaxies found by \citealt{Reddy2026AURORA}), and their continua are intrinsically faint, so key diagnostics of the stellar population and interstellar conditions, such as the continuum shape, nebular emission lines, and interstellar absorption features, are often too faint to measure in individual spectra \citep{Gronwall2007, Guaita2010, Ouchi2020}. Compounding this, Ly$\alpha$ is a resonantly scattered line, whose observed profile is shaped as much by the geometry, kinematics, and neutral hydrogen content of interstellar (ISM) and circumgalactic media (CGM) as by the intrinsic properties of the galaxy \citep{Verhamme2006, Kulas2012, Steidel2010, Blaizot2023}.

Spectral stacking overcomes these limitations by combining large numbers of individually noisy spectra into a single stack with a high signal-to-noise ratio (S/N) \citep{Shapley2003, Reddy2022MOSDEFLRIS, Reddy2023MOSDEFDensity, Davis23, RuhlmannKleider2024}. Stacking does not remove galaxy-to-galaxy differences, including those in Ly$\alpha$ radiative transfer, but averages over them: the composite recovers the features common to the stacked galaxies and represents a population average rather than any individual galaxy. Interpreting the composite in this way assumes that, for the features being studied, the stacked galaxies are drawn from a common population. Stacking can thus reveal weak emission and absorption features that would be otherwise undetectable, enabling a robust characterization of typical physical conditions of LAEs. Importantly, stacking large and well-defined subsamples makes it possible to trace how these average properties change across cosmic time and across environments, so that LAEs, which are too faint to study in detail one at a time, become a population-level probe of galaxy evolution at low luminosities.

Composite UV spectroscopy has long served as an important tool for characterizing the average physical properties of high redshift star forming galaxies, with stacks of Lyman-break galaxies (LBGs) and other star-forming galaxies revealing systematic trends in stellar populations, ISM kinematics, and nebular emission with UV luminosity, stellar mass, and cosmic epoch \citep{Shapley2003, Steidel2010, Reddy2016b, Steidel2016, Du2018, Cullen2019, Reddy2022MOSDEFLRIS, Chartab2024}. Large spectroscopic surveys such as the Hobby-Eberly Telescope Dark Energy Experiment (HETDEX) have since extended this approach to LAEs, yielding composite spectra of LAEs at $z=1.9$--3.5 \citep{Davis23}. 

Measuring how these average properties depend on environment, however, requires large spectroscopic samples of LAEs in both protocluster and field regions at the same redshift. Environmental studies of LAEs have typically focused on individual protoclusters with modest numbers of spectroscopic members \citep[e.g.,][]{Dey_Lee2016, Shi19}, while blind spectroscopic surveys such as HETDEX span $z\approx1.9$--3.5 without environmental selection \citep{Davis23}. The One-hundred-deg$^2$ DECam Imaging in Narrowbands (ODIN) survey \citep{Lee23} is well suited to this problem: its wide-field narrow-band imaging yields large LAE samples at three discrete redshifts, together with the surface-density maps needed to identify protoclusters within them \citep{Ramakrishnan2024, Ramakrishnan2025a}. Follow-up with the Dark Energy Spectroscopic Instrument (DESI; \citealt{DESI2016a, DESIDR1}), whose $\approx$5,000 robotically positioned fibers can target thousands of LAEs, makes it possible to confirm and stack ODIN LAEs in numbers large enough for such comparisons. Using these data, \citet{AnnaSofia2025} found that $z\approx3.1$ LAEs in overdense, protocluster regions are more luminous in Ly$\alpha$ than those elsewhere, whereas $z\approx2.4$ LAEs show no such enhancement.

In this paper, we combine ODIN narrow-band imaging with targeted DESI spectroscopy \citep{pinarski26} of LAEs at $z\sim2.4$ and $z\sim3.1$ in the COSMOS (both redshifts) and XMM-LSS ($z\sim2.4$ only) fields to construct stacks of rest-frame UV spectra spanning both cosmic epochs and environments. This paper is organized as follows; Section~\ref{sec:cluster_sample} describes the photometric and spectroscopic datasets and construction of our final LAE samples; Section~\ref{sec:environment_of_LAE} details our hybrid 2D/3D approach to identify protocluster membership; Section~\ref{sec:stacking} outlines the spectral stacking procedure; Section~\ref{sec:results} and Section~\ref{sec:Discussion} present our findings regarding Ly$\alpha$ emission, nebular emissions, stellar population, spectral fitting, velocity offsets and scatter, and Section~\ref{sec:con} summarizes our main findings and their implications.

Throughout this paper, we adopt a $\Lambda$CDM cosmology with $h = 0.7$, $\Omega_m = 0.27$, and $\Omega_\Lambda = 0.73$. All magnitudes are given in the AB system \citep{OkeGunn1983}.

\section{Data}\label{sec:cluster_sample}

\subsection{Photometric Imaging and Spectroscopic Follow-up}\label{subsec:photo}

The photometric data used in this study are drawn from the ODIN survey \citep{Lee23}, which has thus far obtained imaging across six extragalactic fields ($\approx$81~deg$^2$ in total) using custom-designed NB filters, $N419$, $N501$, and $N673$, to isolate Ly$\alpha$ emission from galaxies at $z\approx 2.4$, 3.1, and 4.5, respectively. The NB filter full-width-at-half-maximum corresponds to $\Delta z\approx 0.06$ for both $N419$ and $N501$. $N419$ and $N501$ lie within the $g$ band ($N419$ near its blue edge), and $N673$ within the $r$ band. The present analyses are limited to two of those fields, COSMOS \citep{Scoville2007} and XMM-LSS \citep{Pierre2004}, and to LAEs at $z\approx2.4$ and 3.1. The NB imaging depth ($5\sigma$, 2\arcsec) is $\approx$25.4--25.7~AB in both fields, which corresponds to the Ly$\alpha$ flux limits of $\approx (1\text{--}2) \times 10^{-17}$~erg~s$^{-1}$~cm$^{-2}$, assuming that the line flux dominates the NB measured flux density.

Spectroscopic follow-up was obtained with the Dark Energy Spectroscopic Instrument (DESI), a robotic, fiber-fed, multi-object spectrograph on the Mayall 4-m telescope at Kitt Peak National Observatory \citep{DESI2016b, DESI2022}. Its optical corrector delivers a $\approx$3.2$^\circ$-diameter field of view \citep{Miller2024}. Up to 5,000 robotically positioned fibers in the focal plane \citep{Silber2023, Poppett2024} carry light to ten three-arm spectrographs, which cover 3600--9800~\AA\ at a resolving power of $R\approx 2000$--5000 \citep{DESI2022}. DESI is designed primarily as a cosmology experiment \citep{DESI2016a}: its main survey of $\approx$14,000~deg$^2$ \citep{Schlafly2023} targets galaxies and quasars to measure the expansion and growth history of the universe. Its first public data release \citep{DESIDR1} is now available, and clustering analyses of the survey data have already constrained the dark-energy equation of state \citep{DESI2024VII, DESI2025II}.\footnote{\citet{DESI2022}, \citet{DESIDR1}, \citet{DESI2024VII}, and \citet{DESI2025II} are DESI Collaboration key papers.} The LAEs analyzed here, however, are not main-survey targets: they were selected from ODIN imaging as described below and observed in a dedicated DESI program. DESI also observed a small number of $N673$-selected LAEs at $z\approx4.5$ in COSMOS, but at this redshift \ion{C}{3}]~$\lambda\lambda1907,1909$ falls beyond the red limit of the spectrographs, taking away a crucial nebular line.

These targets were selected as narrow-band-excess sources in \texttt{Tractor}-based photometric catalogs \citep{Lang16}. A separate catalog was constructed for each narrow band, using that narrow-band image as the detection image, with forced model photometry on all broad-band imaging from the DESI Legacy Imaging Surveys ($grz$; \citealt{Dey19}) and the much deeper Hyper Suprime-Cam Subaru Strategic Program (HSC-SSP hereafter, $grizy$; \citealt{Aihara14}). The Legacy Surveys imaging is needed because the DESI field of view is slightly larger than the HSC-SSP (deep) coverage of the two fields. Candidates were selected with color and magnitude cuts that isolate narrow-band line emission at ${\rm S/N}\geq5$, using the excess relative to a single broad band ($g-N419$ or $g-N501$), bright-star masks, and a maximum radius of 1.9$^\circ$ from each field center \citep{pinarski26}.

These color criteria are more inclusive than those of the ODIN photometric LAE sample of \citet{Nicole24}, which is selected from \texttt{Source Extractor} \citep{SE96} photometry with the continuum interpolated between two broad bands, and whose minimum excess corresponds to a rest-frame EW of 20~\AA; the DESI targets could therefore extend to slightly lower EWs \citep{pinarski26}. The more inclusive DESI cut was a deliberate choice, made to test the success rate as a function of color. \citet{pinarski26} found that most DESI-confirmed LAEs missing from the ODIN catalog were excluded for technical reasons: they lie within conservative star masks, fall outside the HSC-SSP footprint, or narrowly miss the ODIN color cut, rather than being spurious. We therefore use the full DESI-ODIN spectroscopic sample: all DESI targets from the \texttt{Tractor}-based selection that satisfy the criteria in Section~\ref{subsec:LAE_selection}, whether or not they appear in the ODIN LAE catalog. The full details of source detection, photometry, target selection, and DESI observations will be presented in A. Dey et al. (in prep.).

\begin{table*}[ht!]
\centering
    \caption{Summary of ODIN-DESI Spectroscopy of LAEs and their active galactic nucleus (AGN) contaminants.
    }
    \label{tab:summary}
    \vspace{-0.15in}
    \begin{tabular}{lcccc}
    \hline
     & COSMOS $N419$ & COSMOS $N501$ & XMM-LSS $N419$ & Total \\
    \hline\hline
    Redshift range  & 2.41--2.48 & 3.09--3.16 & 2.41--2.48 & --\\
     \# of DESI sources (${\tt q}\geq 2.5$)     & 2,385 & 2,358 & 2,983 & 7,726  \\
     \# of LAEs satisfying the remaining criteria (Section~\ref{subsec:LAE_selection})            & 1,628 & 1,665 & 913 & 4,206 \\
    \hline
     \multicolumn{5}{c}{AGN Contamination} \\
     \hline
     X-ray (Chandra, XMM-SERVS)        & 4    & 5   & 2   & 11 \\
     IR (COSMOS2020; \citet{Donley2012} criteria)      & 8    & 12  & --  & 20 \\
     IR (ALLWISE; \citet{Stern2012} criteria)                  & 1    & 4   & --  & 5 \\
     IR (FENIKS-UDS; \citet{Donley2012} criteria)               & --   & --  & 1   & 1 \\
     Radio (VLA-COSMOS)           & --   & 1   & --  & 1 \\
    \hline
     \multicolumn{5}{c}{LAEs used in stacking after removal of known AGN} \\
    \hline
     Final stacked LAEs           & 1,615 & 1,643 & 910 & 4,168 \\
     \quad of which protocluster members & 57 & 151 & 44 & 252 \\
    \hline
    \end{tabular}
\end{table*}

The spectra were reduced with the DESI spectroscopic pipeline \citep{DESIpipeline}, which performs PSF-based spectral extraction, sky subtraction, and wavelength and flux calibration, and masks pixels affected by bright sky and telluric lines. The resulting wavelength calibration is accurate to better than 0.1~\AA, with a systematic error corresponding to 3~km~s$^{-1}$ (scatter of 0.8~km~s$^{-1}$).

To determine reliable redshifts and spectral classifications for all DESI-ODIN targets, we conducted a dedicated visual inspection campaign (hereafter, VI), described in detail by \citet{pinarski26} and A. Dey et al. (in prep.). Here we summarize the key elements. More than 40 inspectors were each assigned a randomly selected subset of the pipeline-processed spectra, which they examined with \texttt{Prospect}\footnote{\url{https://github.com/desihub/prospect}}, the interactive spectral viewer developed for DESI visual inspection \citep{Lan2023}. For each source, based on the examination of both spectroscopic and imaging data, the inspectors were asked to determine a redshift ($z$), a spectral type ({\tt spec\_type}: {\tt GALAXY}, {\tt AGN} for an active galactic nucleus (AGN), or {\tt STAR}), and a quality flag ({\tt q}) from 0 to 4: 0 for no flux or a bad spectrum; 1 for some continuum but no useful information; 2 for possible feature(s) with an uncertain redshift; 3 for one secure, prominent feature; and 4 for two or more secure features.

At the $\sim$2-4~hr depth of DESI exposures, an LAE spectrum shows only a single strong Ly$\alpha$ emission line with a characteristically asymmetric profile, so most LAEs are assigned at most {\tt q}=3 \citep{pinarski26}. Visual inspectors classify a source as {\tt AGN} if its spectrum shows either broad emission lines or narrow emission lines characteristic of AGN \citep{Ortiz2026}. This removes broad-line AGN and those narrow-line AGN whose lines are recognizable in individual spectra; narrow-line AGN with weaker lines may remain in the sample, and we test for their contribution to the stacks in Section~\ref{subsec:AGN}. A detailed breakdown of the ODIN LAE spectral classifications is given by \citet{pinarski26}.

Roughly one-third of all targets received three or more independent inspections, with the remainder evaluated by two experienced reviewers. The resulting assessments were then combined, yielding non-integer quality flags in the merged catalog. Any discrepancies were reconciled through additional checks until a consensus classification was reached. We refer to the resulting product as the VI redshift catalog throughout this work. Table~\ref{tab:summary} summarizes the final spectroscopic sample, grouped by redshift and field.

\subsection{The Final LAE Samples}\label{subsec:LAE_selection}
To identify sources to use for spectral stacking, we require that they satisfy all of the following criteria:
\begin{enumerate}
\item VI quality flag: ${\tt q} \geq 2.5$;
\item VI redshift: $2.41 \leq z \leq 2.48$ or $3.09 \leq z \leq 3.16$;
\item VI spectral type: {\tt spec\_type = GALAXY}
\end{enumerate}
Because the spectrum of a non-AGN LAE shows only Ly$\alpha$, ${\tt q}=3$ is the highest flag an LAE can receive (Section~\ref{subsec:photo}). Following \citet{pinarski26}, we therefore require ${\tt q}\geq2.5$, i.e., that at least half of the inspectors were confident in their assessment; the number of confirmed targets changes only by $\sim$130 between ${\tt q}\geq2.5$ and ${\tt q}\geq3$. The redshift range corresponds to the filter transmission of $N419$ and $N501$, respectively. This selection yields a high-purity sample of spectroscopically confirmed LAEs with robust redshift estimates. The numbers of LAEs satisfying these criteria are listed in Table~\ref{tab:summary}.

We further refine the LAE sample by removing potential AGN contaminants using multiwavelength catalogs available in the COSMOS and XMM-LSS fields. Throughout this process, we adopt a uniform 2\arcsec\ radius for cross-matching with all external catalogs. In COSMOS, we cross-match our LAEs with the Chandra Source Catalog (\citealt{Evans2024}; \dataset[doi:10.25574/csc2]{https://doi.org/10.25574/csc2}),\footnote{\url{https://cxc.harvard.edu/csc/}} the COSMOS2020 catalog  \citep{COSMOS20},
the VLA-COSMOS radio survey \citep{VLACOSMOS},
and the ALLWISE infrared survey (\citealt{Wright10}; \dataset[doi:10.26131/IRSA1]{https://doi.org/10.26131/IRSA1}). All sources with X-ray or radio counterparts are flagged as AGN\null. From the COSMOS2020 catalog, we use Spitzer/IRAC photometry and apply the \citet{Donley2012} mid-infrared color selection
to remove AGN exhibiting power-law SEDs at infrared wavelengths. Similarly, we apply the \citet{Stern2012} WISE AGN criterion to ALLWISE sources and remove those satisfying \(W1 - W2 \geq 0.8\).

For the XMM-LSS field, we follow an analogous strategy using the SERVS X-ray catalog \citep{Chen18}, 
the FENIKS-UDS survey \citep{Kumail24}, and the ALLWISE infrared survey \citep{Wright10}.

Table~\ref{tab:summary} summarizes the AGN identified from these ancillary datasets. We exclude these sources from all subsequent analyses. It is important to emphasize, however, that aside from the ALLWISE IR catalog, the ancillary data cover only limited subregions of our fields. For instance, both the {\it Chandra} and COSMOS2020 catalogs cover only the central 2~deg$^2$ of COSMOS. As a result, we cannot identify all AGN contaminants: LAEs without a counterpart are retained, so the limited coverage can leave AGN in the sample but does not remove LAEs from it. The listed AGN counts should therefore be regarded as lower limits to the total number of AGN contaminants. Using the mean surface density of identified AGN within regions covered by the ancillary datasets, and assuming this density is representative of the uncovered regions, we estimate that AGN still make up $\approx$5--6\% of the final LAE sample after all of these removals. The final number of LAEs in each sample is also given in Table~\ref{tab:summary}.

\section{Identifying Protocluster LAEs}\label{sec:environment_of_LAE}

Identifying protoclusters from photometric surveys typically relies on detecting statistically significant overdensities of galaxies projected on the sky \citep[e.g.,][]{Steidel1996, Shimasaku2003, Dey_Lee2016, Toshikawa2018, Harikane2019, Ramakrishnan2024}. While powerful, this two-dimensional approach (even when it involves narrow-band filters such as those employed by ODIN) is inherently limited: some fraction of galaxies within any projected overdensity will be foreground or background interlopers, since photometric selection alone cannot distinguish true spatial associations from line-of-sight coincidences. Spectroscopic follow-up resolves this ambiguity, but its completeness depends sensitively on the fraction of photometrically selected galaxies that receive the spectroscopic confirmation \citep[e.g.,][]{Steidel1998,Cucciati18, Lemaux2020, Ramakrishnan2026}. In practice, even wide-field spectroscopic surveys such as DESI provide only sparse and non-uniform sampling, so that 3D selection from spectroscopy alone is most sensitive to the most massive and prominent structures.

Within the ODIN survey, both approaches have been explored. \citet{Ramakrishnan2024} constructed LAE surface-density maps and identified protoclusters as contiguous regions with a minimum angular extent and a significant projected overdensity.\footnote{The 2D overdensity is defined as $\delta_{\mathrm{LAE}} \equiv \Sigma_{\mathrm{LAE}}/\overline{\Sigma}_{\mathrm{LAE}} - 1$, where $\overline{\Sigma}_{\mathrm{LAE}}$ is the mean surface density across the field.} Applying this method to the COSMOS and XMM-LSS fields, \citet{Ramakrishnan2025a} identified $\sim$150 candidate protoclusters. \citet{Ramakrishnan2026} and \citet{Ortiz2026} subsequently used extensive DESI and targeted spectroscopy to confirm eight of these as genuine 3D overdensities. \citet{Ortiz2026} reconstruct the 3D LAE distribution from DESI redshifts within regions preselected from 2D candidates and other tracers; using the same DESI data employed here, they recovered five of the 2D-selected ODIN protoclusters, a number set mainly by the sparse spectroscopic sampling and by their selection criteria, so the remaining candidates are untested in 3D rather than ruled out.
\begin{figure*}[t]
\centering
\includegraphics[width=0.8\textwidth]{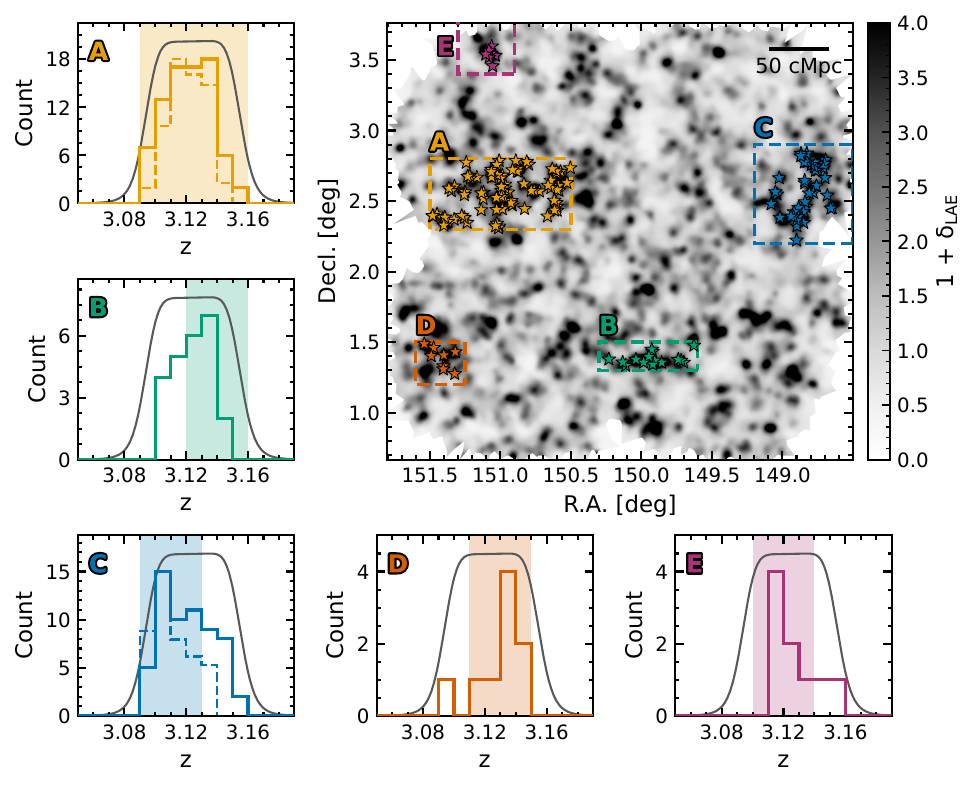}
\caption{
{\it Main panel:} Smoothed surface density of LAEs at $z\approx3.1$ in the COSMOS field, shown in grayscale as $1+\delta_{\rm LAE}$, where $\delta_{\rm LAE}\equiv\Sigma_{\rm LAE}/\overline{\Sigma}_{\rm LAE}-1$ is the projected overdensity (Section~\ref{sec:environment_of_LAE}); the map is smoothed with a Gaussian kernel of 5~cMpc FWHM (Section~\ref{sec:environment_of_LAE}). Overlaid are rectangles highlighting five protocluster regions identified in Section~\ref{sec:environment_of_LAE} and the member LAEs confirmed by DESI (stars). Side panels show the redshift distribution of each region. Only those in shaded regions are retained as member LAEs. The gray curve shows the $N501$ transmission curve. Dashed histograms in panels A and C show the redshift distribution of protocluster LAEs from more densely sampled follow-up spectroscopy using Keck and Gemini \citep{Ramakrishnan2026}. Only DESI-confirmed LAEs are included in the subsequent analyses.
}
\label{fig:N501_SDmap}
\end{figure*}

To mitigate these shortcomings, we adopt a hybrid strategy that combines 2D and 3D information. We begin by computing the 2D overdensity field of the full ODIN photometric LAE sample using Voronoi tessellation (VT; \citealt{MatsudaShima1984}; see also, e.g., \citealt{Marinoni2002, Cooper2005, Darvish15, Dey_Lee2016, Ramakrishnan2023}). VT estimates the local surface density from the area of each galaxy's Voronoi cell; it imposes no fixed smoothing scale and does not assume a particular structure shape \citep{Darvish15}. To suppress shot noise from the finite number of LAEs, we pixelize the VT density field and smooth the resulting map with a Gaussian kernel of 5~cMpc FWHM, as in \citet{Ramakrishnan2024}, shown in the main panel of Figure~\ref{fig:N501_SDmap}. The contiguous overdense regions are then identified using the \texttt{SEP} package \citep{Barbary2016}, a Python implementation of Source Extractor \citep{SE96}, applied to this smoothed map.

We adopt a detection threshold of $2.7\sigma$ and require each region to cover a contiguous area of at least 70.7~cMpc$^2$ ($\approx$19~arcmin$^2$ at $z\approx3.1$) above this threshold. These values are 10\% below the $3\sigma$ threshold and the 78.5~cMpc$^2$ minimum area adopted by \citet{Ramakrishnan2023} for their LAE density map; the slightly more inclusive cut improves the recovery of moderately extended and lower-contrast structures that appear physically connected to the denser regions in the 2D map. In terms of overdensity, every structure we select contains a contiguous region of at least 130~cMpc$^2$ with $\delta_{\rm LAE}>2.34$ at $z\approx3.1$ and $\delta_{\rm LAE}>2.07$ at $z\approx2.4$, 10\% below the thresholds of $\delta_{\rm LAE}>2.6$ and 2.3 used to select 2D protoclusters by \citet{Ramakrishnan2025a} and \citet{Ortiz2026}.

For each region satisfying these 2D criteria, we then refine its membership using DESI-confirmed LAEs. Because the surface-density map is built from photometric candidates, we retain only the spatial overdensities whose redshift distribution shows a clear peak containing at least three DESI-confirmed LAEs lying within $\Delta z\le0.01$ ($\approx$10--13~cMpc along the line of sight). Where the distribution is bimodal in redshift (Figure~\ref{fig:N501_SDmap}), we adopt the more populated peak as the primary peak and define the membership window, by eye, as the redshift interval spanning it (shaded regions in the redshift histograms of Figure~\ref{fig:N501_SDmap}); only LAEs within this window are retained as members. This peak criterion favors structures that are compact along the line of sight: systems elongated in redshift produce broad or multi-peaked distributions and can fail it, so our sample may be incomplete for such structures. We make one exception for COSMOS-z3.1-A, which \citet{Ramakrishnan2026} have shown to be a proto-supercluster candidate comprising ten distinct density peaks spanning a broad range in angle and redshift, and whose complex redshift distribution does not reduce to a single dominant peak. Five protoclusters in the COSMOS/\textit{N501} field satisfy these criteria and are marked with colored boxes in Figure~\ref{fig:N501_SDmap}, labeled A through E.

Our procedure recovers all three structures previously confirmed by \citet{Ramakrishnan2026} and \citet{Ortiz2026}, and identifies two additional systems, COSMOS-z3.1-D and E. COSMOS-z3.1-D is also recovered by the method of \citet{Ortiz2026}, although it is not presented in that work, while COSMOS-z3.1-E contains only a single 2D-selected candidate and so lies outside the regions that \citet{Ortiz2026} reconstructed in 3D. For COSMOS-z3.1-A and C - which have dedicated follow-up spectroscopy from Keck and Gemini, respectively \citep{Ramakrishnan2026} - the Keck and Gemini observations provide denser spatial sampling and independently confirm these structures; it is therefore reassuring that the redshift distributions inferred from DESI alone are mutually consistent with those from the Keck and Gemini programs, shown as dashed histograms in Figure~\ref{fig:N501_SDmap}. We note that only DESI data are used throughout this work; the Keck and Gemini datasets are presented in \citet{Ramakrishnan2026}. Analogous surface-density maps and redshift distributions for the z$\sim$2.4 COSMOS and XMM-LSS samples are provided in Appendix~\ref{appendix:the_other_density_maps}, including a comparison with the structures identified by \citet{Ortiz2026}.

We further validate our selection against a fully three-dimensional segmentation method (Appendix~\ref{appendix:3Dmethod}), finding that $\sim$90\% of LAEs selected via the hybrid approach are also recovered in 3D, confirming that both methods trace the same underlying structures. Applying our selection to all three samples in Table~\ref{tab:summary}, we identify 13 protoclusters, five at $z\approx3.1$ and eight at $z\approx2.4$ (four each in COSMOS and XMM-LSS), comprising 252 DESI-confirmed LAEs (151 and 101, respectively), which form the basis of all subsequent analysis.

\begin{figure*}[htbp]
\centering
\includegraphics[width=0.8\textwidth]{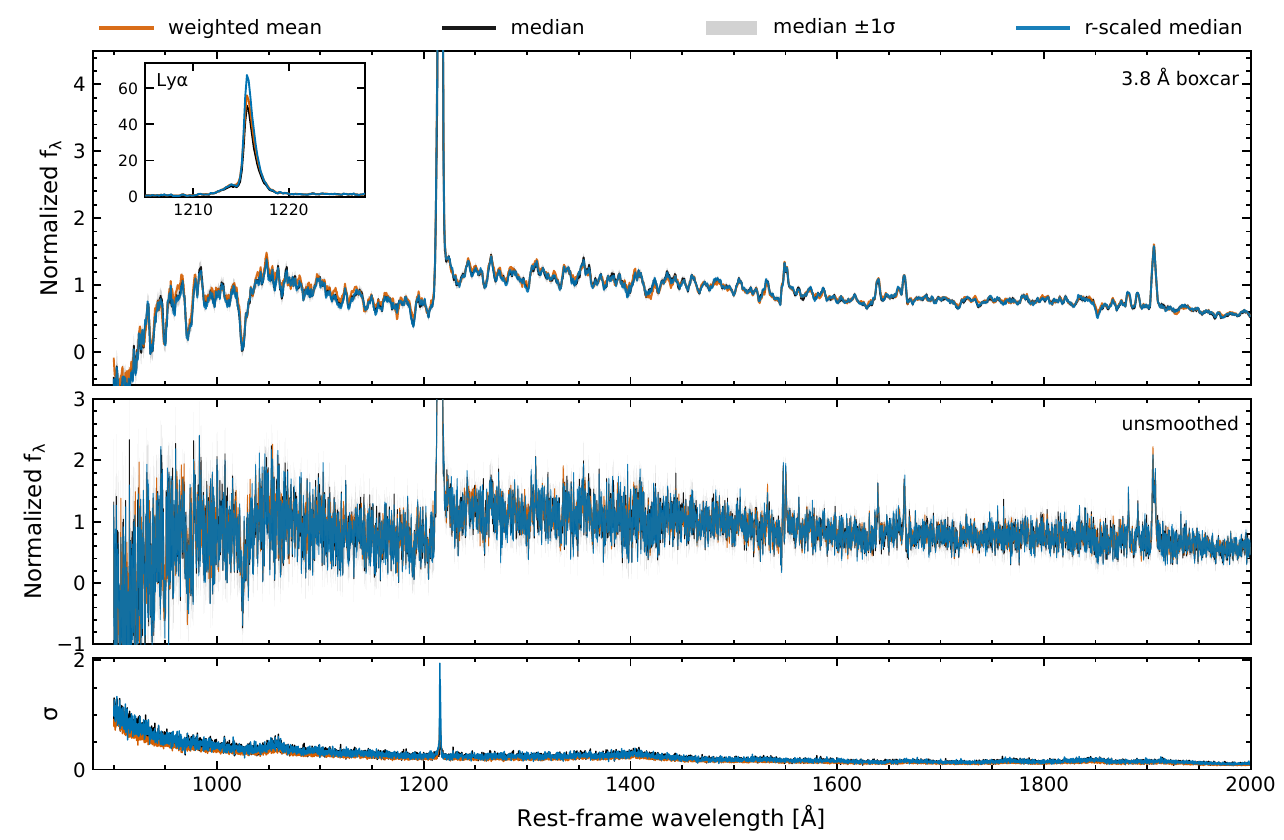}
\caption{Three stacked spectra are constructed for the full $z \approx 3.1$ sample ($\langle z\rangle=3.12$) using the method described in Section~\ref{sec:stacking}: i) the inverse-variance-weighted mean (orange); ii) the unweighted median (black); and iii) the scaled median (blue), in which each spectrum is scaled to the sample-median $r$-band flux before the median is taken. Each composite is normalized by its mean flux density at $1450\,{\rm \AA}<\lambda_{\rm rest}<1500\,{\rm \AA}$; all three show similar spectral features. The top panel shows the stacks smoothed with a 3.8~\AA\ boxcar, as in Figures~\ref{fig:ODIN_stacks} and \ref{fig:ODIN_proto_stacks}, with the full Ly$\alpha$ profile unsmoothed in the inset; the middle panel shows them unsmoothed (0.18~\AA\ bins). The gray bands are the $1\sigma$ bootstrap uncertainty of the median stack, and the bottom panel shows the bootstrap uncertainty ($\sigma$) of each unsmoothed stack (200 galaxy bootstrap draws, the same for all three stacks).}
\label{fig:normalize_comparison}
\end{figure*}

\section{Constructing the Stacked Rest-Frame UV Spectrum}\label{sec:stacking}

As outlined in Section~\ref{sec:intro}, stacking recovers the average spectral features of sources too faint to study individually, an approach used for high-redshift galaxies \citep[e.g.,][]{Shapley2003, Berry2012, R16, Reddy2022MOSDEFLRIS, Davis23, RuhlmannKleider2024, AnnaSofia2025} and in other contexts such as quasar spectroscopy \citep{Stanley2019} and protoplanetary disks \citep{Yen2016}. In our analysis, we assume the VI redshift -- derived based on the observed Ly$\alpha$ peak -- to be the galaxy's redshift, because the nebular lines are too faint to give systemic redshifts for individual spectra. We discuss the average velocity offset of the Ly$\alpha$ line relative to systemic in Section~\ref{subsec:v_offset} and, using systemic redshifts estimated for each galaxy from its Ly$\alpha$ profile, in Section~\ref{subsec:zELDA}.

For each of the 3,916 field LAEs and 252 protocluster LAEs, we linearly interpolate both the flux and inverse variance spectra onto a common rest-frame wavelength grid spanning 800-3400~\AA\ with a uniform bin width of $\Delta\lambda = 0.18$\,\AA\null. This choice ensures that the sampling remains coarser than the maximum reported systematic uncertainty in DESI's wavelength calibration ($\lesssim$0.1~\AA, i.e., $\approx$5--7~km~s$^{-1}$ at the observed wavelengths of our lines; \citealt{DESIpipeline}), thereby avoiding oversampling while preserving calibration fidelity. For subsequent analyses, we restrict the usable wavelength range to $900\,{\rm \AA}<\lambda_{\rm rest}<2000\,{\rm \AA}$ for the $z\approx 3.1$ sample and $1100\,{\rm \AA}<\lambda_{\rm rest}<2000\,{\rm \AA}$ for the $z\approx 2.4$ sample. Every LAE covers $880\,{\rm \AA}<\lambda_{\rm rest}<2356\,{\rm \AA}$ at $z\approx3.1$ and $1056\,{\rm \AA}<\lambda_{\rm rest}<2816\,{\rm \AA}$ at $z\approx2.4$, so the blue limits lie just redward of the bluest wavelength that every LAE covers; we adopt a common red limit for both samples within their overlap and place it at 2000~\AA, just redward of \ion{C}{3}]~$\lambda\lambda1907,1909$, because the only lines between \ion{C}{3}] and 2356~\AA, the weak [\ion{O}{3}]~$\lambda2321$ and \ion{C}{2}]~$\lambda\lambda2324,2325$, are not analyzed here. Pixels outside these windows, and pixels masked by the DESI pipeline (which carry zero inverse variance), are set to NaN and ignored when each wavelength bin of the stack is computed, so that each bin uses only the galaxies with valid data at that wavelength.

Using the de-redshifted spectra, we construct a 3D datacube for each redshift sample separately, in which all galaxies are aligned in rest-frame wavelength space. The final stacked spectrum is computed pixel by pixel (i.e., in each 0.18~\AA\ wavelength bin) as the inverse-variance-weighted mean flux, using the per-pixel inverse variance of each spectrum. Because each spectrum is interpolated onto a common rest-frame grid, the effective sampling (i.e., bin width in \AA) differs from that in the observed frame: de-redshifting shrinks the native bin widths by a factor of $1+z$. To preserve the observed noise, we apply a sampling correction factor to the inverse variance of each spectrum. This factor is defined as the ratio of the median rest-frame bin width to the median observed-frame bin width and accounts for the fact that narrower bins contain proportionally less flux and therefore exhibit higher noise per pixel. Incorporating this correction ensures that inverse-variance weights remain properly scaled when stacking spectra from galaxies spanning a range of redshift values.

Inverse-variance weighting naturally gives greater weight to brighter, higher-S/N sources and down-weights fainter ones, which can introduce biases in the resulting composite spectrum. To assess the magnitude of this effect, we construct two additional stacks for comparison. First, we scale each galaxy's spectrum by $\tilde{f}_r/f_{r,i}$, where $f_{r,i}$ is its HSC-SSP $r$-band flux in a 2\arcsec-diameter aperture from the ODIN source catalog \citep{Nicole24}, comparable to the 1.5\arcsec\ DESI fibers, and $\tilde{f}_r$ is the sample median; the scaling is linear in flux, equals unity at the median, and brings the continua of brighter and fainter sources to a common level. At $z\approx2.4$ and 3.1, the $r$ band samples the rest-frame UV continuum near 1800 and 1500~\AA, respectively. LAEs that are undetected in $r$ (fainter than 29~mag in this aperture, including those with zero or negative flux) or absent from the ODIN catalog are excluded from this stack. We then compute the median of these rescaled spectra, following the ``scaled median'' approach of \citet{Vargas2014} and \citet{Nicole24}. Second, we compute a simple median stack using the unscaled spectra.

Figure~\ref{fig:normalize_comparison} shows all three stacks for the $z\approx 3.1$ sample. For this comparison, each composite is normalized by its mean flux density at $1450\,{\rm \AA}<\lambda_{\rm rest}<1500\,{\rm \AA}$, where no strong emission or absorption features are present; individual spectra are not continuum-normalized before stacking. The three composites show broadly similar continuum shapes and line features. We therefore adopt the inverse-variance-weighted stacks for all subsequent analyses. To test whether the weighting biases the line measurements, we also built the unweighted mean and the two median stacks from the same 200 bootstrap draws of each sample. Relative to the adopted stacks, the unweighted mean changes the Ly$\alpha$ EW (Section~\ref{subsec:Ly_EW}) by $+3$ and $+5$~\AA\ at $z\approx3.1$ and 2.4, and the two median stacks change it by $-14$ to $+9$~\AA\ and $-6$ to $+9$~\AA, respectively, at most $\approx$1.5 times its statistical uncertainty (Table~\ref{tab:ew_offsets}). The \ion{C}{3}] EWs of the four estimators agree to within $\approx$1.5 times their bootstrap uncertainties, and the protocluster-to-full ratio of the Ly$\alpha$ EWs is 1.1--1.3 at both redshifts for every estimator.

\begin{figure*}[htbp]
\centering
\begin{tabular}{c}
    \includegraphics[width=0.8\textwidth]{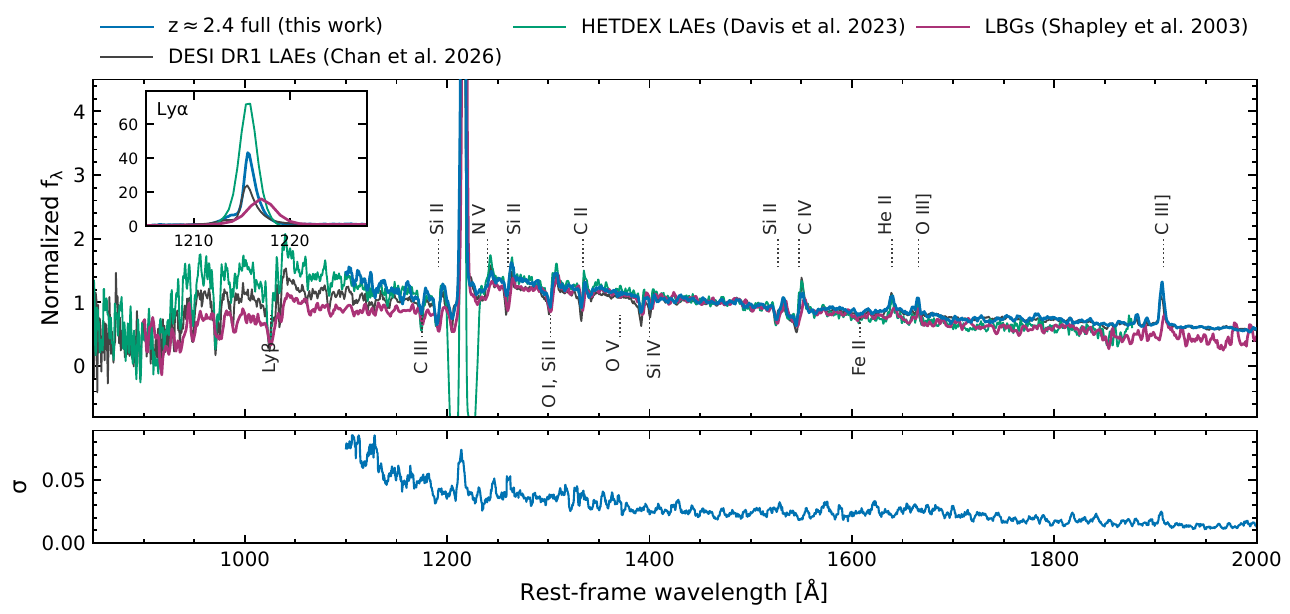} \\
    \includegraphics[width=0.8\textwidth]{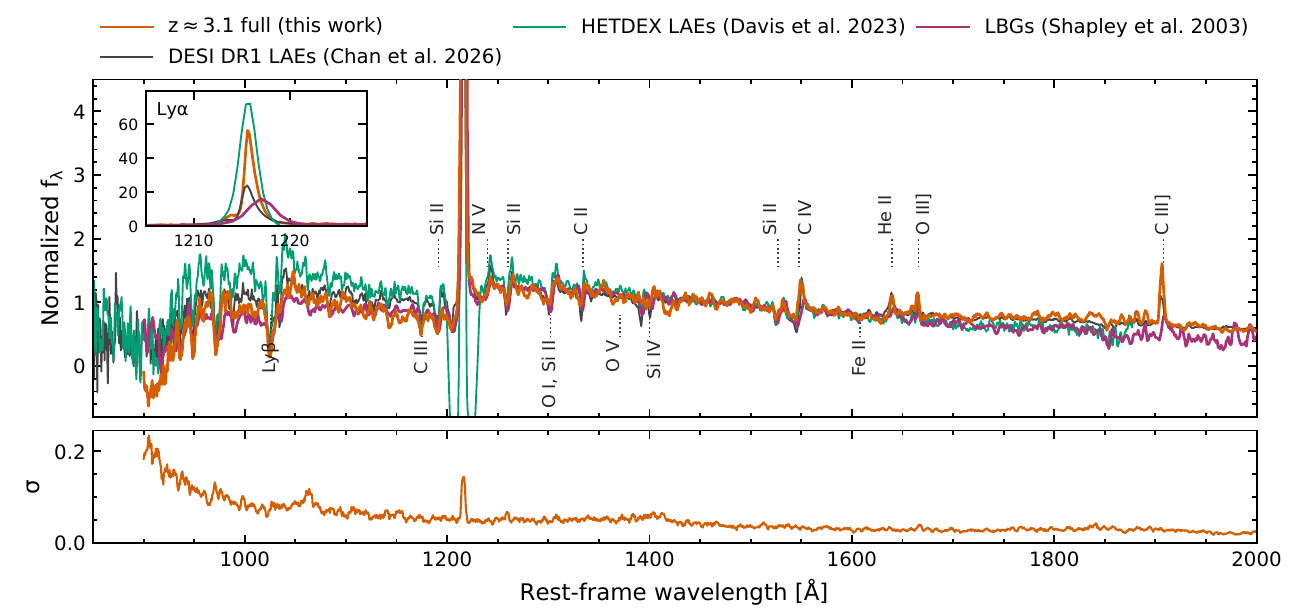}
\end{tabular}
\caption{The average rest-frame UV spectra of ODIN LAEs at $z\approx 2.4$ (top) and $z\approx 3.1$ (bottom) are compared to the composite spectra of the HETDEX LAEs at $z=1.9$--3.5 \citep[][green]{Davis23} and Ly$\alpha$-emitting LBGs at $z\sim 3$ (the quartile with the strongest Ly$\alpha$ emission) from \citet[][magenta]{Shapley2003},  and the composite of $\approx$20,000 DESI DR1 LAEs at $z\approx2$--3.5 from \citet[][dark gray]{Chan2026}. The insets show the zoomed-in subregion of Ly$\alpha$ emission. The spectra are not at a common resolution: the DESI spectra have $R\approx2000$--5000, the HETDEX spectra $R\sim800$, and the LBG spectra 8--12~\AA\ resolution (Section~\ref{subsec:Ly_EW}). In the main panels, our stacks are smoothed with a 3.8~\AA\ boxcar and the composites with a three-pixel boxcar; the insets show all spectra unsmoothed. 
All spectra are normalized to unity at 1450\,\AA\ and visible features are labeled. The lower subpanels show the bootstrapped flux uncertainty.}
\label{fig:ODIN_stacks}
\end{figure*}

Uncertainties in the stacked spectra are estimated through bootstrap resampling and are $\sim$10\% larger than the inverse variance uncertainties, reflecting additional object-to-object variation within each sample. For each (sub-)sample, we generate 100 bootstrap realizations by randomly resampling the LAEs with replacement and recomputing the stack. The standard deviation of the flux in each rest-frame wavelength bin is taken as the 1$\sigma$ uncertainty. This procedure captures the statistical uncertainty arising from sample variance; systematic uncertainties associated with the choice of stacking method are not included. Repeating the procedure with 500 realizations leaves the uncertainties essentially unchanged, so they are converged with 100 realizations.

\begin{figure*}[htbp]
\centering
\begin{tabular}{c}
    \includegraphics[width=0.8\textwidth]{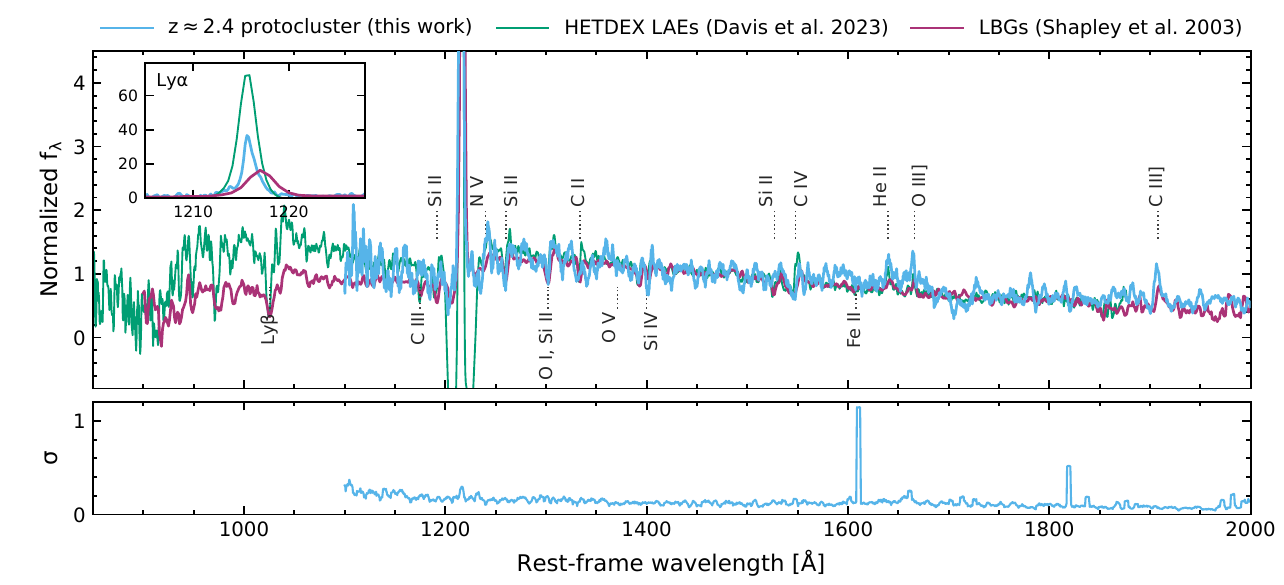} \\
    \includegraphics[width=0.8\textwidth]{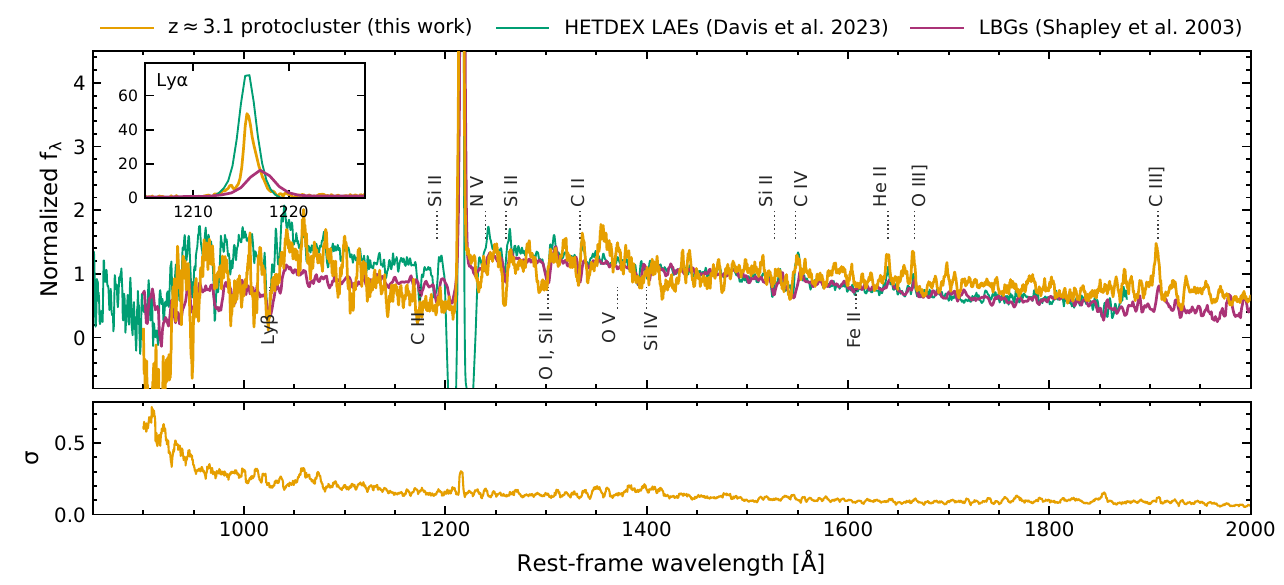}
\end{tabular}
\caption{
Same as Figure~\ref{fig:ODIN_stacks} but for the protocluster stacks; the \citet{Chan2026} composite is not shown.
}
\label{fig:ODIN_proto_stacks}
\end{figure*}

\section{The Rest-Frame UV Spectral Features of ODIN LAEs}\label{sec:results}
The rest-frame UV continuum of a young star-forming galaxy such as an LAE is expected to be dominated by photospheric emission from O- and B-type stars \citep[e.g.,][]{Shapley2003, SB99}. Superimposed on this continuum are blueshifted interstellar absorption lines tracing outflowing neutral and ionized gas driven by stellar feedback \citep{Shapley2003, Steidel2010}, stellar wind features formed close to the stellar atmosphere \citep{Leitherer2001, Steidel2016}, and nebular emission from \ion{H}{2} regions. The UV continuum is reddened by internal dust attenuation \citep{Meurer1999, Calzetti2000}, while absorption blueward of Ly$\alpha$ is primarily caused by intervening intergalactic \ion{H}{1} \citep{Madau1995, Inoue2014}.

Throughout this section, we adopt the following terminology. The full stack at each redshift comprises all LAEs in that redshift bin, regardless of environment, and the protocluster stack comprises the protocluster members identified in Section~\ref{sec:environment_of_LAE} (151 at $z\approx3.1$ and 101 at $z\approx2.4$; 252 in total). Comparisons across redshift use the full stacks, and comparisons across environment at fixed redshift compare the protocluster stack with the full stack. Because protocluster members make up only 9\% and 4\% of the full samples at $z\approx3.1$ and 2.4, the full stacks are dominated by field LAEs (Section~\ref{subsec:NebEmi}).

Figures~\ref{fig:ODIN_stacks} and \ref{fig:ODIN_proto_stacks} present stacked spectra of the full LAE samples and protocluster members at $z\approx2.4$ and 3.1. The composite spectra clearly reveal photospheric, interstellar, stellar-wind, and nebular features, together with the expected intergalactic medium (IGM) absorption blueward of Ly$\alpha$. The $z\approx3.1$ stack also shows Ly$\beta$ absorption at 1025.7~\AA\null. For comparison, we include the composite spectra of HETDEX LAEs at $z=1.9$--3.5, observed at $R\sim800$ \citep{Davis23}, and of $z\sim3$ LBGs in the highest quartile of Ly$\alpha$ equivalent width, observed with Keck/LRIS at 8--12~\AA\ resolution \citep{Shapley2003}. We use the blind HETDEX sample and the LBGs drawn from the survey fields of \citet{Steidel2003} as spectral benchmarks. All environmental comparisons use our own protocluster and full stacks. We also show the composite spectrum of the $\approx$20,000 LAEs at $z\approx2$--3.5 identified among DESI Data Release~1 spectra by \citet{Chan2026}, a median of continuum-normalized spectra aligned on the Ly$\alpha$ peak, and quote their published values where available; these LAEs are more luminous in Ly$\alpha$ ($L_{{\rm Ly}\alpha}>10^{43}$~erg~s$^{-1}$) than our narrow-band-selected sample.

We characterize the UV continuum by its slope $\beta$ ($f_\lambda\propto\lambda^\beta$), obtained from a weighted power-law fit to the median flux densities in the continuum windows of \citet{Calzetti1994} between 1268 and 1833~\AA, with uncertainties that combine the fit error and a jackknife over the windows. The full stacks have $\beta=-1.39\pm0.20$ at $z\approx3.1$ and $-1.80\pm0.25$ at $z\approx2.4$ (protocluster stacks: $-1.32\pm0.27$ and $-2.26\pm0.24$).

Whether these continua are bluer than those of LBGs depends on how the LBG slope is measured. \citet{Shapley2003} derived $\beta=-1.09\pm0.05$ for the LBG quartile with the strongest Ly$\alpha$ emission from $(G-\mathcal{R})_0$ colors, corrected for Ly$\alpha$ emission and mean IGM absorption; our full stacks are bluer than this by $1.5\sigma$ at $z\approx3.1$ and $2.8\sigma$ at $z\approx2.4$. The composite spectrum of the same galaxies, however, has $\beta=-2.27\pm0.18$ when fitted in the same way as our stacks (after conversion from $f_\nu$ to $f_\lambda$), bluer than our full stacks by $3.3\sigma$ and $1.5\sigma$, respectively, as is evident in Figure~\ref{fig:ODIN_stacks}. \citet{Shapley2003} quantified reddening from the colors and used the composites only to compare continuum shapes among their subsamples, and the published data do not show why the two LBG slopes differ; we therefore do not draw conclusions about the relative continuum slopes of LAEs and LBGs. The HETDEX composite is bluer still, with $\beta=-2.36$ over 1250--1850~\AA\ \citep{Davis23}. The DESI DR1 composite of \citet{Chan2026}, fitted in the same way, has $\beta=-1.56\pm0.06$, between our two full stacks. These slopes, together with the IGM absorption blueward of Ly$\alpha$, which depends on the redshift range of each sample, account for most of the differences in continuum shape among the composites in Figure~\ref{fig:ODIN_stacks}; normalizing at 1450~\AA\ changes only their relative vertical scale.

\subsection{Ly$\alpha$}\label{subsec:Ly_EW}
Ly$\alpha$ photons are produced mainly by recombination in \ion{H}{2} regions ionized by young massive stars, so the Ly$\alpha$ EW reflects the ratio of ionizing to non-ionizing UV output, modified by dust and resonant scattering; EWs of order 100~\AA, as found here, are expected for young, metal-poor, low-dust stellar populations \citep[see the review by][]{Ouchi2020}. Ly$\alpha$, by design, is expected to be the most prominent feature in any LAE spectrum. Plotted in the insets of Figures~\ref{fig:ODIN_stacks} and \ref{fig:ODIN_proto_stacks}, the lines show the characteristic asymmetry commonly attributed to resonant scattering in an outflowing medium (e.g., \citealt{Verhamme2006, Steidel2010, Duval2014}).

At both redshifts, the Ly$\alpha$ emission in the ODIN full stacks is substantially stronger than that observed in the LBG stack but somewhat weaker than that measured for the HETDEX LAEs, as expected because HETDEX, a blind spectroscopic survey, confirms only LAEs with Ly$\alpha$ fluxes above $\approx4\times10^{-17}$~erg~s$^{-1}$~cm$^{-2}$ \citep{Davis23}, two to four times the flux limit of our narrow-band selection (Section~\ref{subsec:photo}). The broader, more symmetric Ly$\alpha$ profiles seen in both comparison spectra likely reflect mainly their lower spectral resolution rather than intrinsic differences in line shape: the HETDEX stack \citep{Davis23} is constructed from low-resolution ($R \sim 800$) spectra, and the LBG composite \citep{Shapley2003} from Keck/LRIS spectra at 8--12~\AA\ resolution. These profiles are shown unsmoothed in the insets (Figure~\ref{fig:ODIN_stacks}), so smoothing does not contribute. Differences in aperture may contribute as well, since larger apertures capture more of the spatially extended Ly$\alpha$ emission (Section~\ref{subsec:v_offset}).

The stacked Ly$\alpha$ lines have FWHM~$\approx$1.2--1.4~\AA\ ($\approx$300--350~km~s$^{-1}$) in all four stacks. Equivalent widths (EWs) are calculated by integrating the flux within a 10~\AA\ rest-frame window centered on each line (3~\AA\ for the \ion{C}{4} emission peaks). At Ly$\alpha$ (1215.67~\AA), this spans approximately $\pm1230$~km~s$^{-1}$ ($\approx2470$~km~s$^{-1}$ in total), compared with the DESI instrumental resolution of $\approx60$--150~km~s$^{-1}$ implied by $R\approx2000$--5000 in Section~\ref{subsec:photo}; for Ly$\alpha$, the window is thus several times wider than the line and contains $\gtrsim$98\% of the line flux within $\pm15$~\AA. We compute
\begin{equation}
W_0=\int_{\lambda_0-5\,{\rm \AA}}^{\lambda_0+5\,{\rm \AA}}\frac{F_\lambda-F_c}{F_c}\,d\lambda ,
\label{eq:EW}
\end{equation}
where $F_c$ is the continuum flux density, estimated as the mean flux density in two adjacent 15~\AA\ sidebands, with its statistical uncertainty taken from their scatter. EW uncertainties propagate both pixel-level flux errors and this statistical continuum uncertainty; the additional, systematic uncertainty in where the continuum is placed is estimated in Section~\ref{subsubsec:neb_lines}. The results are listed in Table~\ref{tab:ew_offsets}. For \ion{O}{3}], whose $\lambda1661$ component and the neighboring \ion{Al}{2}~$\lambda1671$ absorption overlap these windows, we instead fit the $\lambda\lambda1661,1666$ doublet with two Gaussians of common width and velocity, masking \ion{Al}{2}, and take the EWs from the fitted line fluxes.

For Ly$\alpha$, we measure $W_0=96.5 \pm 9.1$~\AA\ at $z\approx 3.1$ and $W_0=70.7 \pm 8.3$~\AA\ at $z\approx 2.4$. The decline toward lower redshift is consistent with \citet{Nilsson2009}, \citet{Davis23}, and \citet{Ciardullo2012}, who found the e-folding scale length of the LAE EW distribution decreasing from $\approx$70~\AA\ at $z=3.1$ to $\approx$50~\AA\ at $z=2.1$; this may reflect Ly$\alpha$ emission becoming increasingly suppressed as galaxies evolve, owing to more mature stellar populations and the build-up of dust over cosmic time. The narrow-band flux limits described in Section~\ref{subsec:photo} correspond to a Ly$\alpha$ luminosity threshold approximately 1.8 times higher at $z\approx3.1$ than at $z\approx2.4$. The effective EW limits may also differ between redshifts. The cross-redshift comparison uses the samples as selected, so selection differences may contribute to the measured EW decline. The same trend is seen in the protocluster stacks, whose EW decreases from $122.9\pm11.2$~\AA\ at $z\approx 3.1$ to $79.6\pm9.1$~\AA\ at $z\approx 2.4$. At fixed redshift, the protocluster stacks have the higher EWs, by $26.4\pm14.5$~\AA\ ($1.8\sigma$) at $z\approx3.1$ and $8.9\pm12.3$~\AA\ ($0.7\sigma$) at $z\approx2.4$; we compare these with other environmental studies below.

These EWs are averages over LAEs above the selection limit rather than population means, because narrow-band selection excludes galaxies with low Ly$\alpha$ EW. The ODIN LAE catalog applies a rest-frame EW~$>20$~\AA\ cut at both redshifts, estimating the continuum under each narrow band from $g$ and $r$ with filter-specific weights \citep{Nicole24}. The DESI target selection is more inclusive, with a lower minimum EW \citep{pinarski26}, and its color cuts are not tied to a common rest-frame EW (e.g., \citealt{White2024}; A. Dey et al., in prep.). At fixed redshift, the same selection criteria apply to the protocluster and field samples.

Whether the Ly$\alpha$ emission of LAEs depends on their large-scale environment has been examined mostly in individual protoclusters, with mixed results. In a protocluster at $z=3.78$, \citet{Dey_Lee2016} found Ly$\alpha$ luminosities enhanced by $\approx$35\% in the densest core but no dependence of the Ly$\alpha$ EW on environment, whereas \citet{Malavasi2021} found that the Ly$\alpha$ luminosity and EW distributions in the densest parts of the same structure are similar to those of field LAEs. In a protocluster at $z=3.13$, the median Ly$\alpha$ and UV luminosities of member LAEs are 30--70\% higher than in the field \citep{Shi19}, and the members are bluer and more UV-luminous, with systematically higher Ly$\alpha$ escape fractions \citep{Huang2021}. In the SSA22 protocluster at $z=3.1$, the EW distribution has a larger fraction of high-EW LAEs than in the general field \citep{Yamada2012}, whereas at $z=2.53$, LAEs avoid the densest groups of H$\alpha$ emitters, whose Ly$\alpha$ escape fractions decrease with local density \citep{Shimakawa2017}.

Using the same DESI spectra as this work, \citet{AnnaSofia2025} compared LAEs inside and outside protocluster regions, defined as contiguous areas with $\delta_{\rm LAE}>2.6$ at $z\approx3.1$ and a minimum area of 40~cMpc$^2$. They found $\approx$15\% higher Ly$\alpha$ luminosities inside these regions at $z\approx3.1$ (a ratio of $1.16\pm0.02$) but little or no difference at $z\approx2.4$, and no change in the shape of the line profile. \citet{Ortiz2026} likewise found higher median Ly$\alpha$ fluxes for protocluster LAEs than for field LAEs, an effect that is stronger at $z\approx3.1$ than at $z\approx2.4$, where it is significant only for members of the densest cores (identified in both 2D and 3D).

Our measurement differs from these in two ways: it compares the Ly$\alpha$ line strength relative to the UV continuum rather than absolute line fluxes, and it uses protocluster members selected with a redshift peak among the DESI-confirmed LAEs (Section~\ref{sec:environment_of_LAE}), compared with the full sample rather than with non-members. The total EWs of Equation~(\ref{eq:EW}) give protocluster-to-full ratios of $1.27\pm0.17$ at $z\approx3.1$ and $1.13\pm0.18$ at $z\approx2.4$. To test whether this difference lies in the core of the line or in its wings, we also measure the core alone. We normalize each composite by a local continuum, $F_c^{\rm loc}$, taken as the average of the median flux densities in two narrow windows bracketing the line (1208.0--1210.9~\AA\ and 1220.1--1223.0~\AA), and integrate the normalized flux over the central 5~\AA, 
\begin{equation}
    S_{{\rm Ly}\alpha}\equiv\int_{1213\,{\rm \AA}}^{1218\,{\rm \AA}}(F_\lambda/F_c^{\rm loc})\,d\lambda .
    \label{eq:CoreLya}
\end{equation}
$S_{{\rm Ly}\alpha}$ is thus an EW of the line core, measured with narrower line and continuum windows than Equation~(\ref{eq:EW}); including the continuum in the integral, rather than subtracting it, changes the ratios below by $\le0.02$. We find $S_{\rm proto}/S_{\rm full}=1.27\pm0.15$ at $z\approx3.1$, a marginal ($1.8\sigma$) enhancement, and $1.03\pm0.21$ at $z\approx2.4$, i.e., no difference. The line core and the full line therefore give consistent results at both redshifts, suggesting that the protocluster excess at $z\approx3.1$ is not concentrated in the wings of the line, although these uncertainties do not allow a strong test; this is consistent with the unchanged line profile found by \citet{AnnaSofia2025}. Our protocluster sample at $z\approx3.1$ is similar in size to that of \citet{AnnaSofia2025} (151 vs.\ 145 LAEs, respectively) and is drawn from the same DESI spectra, so the two measurements are closely comparable but not independent.

The two kinds of measurement respond differently to the physics of the galaxies and to observational biases. The Ly$\alpha$ flux or luminosity follows the total Ly$\alpha$ output, i.e., the star formation rate modulated by the escape fraction, but comparisons of it are affected by the flux-limited narrow-band selection, which makes LAEs with enhanced Ly$\alpha$, such as those in protoclusters, more likely to enter the sample \citep{AnnaSofia2025}, and by the flux calibration of faint spectra.

The EW instead measures the Ly$\alpha$ output per unit UV continuum, which depends on the age of the burst, dust, and the escape of Ly$\alpha$ photons rather than on the amount of star formation (see above). Because the line and the continuum are measured in the same fiber, flux-calibration errors cancel in the EW, and at fixed redshift the narrow-band selection imposes the same minimum EW in both environments; however, the faint continua of LAEs make the EW sensitive to where the continuum is placed (Section~\ref{subsubsec:neb_lines}), and our inverse-variance-weighted stacks give more weight to UV-bright LAEs. Both measurements are affected by the 1.5\arcsec\ DESI fibers, which capture only the inner parts of the extended Ly$\alpha$ halos (Section~\ref{subsec:v_offset}). Because these halos are more extended in denser environments \citep{Matsuda2012, Kikuta2023}, this loss is likely larger for protocluster LAEs, so fiber-based comparisons, including ours, would tend to underestimate any enhancement. Neither measurement is therefore better in general: the flux connects most directly to the star formation rate, and the EW to the conditions that set how much Ly$\alpha$ emerges per unit UV light.

These differences make the two results complementary. If protocluster LAEs simply formed more stars, their Ly$\alpha$ and UV continuum would rise together and the EW would not change, as \citet{Dey_Lee2016} found at $z=3.78$ and as the comparably higher Ly$\alpha$ and UV luminosities at $z=3.13$ suggest \citep{Shi19}. At $z\approx3.1$, however, the higher Ly$\alpha$ luminosities of protocluster LAEs in the same data \citep{AnnaSofia2025} are accompanied by a marginally higher EW in our stacks, which would indicate more Ly$\alpha$ per unit UV light rather than only more star formation. This would be consistent with the larger fraction of high-EW LAEs in SSA22 \citep{Yamada2012}, with the higher Ly$\alpha$ escape fractions of protocluster LAEs at $z\approx3.1$ \citep{Huang2021}, and with the younger, more metal-poor stellar populations we infer for the $z\approx3.1$ protocluster stack (Section~\ref{subsec:FiCUS}), whose harder spectra produce more ionizing photons, and hence more Ly$\alpha$, per unit UV continuum. A weak AGN contribution to some protocluster LAEs could have a similar effect, although the UV line ratios of the protocluster stacks show no sign of one (Section~\ref{subsec:AGN}). At $1.8\sigma$, however, the EW difference remains tentative. At $z\approx2.4$, neither our EW ratio nor the luminosities of \citet{AnnaSofia2025} show a clear difference.

\begin{table*}[ht]
\centering
\caption{Rest-frame equivalent widths and velocity offsets of key emission lines in the full and protocluster stacks\tablenotemark{$\dagger$}}
\label{tab:ew_offsets}
\small
\setlength{\tabcolsep}{4pt}
\begin{tabular}{lccccccccc}
\hline\hline
 & & \multicolumn{4}{c}{$z \approx 3.1$} & \multicolumn{4}{c}{$z \approx 2.4$} \\
\cmidrule(lr){3-6}\cmidrule(lr){7-10}
 & & \multicolumn{2}{c}{Full} & \multicolumn{2}{c}{Protocluster} & \multicolumn{2}{c}{Full} & \multicolumn{2}{c}{Protocluster} \\
\cmidrule(lr){3-4}\cmidrule(lr){5-6}\cmidrule(lr){7-8}\cmidrule(lr){9-10}
Line & $\lambda_0$ (\AA) & EW & $\Delta v$ & EW & $\Delta v$ & EW & $\Delta v$ & EW & $\Delta v$ \\
\hline
\ion{C}{4}    & 1549.48 & $1.26\pm0.62$ & $217\pm21$ & $1.33\pm0.48$ & $147\pm62$ & $0.85\pm0.47$ & $252\pm29$ & $0.87\pm0.52$ & $183\pm56$ \\
\ion{He}{2}   & 1640.42 & $1.71\pm0.13$ & $202\pm88$ & $1.58\pm0.21$ & $234\pm56$ & $1.60\pm0.11$ & $226\pm56$ & $1.78\pm0.13$ & $221\pm59$ \\
\ion{O}{3}]   & 1660.81 & $0.55\pm0.11$ & $209\pm139$ & $0.56\pm0.50$ & -- & $0.38\pm0.10$ & $173\pm170$ & $0.12\pm0.24$ & -- \\
\ion{O}{3}]   & 1666.15 & $1.52\pm0.14$ & $225\pm61$ & $2.74\pm0.59$ & $272\pm62$ & $1.22\pm0.12$ & $186\pm78$ & $1.81\pm0.73$ & $212\pm67$ \\
\ion{C}{3}]   & 1908.00 & $5.84\pm0.11$ & $198\pm35$ & $3.94\pm0.34$ & $179\pm73$ & $5.03\pm0.15$ & $177\pm65$ & $6.14\pm0.51$ & $167\pm65$ \\
Ly$\alpha$    & 1215.67 & $96.53\pm9.12$ & $\equiv0$ & $122.93\pm11.23$ & $\equiv0$ & $70.74\pm8.25$ & $\equiv0$ & $79.63\pm9.14$ & $\equiv0$ \\
\texttt{zELDA} & -- & -- & $181\pm34$ & -- & $191\pm26$ & -- & $161\pm21$ & -- & $162\pm36$ \\
\hline
\end{tabular}
\tablenotetext{\dagger}{EWs are rest-frame values in \AA, and velocity offsets $\Delta v$ are in km~s$^{-1}$. Velocity offsets are the amplitude of blueshifts relative to Ly$\alpha$, whose peak is fixed at 1215.67~\AA\ in each stack, so its offset is zero by construction; for the \texttt{zELDA} row, they are the Ly$\alpha$ offsets from systemic measured in the \texttt{zELDA}-aligned stacks (Section~\ref{subsec:zELDA}). EW uncertainties are derived as described in Section~\ref{subsec:Ly_EW}; velocity-offset uncertainties are from 500 Monte Carlo realizations (Section~\ref{subsec:v_offset}). The \ion{O}{3}] EWs are from a two-Gaussian fit to the $\lambda\lambda1661,1666$ doublet (Section~\ref{subsec:Ly_EW}), with uncertainties from 500 Monte Carlo realizations of that fit; $\lambda1661$ is not detected in the protocluster stacks, so no offset is given there.}
\end{table*}

\subsection{Nebular and Wind Lines}\label{subsec:NebEmi}

\subsubsection{Detected Lines and Caveats}\label{subsubsec:neb_lines}
Many high-ionization ultraviolet emission lines, including \ion{He}{2} $\lambda$1640, \ion{C}{3}] $\lambda\lambda$1907,1909, \ion{C}{4} $\lambda\lambda$1548,1550, and \ion{N}{5} $\lambda$1240, trace the energetic photons from young stars and, consequently, serve as valuable age diagnostics \citep[e.g.,][]{Jaskot2016, Gutkin2016, Senchyna2017, Byler2018}. However, these lines can also be powered by the more intense radiation fields of AGN\null. Despite our efforts to exclude AGNs from our sample using the VI spectral classifications (Section~\ref{subsec:photo}) and cross-matches with X-ray, infrared, and radio catalogs (Section~\ref{subsec:LAE_selection}), residual contamination may persist and potentially complicate their interpretation. We address this concern directly in a dedicated AGN diagnostic test in Section~\ref{subsec:AGN}.

Two further caveats apply to all of the lines discussed in this section. First, because the spectra are aligned on the Ly$\alpha$ peak (Section~\ref{sec:stacking}), the galaxy-to-galaxy scatter in the offset between Ly$\alpha$ and the systemic redshift smears each feature in the composite, so the line widths in our stacks are upper limits on the intrinsic widths. For the root-mean-square (rms) scatter of $\approx220$--240~km~s$^{-1}$ measured for individual LAEs by \citet{Erb2014}, this smearing alone would correspond to a Gaussian with $\sigma_\lambda\approx1.2$--1.3~\AA\ (FWHM~$\approx3$~\AA) at \ion{He}{2}. Second, the EW uncertainties in Table~\ref{tab:ew_offsets} include the pixel noise and the statistical uncertainty of the continuum level (Section~\ref{subsec:Ly_EW}), but not the systematic uncertainty in where the continuum is placed, which matters most in the noisier protocluster stacks (Figure~\ref{fig:ODIN_proto_stacks}). To estimate it, we apply the same EW measurement at line-free positions between 1250 and 2000~\AA; the scatter of these values is $\approx1.4$ and 1.0~\AA\ in the protocluster stacks at $z\approx3.1$ and 2.4, and $\approx0.4$ and 0.2~\AA\ in the full stacks. With these caveats in mind, we examine each of these lines in turn, starting with \ion{He}{2} and \ion{C}{3}], both of which are strongly detected in our full stacks (Figure~\ref{fig:ODIN_stacks}).

\begin{figure*}[htbp]
\centering
\includegraphics[width=0.8\textwidth]{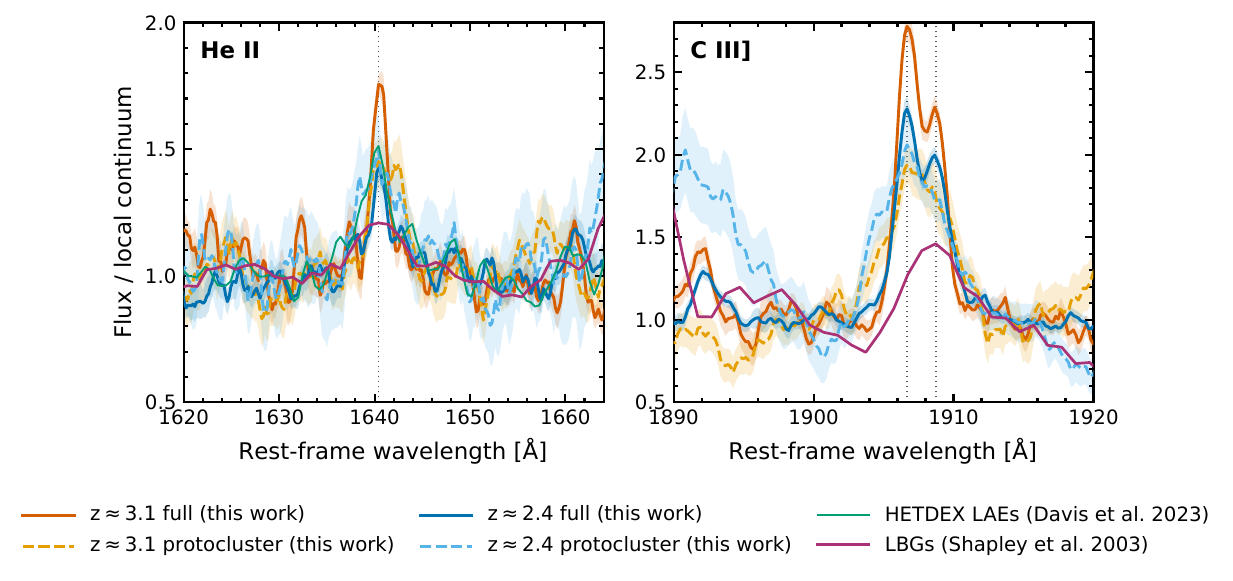}
\caption{Zoom-in on the \ion{He}{2}~$\lambda1640$ (left) and \ion{C}{3}]~$\lambda\lambda1907,1909$ (right) lines in our full (solid) and protocluster (dashed) stacks at $z\approx 2.4$ (blue) and $z\approx 3.1$ (orange), together with the composite spectra of LBGs \citep[][magenta]{Shapley2003} and HETDEX LAEs \citep[][green]{Davis23}. Shaded bands show the $1\sigma$ bootstrap uncertainties of our stacks. The HETDEX composite does not extend to \ion{C}{3}]. For ease of comparison, each spectrum is normalized to its continuum near each feature and shifted in wavelength so that the feature lies at its vacuum rest wavelength. The rise at $\approx$1890--1895~\AA\ in the $z\approx2.4$ protocluster stack is not significant ($W_0=0.6\pm0.7$~\AA); it lies at \ion{Si}{3}]~$\lambda1892$, which is detected, together with \ion{Si}{3}]~$\lambda1883$, in both full stacks. See text in Section~\ref{subsec:NebEmi}.
}
\label{fig:z_HeII_CIII}
\end{figure*}

The left panel of Figure~\ref{fig:z_HeII_CIII} presents a close-up view of \ion{He}{2} in our stacks at both redshifts, together with the composite spectra of LBGs \citep{Shapley2003} and HETDEX LAEs \citep{Davis23}, all normalized to a common continuum level. In our stacks, \ion{He}{2} is stronger and narrower than in the LBG composite. Its greater strength implies a larger supply of He$^{+}$-ionizing photons ($E>54.4$~eV), as expected for younger or more metal-poor stellar populations \citep{Steidel2016, Senchyna2019}. Its narrowness is notable because our Ly$\alpha$-based alignment should, if anything, broaden every line (by $\sigma_\lambda\approx1.2$--1.3~\AA\ at \ion{He}{2}; see above). That the line core remains narrow favors a nebular origin, in gas photoionized by hot stars, over the broad (FWHM of order $10^3$~km~s$^{-1}$) \ion{He}{2} emission produced in the winds of Wolf--Rayet stars \citep[e.g.,][]{Senchyna2017}, and indicates that the actual offset scatter in our sample is smaller (Section~\ref{subsec:v_offset}).

In the composite of the more Ly$\alpha$-luminous DESI LAEs, \citet{Chan2026} find both narrow and broad \ion{He}{2} components and attribute the broad component to Wolf--Rayet stars. At $z\approx2.4$, \ion{He}{2} also shows a broader pedestal beneath the narrow core, but its strength and width change by a factor of $\approx2$ with the placement of the continuum (EW $\approx1.5$--3~\AA, FWHM $\approx1400$--2600~km~s$^{-1}$), so we cannot establish whether it is a Wolf--Rayet component like that of \citet{Chan2026}; no such component is required at $z\approx3.1$. Part of the width difference relative to the comparison composites reflects spectral resolution: the DESI spectra have $R\approx2000$--5000, whereas the LBG composite was assembled from spectra with 8--12~\AA\ resolution and the HETDEX composite from $R\sim800$ spectra (Section~\ref{subsec:Ly_EW}), so we compare line widths only qualitatively. 

At both redshifts, we recover the \ion{C}{3}] doublet peaks (Figure~\ref{fig:z_HeII_CIII}, right panel) at 1906.7 and 1908.7~\AA, separated by only 2~\AA\ ($\Delta v\approx 320$~km~s$^{-1}$). The fact that both components are resolved despite redshift uncertainties further suggests intrinsically narrow lines. In the LBG composite, whose 8--12~\AA\ resolution cannot separate the two components, \ion{C}{3}] appears as a single broad feature, while the doublet falls outside the HETDEX range at $z\gtrsim 1.8$ ($\approx5500$~\AA\ cutoff).

The resolved doublet also enables a measurement of the $\lambda$1907/$\lambda$1909 ratio, a sensitive diagnostic of electron density \citep{Keenan1992, Kewley2019}: this ratio is $1.14\pm0.16$ and $1.22\pm0.17$ at $z \approx 2.4$ and 3.1, respectively, below the low-density limit of $\approx1.5$ (by $2.3\sigma$ and $1.7\sigma$). For $T_e=10^4$~K, these ratios correspond to $\log(n_e/{\rm cm^{-3}})=4.1^{+0.2}_{-0.3}$ and $3.9^{+0.3}_{-0.4}$ \citep[computed with PyNeb;][]{Luridiana2015}, with no significant difference between the two epochs. These densities are higher than the median $\log n_e=3.2$ derived from \ion{C}{3}] for individual emitters at $1.5\lesssim z\lesssim4$ \citep{Maseda2017}, though within the range of their individual measurements, and well above the $n_e\approx250$~cm$^{-3}$ typical of [\ion{O}{2}]- and [\ion{S}{2}]-based measurements of star-forming galaxies at $z\approx2.3$ \citep{Sanders2016}. The latter difference is expected, because \ion{C}{3}] arises in higher-ionization gas and remains density sensitive up to its critical density of $\sim10^5$~cm$^{-3}$, whereas [\ion{O}{2}] saturates at densities of order $10^3$--$10^4$~cm$^{-3}$ \citep{Kewley2019}. \ion{C}{3}] is clearly detected in the protocluster stacks as well, but the S/N is too low to measure the line ratio reliably.

\begin{figure*}[htbp]
\centering
\includegraphics[width=0.9\textwidth]{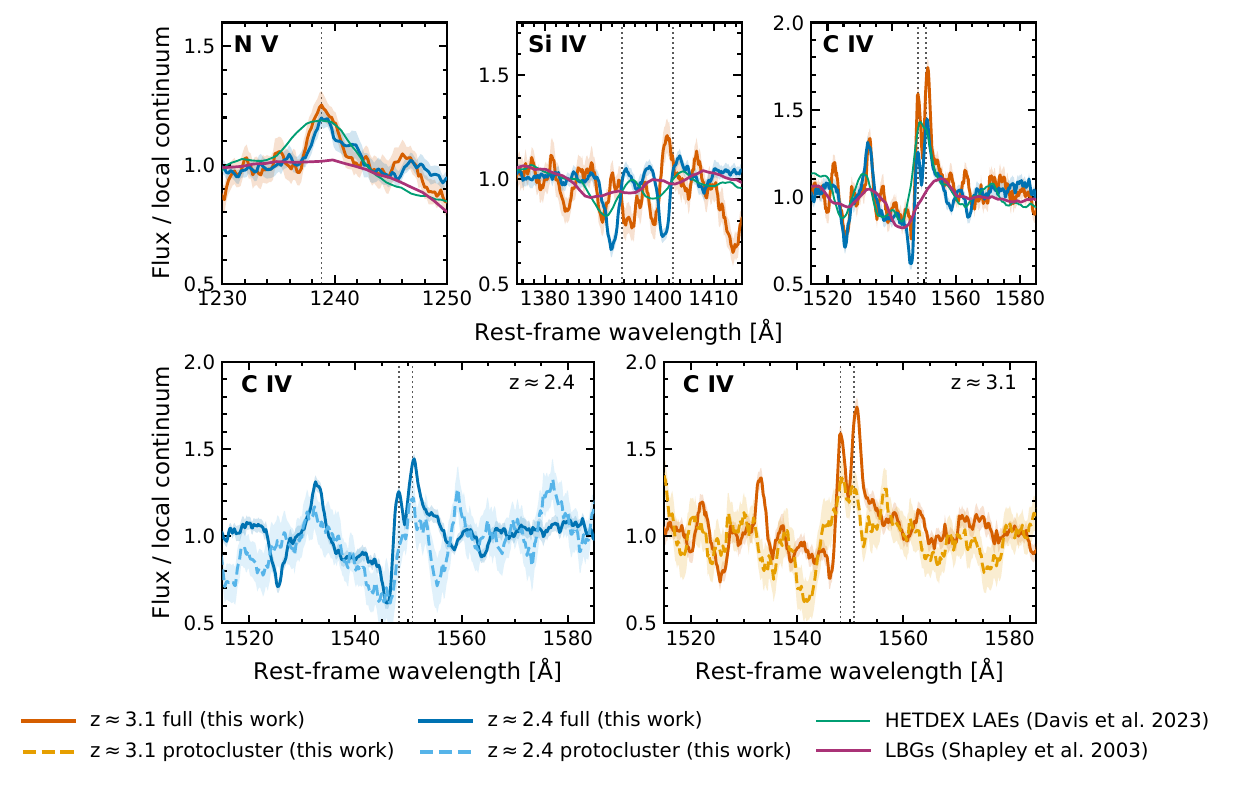}
\caption{
Similar to Figure~\ref{fig:z_HeII_CIII} but for three wind lines: \ion{N}{5} $\lambda1240$ (left), \ion{Si}{4}$\lambda\lambda1393,1402$ (middle) and \ion{C}{4} $\lambda\lambda1548,1550$ (right) in our full stacks. The bottom panels show \ion{C}{4} in the full and protocluster stacks separately for $z\approx 2.4$ (bottom left) and 3.1 (bottom right). 
}
\label{fig:z_NV_SiV_CIV}
\end{figure*}

We also clearly detect three stellar-wind features: \ion{C}{4}~$\lambda\lambda1548,1550$, \ion{Si}{4}~$\lambda\lambda1393,1402$, and \ion{N}{5}~$\lambda1240$, shown in Figure~\ref{fig:z_NV_SiV_CIV}. Both \ion{C}{4} and \ion{Si}{4} exhibit clear P-Cygni profiles, with blueshifted absorption and redshifted emission produced by strong stellar winds \citep{Steidel1996, Leitherer2001, Chisholm2019}; P-Cygni \ion{N}{5} and \ion{C}{4} profiles are also seen in the composite of \citet{Chan2026}. In both the full and protocluster stacks, the two \ion{C}{4} doublet peaks are resolved, with a separation of 2.58~\AA\ ($\Delta v\sim500$~km~s$^{-1}$), further indicating intrinsically narrow lines and small velocity scatter. We attribute these profiles to the winds of massive stars rather than to AGN-driven outflows: the UV line ratios of our stacks fall in the star-forming regime (Section~\ref{subsec:AGN}), and the stellar population models of Section~\ref{subsec:FiCUS}, which contain no AGN component, fit the \ion{N}{5} absorption and the broad \ion{C}{4} emission of these features.

\subsubsection{Environmental Dependence}\label{subsubsec:neb_env}
Environmental differences are difficult to assess because the noise levels in the protocluster stacks are 3--4 times higher than those in the full-sample stacks, consistent with their smaller sample sizes (151 and 101 LAEs at $z\approx3.1$ and 2.4). At both redshifts, the \ion{He}{2} EWs of the protocluster and full stacks are consistent within the uncertainties, whereas the \ion{C}{3}] EW of the protocluster stack is lower than that of the full stack at $z\approx3.1$ ($3.94\pm0.34$ vs.\ $5.84\pm0.11$~\AA) but higher at $z\approx2.4$ ($6.14\pm0.51$ vs.\ $5.03\pm0.15$~\AA). Protocluster members make up only 9\% and 4\% of the full samples at the two redshifts, so the full stacks are dominated by field LAEs, and differences relative to field-only stacks would be slightly larger. With the continuum-placement scatter included (Section~\ref{subsubsec:neb_lines}), the \ion{C}{3}] differences between the protocluster and full stacks are only $\approx1\sigma$ at both redshifts and go in opposite directions, so we do not regard them as evidence for an environmental dependence. Higher-S/N spectra are needed to determine whether protocluster LAEs exhibit stronger high-ionization lines and more extreme ionization conditions, potentially associated with more compact starbursts \citep{Kewley2013, Nakajima2014, Jaskot2016, Sanders2020}. We revisit these implications in Section~\ref{subsec:FiCUS} through stellar population synthesis modeling.

The wind features also show possible environmental differences, most notably in \ion{C}{4}. While the absorption and emission components have comparable strengths in the full stacks, the absorption trough appears deeper in the protocluster stacks at both redshifts, although the higher noise prevents a firm conclusion. If genuine, stronger absorption could reflect higher mass-loss rates associated with a more O-star-dominated population and/or denser circumstellar or interstellar gas along the line of sight \citep{Shapley2003}, potentially indicating more vigorous stellar winds in protocluster environments. A more O-star-dominated population is expected at younger ages, so the deeper protocluster absorption is consistent with the younger FiCUS ages we infer for the $z\approx3.1$ protocluster stack (Section~\ref{subsec:FiCUS}); the lower metallicity also favored by FiCUS would, by contrast, weaken the winds. Because the \ion{C}{4} absorption is excluded from the FiCUS fit, the two indications are independent. However, variations in covering fraction or dust geometry may also contribute \citep{Prinja2013}.

\subsubsection{Redshift Dependence}\label{subsubsec:neb_z}
The \ion{C}{3}] EW is slightly higher at $z\approx3.1$ ($5.84\pm0.11$~\AA) than at $z\approx2.4$ ($5.03\pm0.15$~\AA; Table~\ref{tab:ew_offsets}), a $\approx2\sigma$ difference once the continuum-placement uncertainty (Section~\ref{subsubsec:neb_lines}) is included. A higher EW can reflect a harder or more intense ionizing radiation field, as expected for younger or more metal-poor stellar populations, but it can also reflect a fainter underlying continuum: a lower continuum at fixed line flux raises the EW, and the two samples may differ in stellar mass \citep{Im2026}. The \ion{He}{2} EW is also slightly higher at $z\approx3.1$, but the difference is within its uncertainties. The electron densities inferred from the \ion{C}{3}] doublet show no significant difference between the two epochs either (Section~\ref{subsubsec:neb_lines}).

\subsection{Interstellar Lines}\label{subsec:IS}

\begin{figure*}[htbp]
\centering
\includegraphics[width=0.7\textwidth]{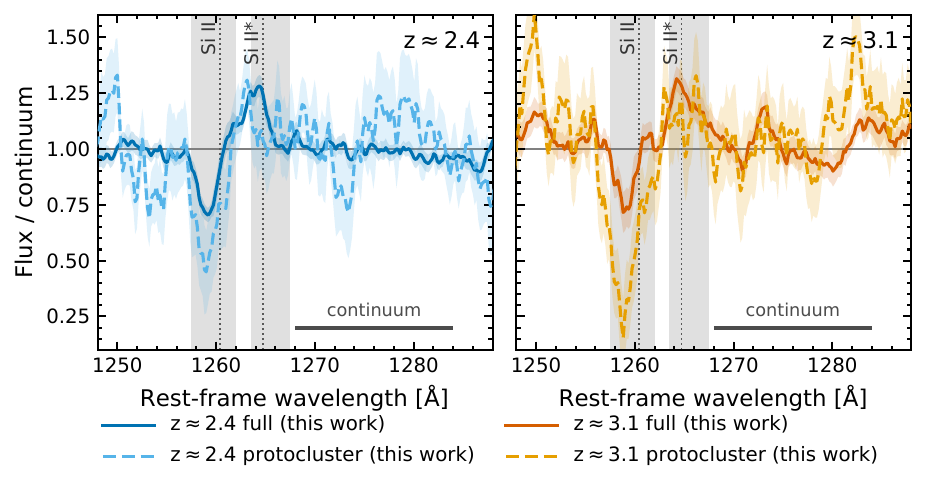}
\caption{Zoom-in on the \ion{Si}{2}~$\lambda1260$ absorption and the fluorescent \ion{Si}{2}*~$\lambda1265$ emission in our full (solid) and protocluster (dashed) stacks at $z\approx2.4$ (left) and $z\approx3.1$ (right), divided by the continuum measured over 1268--1284~\AA\ (horizontal bar). Gray bands mark the windows used to measure the two lines, and dotted lines their rest wavelengths; shaded bands show the $1\sigma$ bootstrap uncertainties.}
\label{fig:z_SiII}
\end{figure*}

In addition to the nebular and stellar-wind features, the stacks exhibit several low-ionization ISM absorption lines, including \ion{Si}{2}~$\lambda1260$, \ion{C}{2}~$\lambda1334$, \ion{Si}{2}~$\lambda1526$, and blended \ion{O}{1}+\ion{Si}{2}~$\lambda1303$. These transitions trace cool, predominantly neutral gas and are commonly blueshifted in star-forming galaxies due to galactic outflows \citep[e.g.,][]{Shapley2003}. 
We also detect fluorescent \ion{Si}{2}*~$\lambda1265$ emission just redward of \ion{Si}{2}~$\lambda1260$ \citep[e.g.,][]{Erb2010, Finley2017}.

The clearest environmental difference among these features is in \ion{Si}{2}~$\lambda1260$, whose absorption is deeper in the protocluster stacks than in the full stacks at both redshifts (Figure~\ref{fig:z_SiII}): $W_0=-2.1\pm0.6$ versus $-0.4\pm0.3$~\AA\ at $z\approx3.1$ ($2.6\sigma$), and $-1.5\pm0.5$ versus $-0.6\pm0.2$~\AA\ at $z\approx2.4$ ($1.9\sigma$).\footnote{Measured relative to the median flux density in 1268--1284~\AA, over 1257.5--1262.0~\AA; the uncertainties are the scatter of the same measurement in line-free windows between 1410 and 1515~\AA\null.} The \ion{Si}{2}* emission, in contrast, has similar strength in both. The other low-ionization lines (\ion{O}{1}+\ion{Si}{2}~$\lambda1303$, \ion{C}{2}~$\lambda1334$, and \ion{Si}{2}~$\lambda1527$), measured in the same way with local continuum windows, show a smaller difference in the same sense at $z\approx3.1$ ($-0.5\pm0.4$~\AA\ on average) and none at $z\approx2.4$ ($+0.2\pm0.4$~\AA), so the deeper \ion{Si}{2}~$\lambda1260$ absorption is not clearly shared by the other low-ionization lines. The \ion{C}{4} and \ion{Si}{4} troughs, which combine stellar-wind and interstellar absorption that we cannot separate at this S/N \citep{Shapley2003}, also appear deeper in the protocluster stacks, though at lower significance (Section~\ref{subsec:NebEmi}).

Among LBGs, galaxies with stronger Ly$\alpha$ emission tend to have weaker low-ionization absorption \citep{Shapley2003}. Our protocluster LAEs depart from this pattern: their \ion{Si}{2}~$\lambda1260$ absorption is deeper than in the full stacks, even though their Ly$\alpha$ EWs are comparable or marginally higher (Section~\ref{subsec:Ly_EW}). If confirmed with higher S/N in all of these lines, this difference would point to a larger covering fraction or column density of cool gas along protocluster sightlines, arising either in the galaxies' own outflows or in gas around them in the protocluster. The current S/N does not allow us to distinguish between these possibilities.

\subsection{IGM Absorption Blueward of Ly$\alpha$}\label{subsec:igm_abs}
Intergalactic gas leaves its imprint on the background source by selectively absorbing light at specific frequencies. At rest-frame UV wavelengths, the most dominant absorptions are the Lyman series transitions of neutral hydrogen, including Ly$\alpha$ and Ly$\beta$. The resultant Ly$\alpha$ forest (LAF) observed in bright quasar and galaxy spectra has been used to constrain the opacity of the IGM across cosmic time \citep[e.g.,][]{OkeKorycansky1982,Madau1995,FaucherGiguere2008, Becker2013,Inoue2014}, and its clustering properties have been used as a cosmological probe \citep[e.g.,][]{bautista17, DESI2024IV, DESI2025I}.

Since galaxy overdensity should be associated with matter- and \ion{H}{1} overdensity, it is expected that protocluster sightlines should have a more pronounced Ly$\alpha$ forest deficit relative to that in average sightlines. Using cosmological simulations, \citet{cai16} showed that the effective optical depth, $\tau\equiv -\ln \langle F \rangle$, where $\langle F \rangle$ is the mean transmitted flux in the Ly$\alpha$ forest region, correlates well with mass overdensity at scales of $\approx 15h^{-1}$~cMpc. Indeed, using this correlation, \citet{cai16} devised a selection method to identify significant galaxy overdensities, which were subsequently confirmed by spectroscopy \citep{cai17,shi21}. Several of these candidates have also been associated with galaxy overdensity \citep{liang21,liang25}. Other studies have conducted searches for cosmic structures based on local LAF transmission \citep[e.g.,][]{Lee2016,ravoux20,newman25}.

\begin{figure*}[htbp]
\centering
\includegraphics[width=0.8\textwidth]{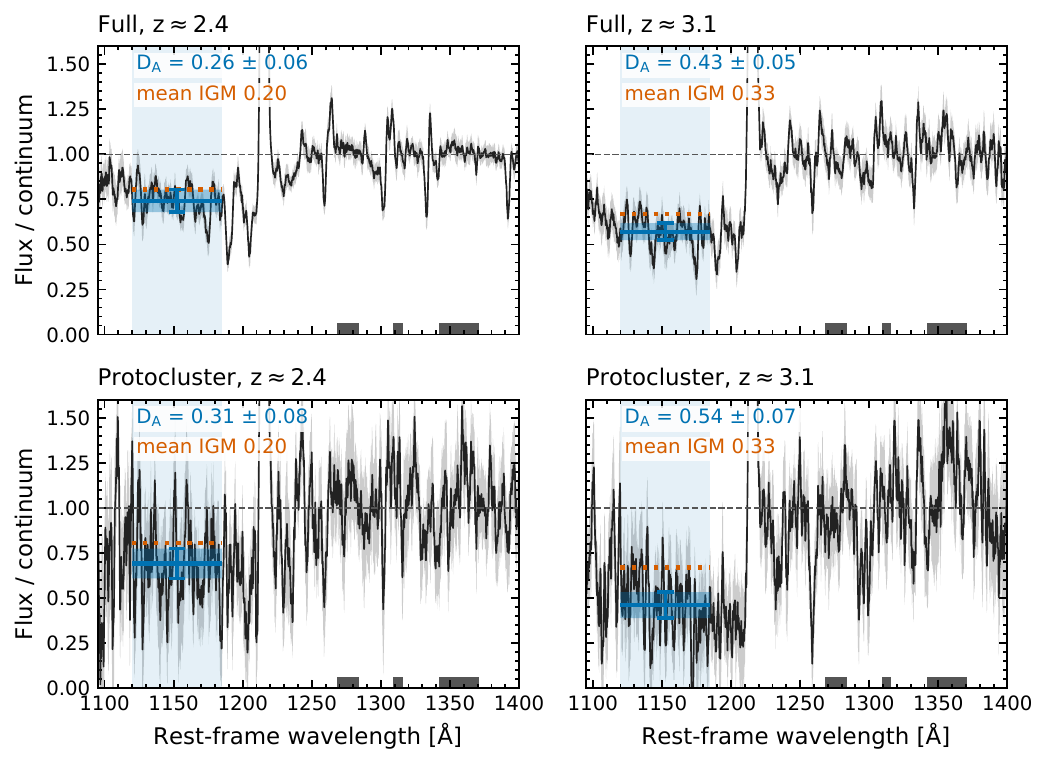}
\caption{
Stacked spectra divided by their continua for the full (top) and protocluster (bottom) LAEs at $z\approx2.4$ (left) and $z\approx3.1$ (right), smoothed with a 2~\AA\ boxcar; gray shading shows the $1\sigma$ bootstrap uncertainty. At each redshift, the continuum is a power law with the slope of the full stack, normalized to each stack in the continuum windows (the first three are marked by dark bars). The blue band marks the 1120--1185~\AA\ window used for $D_A$. Solid blue lines show the measured mean transmission, $1-D_A$, with its $1\sigma$ uncertainty (Table~\ref{tab:igm}) as a darker band and error bar, and dotted orange lines show the mean-IGM expectation for this window from \citet{Madau1995}. Because the protocluster and full stacks share the same continuum shape, their reference lines coincide.
}
\label{fig:igm_continuum}
\end{figure*}

Our data provide only tentative evidence that Ly$\alpha$ forest absorption in the foreground of protocluster LAEs at $z\approx3.1$ is stronger than along average sightlines. Figure~\ref{fig:igm_continuum} shows the stacked spectra between $\lambda_{\rm rest}=1095$ and 1400~\AA, divided by their continua. Following \citet{OkeKorycansky1982}, we quantify the absorption with the Ly$\alpha$ flux decrement,
\begin{equation}
    D_A \equiv  1 - \left\langle \frac{F_\lambda}{C_\lambda} \right\rangle
             = 1 - e^{-\tau_{\rm eff}},
    \label{eq:DA}
\end{equation}
the mean fraction of the continuum removed by the IGM between $\lambda_{\rm rest}=1120$ and 1185~\AA, blueward of Ly$\alpha$. Here $F_\lambda$ is the observed flux density of the stack in this window, $C_\lambda$ is the continuum expected in the absence of IGM absorption, and $\tau_{\rm eff}$ is the effective Ly$\alpha$ optical depth of the intervening IGM. As in \citet{Zuo1993}, we also use $R\equiv e^{\tau_{\rm eff}}=(1-D_A)^{-1}$, the ratio of the continuum to the mean transmitted flux. For the continuum, we adopt the power law $f_\lambda\propto\lambda^\beta$ measured for the full stack at each redshift (Section~\ref{sec:results}) and fit only its normalization to each stack, using the same continuum windows between 1268 and 1833~\AA\null. Using one continuum shape per redshift avoids fitting the noisier protocluster stacks separately; with the protocluster stacks' own slopes, $D_A$ changes by $-0.01$ at $z\approx3.1$ and $+0.09$ at $z\approx2.4$. Uncertainties come from 500 Monte Carlo realizations in which each pixel is perturbed by its bootstrap error and $\beta$ by its uncertainty.

At $z\approx3.1$, the blue window corresponds to \ion{H}{1} absorbers at $z\approx2.80$--3.02, i.e., $\approx$100--330~cMpc in front of the LAEs, and at $z\approx2.4$ to absorbers at $z\approx2.18$--2.36, $\approx$110--360~cMpc in front; it therefore samples the foreground IGM far beyond the protoclusters themselves, whose cores have effective diameters of $\approx$6--13~cMpc at $z\sim2$, depending on the mass of the descendant cluster, and somewhat larger at higher redshift \citep{Chiang2013}, and whose full progenitor regions, containing 90\% of the eventual cluster mass, extend over $\sim35\,h^{-1}$~cMpc \citep{Muldrew15}.

\begin{table*}[ht]
\centering
\caption{Ly$\alpha$ flux decrement in the 1120--1185~\AA\ window for the protocluster and full stacks}
\label{tab:igm}
\begin{tabular}{lcccccc}
\hline\hline
 & \multicolumn{3}{c}{$z\approx3.1$} & \multicolumn{3}{c}{$z\approx2.4$} \\
Sample & $R$ & $D_A$ & $\tau_{\rm eff}$ & $R$ & $D_A$ & $\tau_{\rm eff}$ \\
\hline
Protocluster & $2.17\pm0.34$ & $0.54\pm0.07$ & $0.78\pm0.16$ & $1.45\pm0.17$ & $0.31\pm0.08$ & $0.37\pm0.12$ \\
Full & $1.75\pm0.15$ & $0.43\pm0.05$ & $0.56\pm0.08$ & $1.35\pm0.11$ & $0.26\pm0.06$ & $0.30\pm0.08$ \\
\citet{Madau1995} & $1.49$ & $0.33$ & $0.40$ & $1.24$ & $0.20$ & $0.22$ \\
\citet{FaucherGiguere2008} & $1.46$ & $0.31$ & $0.38$ & $1.21$ & $0.17$ & $0.19$ \\
\hline
\end{tabular}
\tablecomments{The continuum is a power law with the slope of the full stack at each redshift (Section~\ref{subsec:igm_abs}). The last two rows give the mean-IGM expectation for the same window; because the stellar continuum lies below the power law in this window, the stacked values are expected to exceed them by $\approx0.1$ in $D_A$.}
\end{table*}

Table~\ref{tab:igm} lists $R$, $D_A$, and $\tau_{\rm eff}$ at both redshifts, together with the mean-IGM expectation for the same window from \citet{Madau1995} and \citet{FaucherGiguere2008}. The full stacks give $D_A=0.43\pm0.05$ at $z\approx3.1$ and $0.26\pm0.06$ at $z\approx2.4$. The increase between the two redshifts, 0.17, is close to the $\approx$0.14 expected for the mean IGM, but both values exceed the expectations by $\approx$0.1. Such an offset is expected, because the stellar continuum at 1120--1185~\AA\ lies below a power-law extrapolation from longer wavelengths, owing to photospheric absorption (e.g., \ion{C}{3}~$\lambda1176$) and the wings of stellar Ly$\alpha$ absorption \citep[e.g.,][]{SB99}. This offset is present in both the protocluster and full stacks and largely cancels in their comparison if their stellar populations are similar. The younger, more metal-poor population that FiCUS favors for the $z\approx3.1$ protocluster stack (Section~\ref{subsec:FiCUS}) should have weaker photospheric and stellar Ly$\alpha$ absorption, so, if anything, the protocluster excess reported below is underestimated. At $z\approx3.1$, the protocluster stack gives $D_A=0.54\pm0.07$, higher than the full stack by $0.11\pm0.08$ ($1.4\sigma$). These uncertainties treat each LAE as independent; because the 151 protocluster LAEs at $z\approx3.1$ reside in five protoclusters, LAEs within the same protocluster share nearly the same foreground sightline, and the true uncertainty is likely larger.

Because the gas absorbing in this window lies $\gtrsim100$~cMpc in front of the protoclusters, where its correlation with the protocluster overdensity is expected to be weak, this excess need not be physically associated with the protoclusters; with only five protoclusters contributing, it may also reflect sample variance in the foreground IGM along a small number of sightlines.

Enhanced \ion{H}{1} absorption associated with the protoclusters themselves has been reported on smaller scales: Ly$\alpha$ forest tomography (e.g., \citealt{Lee2016}) reveals deep absorption troughs coincident with known protocluster regions, while cosmological simulations \citep[e.g.,][]{Miller2021} demonstrate a weak anti-correlation between Ly$\alpha$ transmission and protocluster galaxy overdensity, except within a few comoving Mpc where localized IGM ionization can modulate the trend.

In our stacks, the smallest scales we can probe lie in the region immediately blueward of Ly$\alpha$. Gas closer than $\approx$15~cMpc cannot be probed in this way: at $z\approx3.1$, 1~cMpc corresponds to $\approx$75~km~s$^{-1}$, so absorption within a few cMpc of the LAEs would fall within $\approx$1.5~\AA\ of the systemic wavelength, and absorption within $\approx$15~cMpc within $\approx$5~\AA\ of it ($\lambda_{\rm rest}\gtrsim1210$~\AA), where the blue side of the Ly$\alpha$ emission line itself dominates the stacked spectrum and makes any measurement of absorption unreliable. At $\lambda_{\rm rest}=1205.5$--1210.0~\AA, which corresponds to $\approx$15--30~cMpc in front of the LAEs given the $\approx$200~km~s$^{-1}$ Ly$\alpha$ velocity offset (Section~\ref{subsec:v_offset}), outside the protocluster cores but possibly within their outer progenitor regions \citep{Chiang2013, Muldrew15}, and comparable to the $\approx15h^{-1}$~cMpc scale of \citet{cai16}, the protocluster stack also shows slightly deeper absorption than the full stack. Although this difference is of low statistical significance and is sensitive to the continuum placement near Ly$\alpha$ and to interstellar \ion{Si}{3}~$\lambda1206.5$ absorption, it is in the same sense as the enhanced absorption found in and around protoclusters by these studies.

At $z\approx2.4$, the protocluster stack gives $D_A=0.31\pm0.08$, only $0.05\pm0.08$ above the full stack. The LAF region is noisier at this redshift (by roughly a factor of two at $\lambda_{\rm obs}\approx4100$~\AA, i.e., $\lambda_{\rm rest}\approx1190$~\AA; see the noise spectra in Figure~\ref{fig:ODIN_stacks}), and the mean decrement, and hence any environmental excess, is expected to be smaller. The protocluster value also depends on the adopted continuum slope: with the protocluster stack's own $\beta$, $D_A=0.40$. Deeper observations and/or larger samples will be required to establish whether the $z\approx3.1$ trend persists to lower redshift.

In summary, the foreground IGM toward protocluster LAEs at $z\approx3.1$ shows tentatively stronger Ly$\alpha$ absorption than toward the full sample ($1.4\sigma$), with no significant difference at $z\approx2.4$. Because member LAEs probe only the gas in front of them, \ion{H}{1} within the protoclusters themselves is more directly traced by background sources whose sightlines pass through the protocluster volume, as in Ly$\alpha$ forest tomography \citep[e.g.,][]{Lee2016}.

\section{Discussion}\label{sec:Discussion}
\begin{figure*}[th!]
\centering
\includegraphics[width=1.0\textwidth]{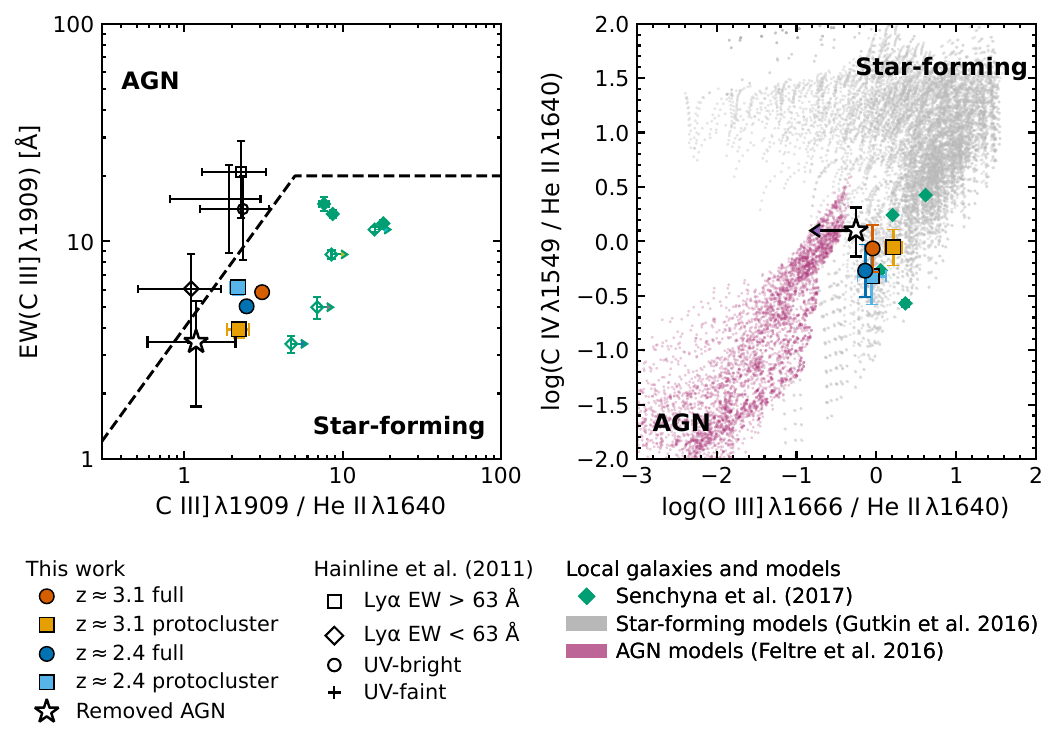}
                     \caption{UV diagnostics for star-forming vs. AGN-powered ionization. \emph{Left:} EW(\ion{C}{3}]$\lambda1909$) vs \ion{C}{3}]$\lambda1909$/\ion{He}{2}$\lambda1640$; dashed line marks the AGN/star-forming boundary \citep{Nakajima2018}. \emph{Right:} \ion{C}{4}$\lambda1549$/\ion{He}{2}$\lambda1640$ vs. \ion{O}{3}]$\lambda1666$/\ion{He}{2}$\lambda1640$, with background points showing grids of CLOUDY photoionization models for star-forming \citep[gray;][]{Gutkin2016} and AGN  \citep[purple;][]{Feltre2016} sources. Comparison points from LBG-selected AGN \citep[black open symbols;][]{hainline11} and low-$z$ metal-poor star-forming galaxies \citep[green diamonds;][]{Senchyna2017} are also shown. In both panels, our $z\approx 2.4$ (blue) and $z\approx 3.1$ (orange) stacks (circles: full; squares: protocluster), shown as dust-corrected line-flux ratios (Section~\ref{subsec:AGN}), fall within the star-forming loci, consistent with ionization by massive stars rather than AGN\null. The open star is the stack of the LAEs removed as AGN (Section~\ref{subsec:AGN}); in the right panel, its \ion{O}{3}]/\ion{He}{2} is a $2\sigma$ upper limit. It is converted in the same way as our stacks; the \citet{hainline11} points are EW ratios. \ion{C}{3}]~$\lambda1909$ and \ion{C}{4}~$\lambda1549$ denote the $\lambda\lambda1907,1909$ and $\lambda\lambda1548,1550$ doublets.}
\label{fig:UV_diag}
\end{figure*}

\subsection{AGN Contamination}\label{subsec:AGN}

Using the nebular and wind lines discussed in Section~\ref{subsec:NebEmi}, we assess potential AGN contamination in our sample using two UV diagnostic diagrams that distinguish star-forming from AGN-powered systems \citep[][see also \citealt{Prescott2009} and references therein for low-metallicity gas]{Senchyna2019, Nakajima2018}. Like the optical Baldwin--Phillips--Terlevich (BPT) diagram \citep{Baldwin1981}, which separates star-forming galaxies from AGN using the [\ion{O}{3}]~$\lambda5007$/H$\beta$ and [\ion{N}{2}]~$\lambda6584$/H$\alpha$ ratios, these diagnostics probe the hardness of the ionizing radiation field and the excitation conditions in the ionized gas. The left panel of Figure~\ref{fig:UV_diag} shows the equivalent width of \ion{C}{3}] versus the \ion{C}{3}]/\ion{He}{2} ratio, while the right panel shows \ion{C}{4}/\ion{He}{2} versus \ion{O}{3}]/\ion{He}{2}. For comparison, we include measurements of narrow-line AGN among $z\approx3$ LBGs \citep{hainline11} and metal-poor local star-forming galaxies \citep{Senchyna2017}, together with photoionization model predictions for AGN \citep{Feltre2016} and star-forming galaxies \citep{Gutkin2016}. For our stacks, we convert the EWs in Table~\ref{tab:ew_offsets} to line fluxes with the local continuum of each stack (Section~\ref{subsec:Ly_EW}) and correct the line ratios for internal dust using the \citet{Cardelli1989} extinction curve with $R_V=3.1$ and the $E(B-V)$ of our FiCUS fits with the \citet{R16} curve (the mean of the \textsc{Starburst99} and BPASS values; Table~\ref{tab:ficus_summary_combined}); the stack of the removed AGN (see below), which has no FiCUS fit, is converted in the same way with the mean $E(B-V)$ of our four stacks. 

Unlike the optical BPT ratios, these UV ratios involve lines that are well separated in wavelength, so they depend on the reddening correction. For the $E(B-V)\lesssim0.2$ of our stacks, the correction changes $\log$(\ion{C}{3}]/\ion{He}{2}) by $+0.02$~dex for the \citet{Cardelli1989} curve, whose 2175~\AA\ bump affects \ion{C}{3}], and would instead change it by $-0.04$ to $-0.06$~dex for curves without a bump: that of \citet{Calzetti2000}, with the same $E(B-V)$, or that of the Small Magellanic Cloud (SMC; \citealt{SMC}), with the $E(B-V)$ of our SMC fits. The corresponding changes to \ion{C}{4}/\ion{He}{2} and \ion{O}{3}]/\ion{He}{2} are $\le0.03$~dex, and the \ion{C}{3}] EW is unaffected. These shifts are much smaller than the separation between our stacks and the AGN models in Figure~\ref{fig:UV_diag}, so the choice of dust curve does not affect our conclusions.

The \citet{hainline11} points are EW ratios, which equal flux ratios only for a continuum that is flat in $f_\lambda$; for our stacks, the conversion to flux ratios and the dust correction together lower $\log$(\ion{C}{3}]/\ion{He}{2}) by 0.04--0.20~dex and change the other two ratios by $\le0.07$~dex. We did not correct the spectra for Milky Way foreground extinction, which is small toward both fields ($E(B-V)\lesssim0.03$; \citealt{SFD98}); because our stacks are in arbitrary flux units, only its differential effect across the observed wavelengths matters, which changes these line ratios by $<0.01$~dex, the UV slopes $\beta$ by $\lesssim0.1$, and $D_A$ by $\lesssim0.03$, equally for the protocluster and full stacks.

At both redshifts, the full and protocluster stacks lie firmly within the star-forming regime in both diagnostic diagrams, with no evidence that AGN dominate their UV line emission. In the \ion{C}{3}] EW vs \ion{C}{3}]/\ion{He}{2} diagram, the stacks show relatively weak \ion{C}{3}] emission ($\sim4$--$6$~\AA) compared with type~II AGN composites, while their line ratios are consistent with stellar photoionization models. Independently, the \ion{C}{4}/\ion{He}{2}--\ion{O}{3}]/\ion{He}{2} diagnostic shown in the right panel places all stacks among the star-forming models and well separated from the AGN model locus, primarily because of their higher \ion{O}{3}]/\ion{He}{2} ratios: $\log$(\ion{O}{3}]/\ion{He}{2})~$\approx-0.14$ to $+0.21$, whereas AGN models with similar \ion{C}{4}/\ion{He}{2} have $\log$(\ion{O}{3}]/\ion{He}{2})~$\lesssim-0.5$. Together, these diagnostics indicate that the observed high-ionization UV lines can be explained by stellar ionizing sources without requiring a significant AGN contribution. Although some individual galaxies may host AGN, any residual AGN emission is therefore unlikely to dominate the composite spectra. 

This is not surprising: LAEs are mostly low-mass, low-dust galaxies \citep[e.g.,][]{Gawiser2006, Guaita2011}, and we removed the AGN identified in the X-ray, mid-IR, and radio data (Section~\ref{subsec:LAE_selection}). To test whether these diagnostics would reveal AGN in our data, we stacked these removed AGN in the same way as our samples, combining both redshifts, and measured their lines with the same methods, fixing the velocity and width of the \ion{O}{3}] doublet to those of the full stacks; uncertainties are from bootstrap resampling of the AGN. Because these objects are brighter in the continuum than typical LAEs, we compare them with stacks of non-AGN LAEs matched in continuum S/N. The AGN stack has the same Ly$\alpha$ and \ion{C}{3}] EWs as the matched stacks, but \ion{C}{4} emission about four times stronger ($W_0=2.4\pm 1.0$~\AA\ versus $0.6\pm 0.5$~\AA) and no detectable \ion{O}{3}]~$\lambda1666$ ($W_0=-0.2\pm0.5$~\AA\ versus $0.8\pm0.5$~\AA). Its \ion{C}{3}]/\ion{He}{2} ratio, $1.2^{+0.9}_{-0.6}$, is also below the 2.2--3.1 of our LAE stacks. In the right panel of Figure~\ref{fig:UV_diag} (open star), $\log$(\ion{C}{4}/\ion{He}{2})~$=0.1\pm0.2$ and $\log$(\ion{O}{3}]/\ion{He}{2})~$<-0.25$ ($2\sigma$), values reached by all of the AGN models but by only $\approx$6\% of the star-forming models at this \ion{C}{4}/\ion{He}{2}. In the left panel, its weak \ion{C}{3}] keeps it below the boundary. The right-hand diagnostic therefore separate the identified AGN from the LAE stacks, and neither our full nor our protocluster stacks show these signatures.

\begin{table*}[hbt!]
\centering
\caption{Summary of FiCUS spectral fitting of the full and protocluster stacks\tablenotemark{$\dagger$}}
\label{tab:ficus_summary_combined}
\small
\setlength{\tabcolsep}{4pt}
\begin{tabular}{lcccccccc}
\hline\hline
 & \multicolumn{4}{c}{Full stack} & \multicolumn{4}{c}{Protocluster stack} \\
\cmidrule(lr){2-5}\cmidrule(lr){6-9}
Model & $\chi^2$ & Age (Myr) & $Z$ ($Z_{\odot}$) & $E(B-V)$ & $\chi^2$ & Age (Myr) & $Z$ ($Z_{\odot}$) & $E(B-V)$ \\
\hline
\multicolumn{9}{c}{$N419$ LAEs ($z \approx 2.4$)} \\
\hline
Starburst99 + R16 & 1.81 & $15.41 \pm 5.63$ & $0.14 \pm 0.03$ & $0.137 \pm 0.017$ & 1.68 & $9.17 \pm 3.63$ & $0.23 \pm 0.03$ & $0.138 \pm 0.017$ \\
Starburst99 + SMC & 1.78 & $14.37 \pm 5.27$ & $0.12 \pm 0.05$ & $0.057 \pm 0.027$ & 1.93 & $8.95 \pm 3.12$ & $0.26 \pm 0.07$ & $0.059 \pm 0.019$ \\
BPASS + R16 & 1.62 & $11.41 \pm 2.63$ & $0.18 \pm 0.03$ & $0.139 \pm 0.017$ & 1.57 & $12.93 \pm 2.63$ & $0.10 \pm 0.03$ & $0.120 \pm 0.017$ \\
BPASS + SMC & 1.67 & $10.23 \pm 3.83$ & $0.21 \pm 0.04$ & $0.062 \pm 0.025$ & 1.69 & $12.02 \pm 3.56$ & $0.09 \pm 0.05$ & $0.065 \pm 0.028$ \\
\hline
\multicolumn{9}{c}{$N501$ LAEs ($z \approx 3.1$)} \\
\hline
Starburst99 + R16 & 1.80 & $7.70 \pm 2.57$ & $0.23 \pm 0.04$ & $0.193 \pm 0.007$ & 1.32 & $3.20 \pm 1.23$ & $0.16 \pm 0.03$ & $0.195 \pm 0.004$ \\
Starburst99 + SMC & 1.75 & $7.71 \pm 2.29$ & $0.21 \pm 0.04$ & $0.073 \pm 0.003$ & 1.50 & $3.32 \pm 1.23$ & $0.17 \pm 0.04$ & $0.074 \pm 0.009$ \\
BPASS + R16 & 1.65 & $12.06 \pm 2.06$ & $0.23 \pm 0.03$ & $0.209 \pm 0.007$ & 1.26 & $4.65 \pm 2.24$ & $0.14 \pm 0.02$ & $0.207 \pm 0.003$ \\
BPASS + SMC & 1.88 & $13.03 \pm 2.07$ & $0.25 \pm 0.03$ & $0.078 \pm 0.002$ & 1.24 & $4.55 \pm 2.95$ & $0.15 \pm 0.07$ & $0.078 \pm 0.007$ \\
\hline
\end{tabular}
\tablenotetext{\dagger}{R16 denotes the \citet{R16} attenuation curve, and SMC the Small Magellanic Cloud extinction curve \citep{SMC}.}
\end{table*}

\subsection{Stellar Population Modeling with FiCUS}\label{subsec:FiCUS}

We constrain the stellar populations underlying our stacked spectra using \emph{Fitting the Continuum of UV Spectra} (FiCUS: \citealt{FiCUS22,Saldana-Lopez2023}). FiCUS fits the rest-frame UV continuum together with age- and metallicity-sensitive stellar features over 1200--1850~\AA\ \citep[][]{Chisholm2019}. These include photospheric lines of hot O stars, such as \ion{O}{4}~$\lambda1342$ and \ion{S}{5}~$\lambda1502$, and parts of the stellar-wind profiles discussed in Section~\ref{subsec:NebEmi}, dominated by O stars: the \ion{N}{5}~$\lambda1240$ absorption trough and the broad \ion{C}{4}~$\lambda\lambda1548,1550$ emission. Interstellar features and nebular lines other than \ion{C}{4} are masked, as is the \ion{C}{4} absorption trough, in which wind and interstellar absorption are blended (Section~\ref{subsec:IS}); the narrow nebular \ion{C}{4} peaks used in Section~\ref{subsec:v_offset} lie on the fitted wind emission and are not masked separately.

We adopt both \textsc{Starburst99} \citep{SB99} and BPASS \citep{BPASS} single-burst models, each paired with either the \citet{R16} attenuation curve or the SMC extinction curve \citep{SMC}. We assume a \citet{Kroupa} initial mass function with a 100~$M_\odot$ upper cutoff and consider ages of 1--40~Myr and metallicities of 0.05--1.0~$Z_\odot$. The resulting best-fit parameters are summarized in Table~\ref{tab:ficus_summary_combined}. Because the upper mass cutoff is fixed in all fits, the inferred ages partly reflect this assumption: the stellar-wind features that favor the youngest ages arise in the most massive stars, so a higher upper mass limit, or one that increases at low metallicity, would allow somewhat older populations to reproduce the same features. A metallicity-dependent upper mass limit could therefore account for part of the age difference between the more metal-poor protocluster stack and the full stack discussed below.

The FiCUS fits consistently favor young stellar populations, with characteristic ages of only a few to $\sim15$~Myr across our redshift and environment subsamples. This interpretation is independently supported by the \ion{He}{2}~$\lambda1640$ profiles discussed in Section~\ref{subsec:NebEmi}. The narrow, sharply peaked \ion{He}{2} emission (Figure~\ref{fig:z_HeII_CIII}, left) favors a nebular origin associated with young, massive stars over the broader stellar-wind emission expected from more evolved Wolf-Rayet stars. These are the ages of the single-burst models that best match the UV spectra, which are dominated by the most massive, short-lived stars; they are therefore UV-luminosity-weighted ages of the most recent star formation, not the ages of the galaxies. They should also not be confused with ages from broad-band SED fitting, which are usually much older because they are set largely by the rest-frame optical light of longer-lived stars and by the assumed star-formation history, and so reflect star formation over the past few hundred Myr or more \citep[e.g.,][]{Lemaux2020, Firestone2025}; the UV features we fit arise in O and early B stars, which live only a few to a few tens of Myr.

The stacked LAEs did not all begin forming stars $\sim10$~Myr ago: most LAEs are observed during the strongest burst of star formation in their history \citep{Firestone2025, Firestone2026}, which produces such young spectral ages even when the galaxies also contain older stars, and our inverse-variance-weighted stacks further favor the UV-brightest LAEs. These short burst ages also set how the two redshift samples should be compared. In our adopted cosmology, the cosmic time between $z\approx3.1$ and $z\approx2.4$ is $\approx$0.6~Gyr, about 40 times longer than the oldest ages we infer. The $z\approx2.4$ stacks therefore do not show the $z\approx3.1$ LAEs at a later stage of the same bursts; they sample star-forming episodes that began long after those seen at $z\approx3.1$, whether in the same galaxies or in different ones. 

The clearest environmental difference occurs at $z\approx 3.1$. The full stack yields ages of 7--13~Myr and $Z\sim0.21$--$0.25~Z_\odot$, whereas the protocluster stack favors a younger and more metal-poor population, with ages of $\sim3$--5~Myr and $Z\sim0.14$--$0.17~Z_\odot$. In each of the four model combinations, the age difference is 1.6--2.4$\sigma$ and the metallicity difference 0.7--2.5$\sigma$; because all four fits use the same spectra, they are not independent confirmations. This younger protocluster population is consistent, albeit with large uncertainties, with the deeper \ion{C}{4} P-Cygni absorption trough seen in the protocluster stack (Section~\ref{subsec:NebEmi}), which may indicate a greater contribution from young, massive stars and their winds. Because the \ion{C}{4} absorption component is excluded from the FiCUS fit, it does not drive the age difference inferred by FiCUS. The amount of dust reddening, constrained by the spectral slope, is nearly identical in both samples.

At $z\approx2.4$, the full stack yields ages of 10--15~Myr and $Z\sim0.12$--$0.21~Z_\odot$. The environmental differences are smaller and more model-dependent than at $z\approx3.1$: \textsc{Starburst99} favors a younger but somewhat more metal-rich protocluster population, whereas BPASS gives comparable ages and lower metallicities. The BPASS models provide a slightly better goodness of fit. Overall, the FiCUS fits generally favor younger stellar populations at $z\approx3.1$ than at $z\approx2.4$, with the strongest evidence for an environmental difference occurring at $z\approx3.1$.

If real, younger and more metal-poor protocluster LAEs at $z\approx3.1$ would suggest that galaxies in these overdense regions are caught in an early, rapidly rising phase of star formation, as expected if gas accretion and interactions are enhanced in assembling protoclusters \citep[e.g.,][]{Overzier2016, Chiang2017}. Because the FiCUS ages are UV-weighted ages of the most recent burst rather than formation ages, the result indicates that protocluster LAEs are observed, on average, earlier in their current bursts than LAEs in the full sample, which is dominated by field galaxies. Protocluster members are expected to remain in these growing structures and end up in galaxy clusters by $z=0$ \citep{Chiang2013, Overzier2016}; as their bursts age and enrich the gas, what changes is whether they are selected as LAEs, since Ly$\alpha$ emission fades as a burst ages and dust builds up \citep[e.g.,][]{Ouchi2020}. 

Studies of other protoclusters at $z\sim2$--3 find that members are brighter in Ly$\alpha$ and the UV continuum \citep{Shi19}, host massive starbursts \citep{Koyama2013}, or, in a protocluster at $z=2.3$, are older and more massive than field galaxies \citep{Steidel2005}. Together with our results, this suggests that the stellar populations of protocluster galaxies change rapidly over this epoch. Faster gas accretion in the assembling structures would drive such rapid change: in semi-analytic models, star formation in protoclusters peaks $\approx$0.7~Gyr earlier than in the field and declines faster afterward \citep{Muldrew2018}, and star-forming galaxies in overdense regions at $z\approx2.3$--2.5 are more metal-poor than field galaxies of the same stellar mass, which has been attributed to the accretion of pristine gas \citep{Chartab2021, PerezMartinez2024}, in line with the lower metallicity we infer for the $z\approx3.1$ protocluster stack. This faster evolution could also explain why the difference is weaker or absent at $z\approx2.4$; the smaller protocluster sample at $z\approx2.4$ (101 LAEs) and sample variance among the eight structures may also contribute. Independently, JWST imaging shows that ODIN LAEs are compact and have elevated recent star formation, with Ly$\alpha$ EW correlating with the ratio of the instantaneous to the 100~Myr-averaged star formation rate \citep{Im2026}, consistent with the young, UV-weighted ages we infer.

The ranges of stellar population ages and metallicities are in broad agreement with those for HETDEX LAEs (10--12~Myr with \textsc{Starburst99}, 14--15~Myr with BPASS) reported by \citet{Davis23}; however, the best-fit values for the $z\approx3.1$ protocluster LAEs favor somewhat younger and more metal-poor populations than those of the HETDEX LAEs.

\subsection{Ly$\alpha$ Velocity Offsets and Scatter}\label{subsec:v_offset}

Ly$\alpha$ emission is known to be redshifted relative to the systemic velocity due to resonant scattering and radiative transfer effects \citep[e.g.,][]{Shapley2003, Verhamme2006, Steidel2010, Erb2014}. Using the same DESI data, \citet{AnnaSofia2025} found that this offset increases slightly with LAE overdensity at $z\approx3.1$, from $\approx$160 to $\approx$200~km~s$^{-1}$ between low and high $\delta_{\rm LAE}$, rather than between protocluster members and non-members. These values are the asymptotes of a logistic fit, with its midpoint at $\delta_{\rm LAE}\approx1$, to ten percentile bins of $\approx$190 galaxies each; the increase is driven mainly by the two highest-$\delta_{\rm LAE}$ bins, and the systemic redshift is set by a joint fit to \ion{He}{2} and \ion{O}{3}] (see below). Because the nebular lines are too faint to give systemic redshifts for individual spectra and our stacking is based on {\tt VI\_Z} (Section~\ref{subsec:photo}), the offsets in our stacks are measured relative to Ly$\alpha$; in Section~\ref{subsec:zELDA}, we instead estimate a systemic redshift for each galaxy from its Ly$\alpha$ profile with \texttt{zELDA}. Here we therefore also use nebular lines to estimate the Ly$\alpha$ velocity offset from systemic, but we compare protocluster members with the full sample at both $z\approx3.1$ and 2.4, using four nebular lines.

We measure the offsets by fixing the Ly$\alpha$ peak at 1215.67~\AA\ in each stack and fitting each nebular line with a Gaussian to determine its centroid. For the \ion{C}{3}] and \ion{C}{4} doublets, we fit both components simultaneously with two Gaussians. We fit \ion{O}{3}]~$\lambda\lambda1661,1666$ in the same way but with independent centroids, keeping a common width and masking the neighboring \ion{Al}{2}~$\lambda1671$ absorption. The weaker $\lambda1661$ component is detected only in the full stacks, where its offset agrees with that of $\lambda1666$; the $\lambda1666$ offsets from this fit agree with those from a single Gaussian to within 10~km~s$^{-1}$. Although \ion{C}{4} also has a stellar-wind P-Cygni component (Section~\ref{subsec:NebEmi}), its emission peaks are narrow and resolve the doublet, so they trace a nebular contribution at the systemic redshift; excluding \ion{C}{4} leaves the characteristic offset unchanged and the protocluster and full stacks consistent ($+17\pm52$ and $+1\pm52$~km~s$^{-1}$ at $z\approx3.1$ and 2.4). Ly$\beta$ absorption is also clearly detected at $z\approx3.1$, but it lies outside the usable wavelength range of the $z\approx2.4$ stacks (Section~\ref{sec:stacking}). 

Absorption by unrelated foreground gas falls at different rest wavelengths in different spectra and averages into a smooth decrement in the stack, so a distinct Ly$\beta$ feature at the rest wavelength must arise in \ion{H}{1} associated with the LAEs themselves, in their ISM or CGM \citep[e.g.,][]{Steidel2010}. Because this gas may be outflowing, Ly$\beta$ would be only an approximate tracer of the systemic redshift, so we do not use it in the offset measurements. Table~\ref{tab:ew_offsets} lists the offsets of the four nebular lines for each redshift and environment subsample. Uncertainties are estimated from 500 Monte Carlo realizations, in which each pixel is perturbed by a Gaussian deviate scaled to the bootstrapped error stack and the full measurement procedure is repeated. The standard deviation of the resulting offset distribution is adopted as the 1$\sigma$ uncertainty.

The velocity offsets measured independently from \ion{C}{3}], \ion{He}{2}, \ion{O}{3}]~$\lambda\lambda1661,1666$, and \ion{C}{4} are broadly consistent across the environments and redshifts at the $1\sigma$ level: averaged with inverse-variance weights over the four lines (using $\lambda1666$ for \ion{O}{3}]), the protocluster stacks differ from the full stacks by $-17\pm40$ and $-27\pm40$~km~s$^{-1}$ at $z\approx3.1$ and $z\approx2.4$ respectively. These uncertainties are comparable to the full range of the trend that \citet{AnnaSofia2025} report at $z\approx3.1$ ($\approx$40~km~s$^{-1}$ between low and high $\delta_{\rm LAE}$), so our stacks cannot test it. Our comparison also differs from theirs in two ways. First, we compare protocluster members with the full sample, which includes them and spans all densities, so the difference their trend predicts between our two stacks is somewhat smaller. Second, we fit each line independently, whereas \citet{AnnaSofia2025} fit \ion{He}{2} and \ion{O}{3}] together, with the wavelengths of the lines fixed relative to one another and only a common shift left free, which reduces the uncertainty of the offset. At $z\approx3.1$, excluding \ion{C}{4} gives a difference of $+17\pm52$~km~s$^{-1}$ (see above), and using only \ion{He}{2} and \ion{O}{3}], the lines they used, gives $+41\pm67$~km~s$^{-1}$, both in the same sense as their trend.

Taking the median of these measurements, we infer a characteristic Ly$\alpha$ velocity offset of $\sim210$~km~s$^{-1}$ across our stacks. Our result agrees with the $170$--$250$~km~s$^{-1}$ reported for LAEs in the literature \citep[e.g.,][]{Erb2014, Muzahid2020, Davis23} and is somewhat smaller than the $\approx230$--270~km~s$^{-1}$ that \citet{Chan2026} measure from \ion{He}{2}, \ion{O}{3}], and \ion{C}{3}] for their more Ly$\alpha$-luminous DESI LAEs. These LAE offsets are generally smaller than the $\sim500$--$650$~km~s$^{-1}$ range typical of LBGs \citep[e.g.,][]{Shapley2003, Steidel2018}. The larger offsets in LBGs are generally attributed to stronger Ly$\alpha$ radiative transfer effects associated with higher \ion{H}{1} column densities and/or more vigorous outflows \citep[e.g.,][]{Shapley2003, Verhamme2015, Verhamme2018}.

Our data also constrain the galaxy-to-galaxy scatter in the Ly$\alpha$ offset from systemic, which broadens every line in stacks aligned on Ly$\alpha$ (Section~\ref{subsec:NebEmi}). The \ion{C}{3}] profiles and the \ion{He}{2} core remain narrow in our stacks, and the \ion{C}{3}] and \ion{C}{4} doublets are resolved (Figures~\ref{fig:z_HeII_CIII} and \ref{fig:z_NV_SiV_CIV}). A two-Gaussian fit to the \ion{C}{3}] doublet gives $\sigma\approx0.65$--0.69~\AA\ ($\approx100$--110~km~s$^{-1}$) per component in the full stacks. This width combines the instrumental resolution ($\sigma\approx30$~km~s$^{-1}$ in the rest frame), the intrinsic widths of the nebular lines (median $\sigma\approx54$~km~s$^{-1}$ for LAEs; \citealt{Erb2014}), and the scatter in the Ly$\alpha$ offset, together with errors in the VI redshifts. Two components separated by 2.05~\AA\ ($320$~km~s$^{-1}$ at 1908~\AA) would merge if each had $\sigma\gtrsim1.0$~\AA\ ($\approx160$~km~s$^{-1}$); subtracting the instrumental and intrinsic widths in quadrature, the scatter in the Ly$\alpha$ offset must therefore be $\lesssim150$~km~s$^{-1}$, and the measured widths imply a smaller value still. Allowing for the unequal strengths of the two components and the noise in the stacks, we adopt $\lesssim150$--200~km~s$^{-1}$ as a conservative upper limit. These narrow features therefore point to relatively coherent gas kinematics and a tight correspondence between $z_{\mathrm{Ly}\alpha}$ and $z_{\mathrm{sys}}$ within the LAE population.

These measurements refer to the light within the DESI fibers (1.5\arcsec\ diameter, $\approx$11--12~kpc at the LAE redshift), which capture most of the UV continuum and nebular emission of these compact galaxies but only the inner parts of their extended Ly$\alpha$ halos. Because Ly$\alpha$ profiles vary with radius, offsets and line widths measured through apertures of different sizes, as in the comparison samples, need not agree exactly.

\subsection{Velocity Offsets Inferred from \texttt{zELDA}}\label{subsec:zELDA}
The shape of the Ly$\alpha$ line profile is sensitive to the kinematics, distribution, and geometry of neutral gas in and around galaxies \citep[e.g.,][]{Verhamme2006, Gronke2015, Gronke2016}. Since Ly$\alpha$ is clearly detected in every galaxy in our sample, we use the \texttt{zELDA} algorithm \citep{FLAREON2019, GurungLopez25} to independently estimate systemic redshifts and measure Ly$\alpha$ velocity offsets for individual galaxies. This serves two purposes. It is a cross-check of the offsets inferred from the stacked nebular lines (Section~\ref{subsec:v_offset}), and it provides new information: a systemic-redshift estimate for every LAE, including the large majority whose nebular lines are undetected individually, which lets us stack on systemic redshift and compare environments directly.

Leveraging radiative-transfer grids generated with \texttt{LyaRT}\footnote{\url{https://github.com/aaorsi/LyaRT}} code, the \texttt{zELDA} framework models Ly$\alpha$ transfer through an expanding shell. Incorporating neutral hydrogen column density, outflow velocity, Doppler broadening, dust opacity, and intrinsic line properties, these models train deep neural networks that infer systemic redshifts directly from observed Ly$\alpha$ profiles. Numerical uncertainty estimates are obtained through MCMC and Monte Carlo implementations. Known systemic redshifts for $\sim$ 100 test LAEs are recovered to within $\sim$0.3~\AA\ ($\sim$75~km~s$^{-1}$; \citealt{GurungLopez2021}) using this approach.

To estimate the Ly$\alpha$ velocity offset from the systemic redshift, we construct additional composite spectra following the stacking procedure described in Section \ref{sec:stacking}, but using $z_{\rm zELDA}$, the inferred systemic redshift from \texttt{zELDA}, in place of VI redshift for the rest-frame alignment of each galaxy. Because this composite is aligned on systemic redshift, we measure the offset directly from its Ly$\alpha$ line rather than from the nebular lines used in Section~\ref{subsec:v_offset}: we fit a skew-normal profile, which describes the asymmetric stacked Ly$\alpha$ line better than a Gaussian, and take its peak relative to $\lambda_{{\rm Ly}\alpha}=1215.67$~\AA\ (unlike the $z_{\rm VI}$-based stacks, this composite's Ly$\alpha$ is not fixed at $\lambda_{{\rm Ly}\alpha}$). At $z\approx3.1$, the offsets are $+180.7\pm34$ and $+191.4\pm26$~km~s$^{-1}$ for the full and protocluster samples, respectively. At $z\approx2.4$, the corresponding values are slightly lower, $+161.3\pm21$ and $+161.9\pm36$~km~s$^{-1}$. The quoted $1\sigma$ uncertainties are the standard deviations over Monte Carlo realizations, as in Section~\ref{subsec:v_offset}.

Although these offsets are somewhat smaller than those inferred from the stacked nebular lines (Section~\ref{subsec:v_offset}; Table~\ref{tab:ew_offsets}), the two estimates are consistent within their uncertainties. Part of the difference likely arises because the two methods locate Ly$\alpha$ differently: the VI redshifts that set the alignment for the nebular-line offsets mark the observed Ly$\alpha$ peak, whereas \texttt{zELDA} infers the systemic redshift from the full Ly$\alpha$ profile. Gaussian fits instead give centroids $\approx$30--50~km~s$^{-1}$ larger in all four stacks, so the choice of profile shifts the absolute offsets but not the comparison between environments. The nebular lines in the \texttt{zELDA}-aligned stacks are no narrower than in the Ly$\alpha$-aligned stacks (\ion{C}{3}] $\sigma\approx0.67$--0.69~\AA, versus 0.65--0.69~\AA), suggesting that the errors in the individual \texttt{zELDA} redshifts are comparable to the scatter in the Ly$\alpha$ offsets that they correct.

In the \texttt{zELDA}-aligned stacks, the protocluster and full stacks differ by $+11\pm43$ and $+1\pm42$~km~s$^{-1}$ at $z\approx3.1$ and 2.4. As with the nebular lines, these uncertainties are too large to test the slight increase in offset with $\delta_{\rm LAE}$ that \citet{AnnaSofia2025} report (from $\approx$160 to $\approx$200~km~s$^{-1}$ between low and high $\delta_{\rm LAE}$, rather than between protocluster members and non-members); the $z\approx3.1$ difference is in the same sense as that increase. This comparison is also less sensitive to their trend than that of Section~\ref{subsec:v_offset}: \texttt{zELDA} infers each of the systemic redshifts from the shape of the Ly$\alpha$ profile, which \citet{AnnaSofia2025} find does not change with environment, so its offsets are expected to be similar in the two environments even if the offset measured from nebular lines increases with $\delta_{\rm LAE}$. Comparable \texttt{zELDA} offsets would therefore not argue against their trend, nor would they by themselves imply similar radiative transfer: the offset depends on the \ion{H}{1} column density, kinematics, and dust content, and need not trace the bulk motion of the gas \citep{Song2020, Yu2025}.

\section{Summary}\label{sec:con}

In this work, we have used DESI spectroscopy of $z\approx2.4$ and 3.1 ODIN LAEs to investigate the environmental dependence of the LAEs' population-averaged physical properties. After selecting LAEs whose redshifts were confirmed by visual inspection and removing known AGN, our sample consists of 4,168 LAEs. Using a combination of 2D surface density measurements and spectroscopic redshifts, we identify a sample of 252 LAEs that reside in 13  protoclusters (Section~\ref{sec:environment_of_LAE} and Figures~\ref{fig:N501_SDmap}, \ref{fig:N419COS_SDmap}, and \ref{fig:N419XMM_SDmap}). From the stacked spectra (Figures~\ref{fig:ODIN_stacks} and \ref{fig:ODIN_proto_stacks}), we clearly detect multiple nebular and wind lines as well as interstellar and intergalactic absorption. Our main findings are summarized as follows.

\begin{enumerate}

\item Utilizing the detections of nebular and wind lines, we assess potential AGN contamination (Section~\ref{subsec:AGN}, Figure~\ref{fig:UV_diag}). Both the full and protocluster samples lie firmly in the region occupied by high- and low-redshift star-forming galaxies. Together with the removal of the 38 AGN identified in the X-ray, mid-IR, and radio catalogs (Section~\ref{subsec:LAE_selection} and Table~\ref{tab:summary}), this suggests that the AGN that remain, which we estimate at $\approx$5--6\% of the final sample, do not dominate the composite spectra.

\item The average ODIN LAE spectrum shows the same features as the HETDEX LAE composite \citep{Davis23}, with somewhat weaker Ly$\alpha$ because HETDEX confirms only brighter Ly$\alpha$ emitters (Section~\ref{subsec:Ly_EW}). Compared with the more UV-luminous LBGs of \citet[][Figure~\ref{fig:ODIN_stacks}]{Shapley2003}, it has stronger Ly$\alpha$ and narrower emission lines. The latter may in part reflect the lower resolution of the LBG composite. Otherwise, both differences point to a common origin: LAEs are lower-mass galaxies with the smaller nebular velocity dispersions, which \citet{Erb2014} found go with smaller Ly$\alpha$ velocity offsets and, in turn, stronger Ly$\alpha$ emission, as expected if Ly$\alpha$ photons escape more easily. The UV continuum slopes do not clearly separate LAEs from these LBGs (Section~\ref{sec:results}). 

\item The stronger \ion{He}{2} emission in the coadded spectra of our LAEs implies a larger supply of He$^{+}$-ionizing photons than in the LBG composite, and its narrow core favors a nebular origin over Wolf--Rayet winds (Section~\ref{subsec:NebEmi}). The resolved \ion{C}{3}] doublet implies electron densities of $\log(n_e/{\rm cm^{-3}})\approx3.9$--4.1. FiCUS fits to stellar photospheric and wind features indicate that the spectra are dominated by young (3--15~Myr), metal-poor ($Z\sim0.1$--$0.3~Z_\odot$) stellar populations; these are UV-weighted ages of the most recent burst, not galaxy ages (Section~\ref{subsec:FiCUS}, Table~\ref{tab:ficus_summary_combined}).

\item The clearest hints of environmental effects are at $z\approx3.1$, where protocluster LAEs show deeper \ion{Si}{2}~$\lambda1260$ absorption ($2.6\sigma$; Section~\ref{subsec:IS}), marginally higher Ly$\alpha$ EWs ($\approx$27\%, $1.8\sigma$; Section~\ref{subsec:Ly_EW}), and tentatively stronger Ly$\alpha$ forest absorption in the foreground IGM ($1.4\sigma$; Section~\ref{subsec:igm_abs}) than the full sample; the higher EWs are consistent with the higher Ly$\alpha$ luminosities that \citet{AnnaSofia2025} find in the same data. At $z\approx2.4$, only the deeper \ion{Si}{2} absorption remains ($1.9\sigma$). The forest excess comes mostly from gas $\gtrsim100$~cMpc in front of the LAEs, which need not be associated with the protoclusters; a similar, low-significance excess 15--30~cMpc in front lies outside the protocluster cores but possibly within their outer regions.

\item At $z\approx3.1$, FiCUS modeling additionally suggests younger ($\approx$3--5 versus 7--13~Myr; 1.6--2.4$\sigma$) and more metal-poor stellar populations in the protocluster stack than in the full stack, indicating that protocluster LAEs are observed earlier in their current bursts; at $z\approx2.4$ the differences are smaller and model dependent. The younger ages are qualitatively consistent with the deeper P-Cygni absorption tentatively seen in wind features such as \ion{C}{4}, suggesting a greater contribution from young, massive stars in the protocluster stack.

\item Using multiple nebular lines, we find a characteristic Ly$\alpha$ velocity offset of $\approx$210~km~s$^{-1}$, consistent with previous measurements (Section~\ref{subsec:v_offset}); independent systemic redshifts estimated from individual Ly$\alpha$ profiles give similar offsets (Section~\ref{subsec:zELDA}).

\item Both \ion{C}{3}] and \ion{C}{4} are closely separated doublets, yet both are clearly resolved in the stack despite the lack of systemic redshifts for individual galaxies. From the width of the \ion{C}{3}] doublet, we estimate a conservative upper limit of $\sim$150--200~km~s$^{-1}$ on the galaxy-to-galaxy scatter in Ly$\alpha$ velocity offsets (Section~\ref{subsec:v_offset}). This bodes well for the use of LAEs as cosmological tracers: Ly$\alpha$ redshifts carry a mean offset of $\approx$210~km~s$^{-1}$ ($\approx3$~cMpc along the line of sight at $z\approx3.1$), which can be corrected statistically, and a scatter of $\lesssim2$--3~cMpc, small compared with the $\approx150$~cMpc baryon acoustic oscillation scale, although it still damps line-of-sight clustering on scales of a few cMpc \citep[e.g.,][]{White2024, Ebina2025}.

\end{enumerate}

Taken together, our results suggest environmental differences in the stellar populations, interstellar gas, and Ly$\alpha$ emission of LAEs, and in the foreground IGM absorption along their lines of sight, particularly at $z\approx3.1$. These differences are individually of modest significance and, at $z\approx3.1$, rest on only five protoclusters, so they should be tested with larger samples: extending this analysis to the other ODIN fields, to LAEs at $z\approx4.5$, and to other spectroscopic LAE samples, together with deeper spectroscopy of protocluster members, would provide such tests. More broadly, these findings highlight the potential of stacked UV spectroscopy to investigate the connection between galaxy properties and large-scale environment at high redshift.\\

\section*{acknowledgments}
The authors acknowledge financial support from the U.S. National Science Foundation (NSF) under grant Nos. AST-2206705 and AST-2408359. 
H.S.H. acknowledges support from the National Research Foundation of Korea (NRF) funded by the Korea government (MSIT; RS-2026-25482692) and the Global-LAMP Program funded by the Ministry of Education (RS-2023-00301976). H. Song was supported by the National Research Foundation of Korea (NRF) grant funded by the Korea government (MSIT) (No. RS-2026-25565996).
This work is based on observations at Cerro Tololo Inter-American Observatory, NSF's NOIRLab (Prop. ID 2020B-0201; PI: K.-S. Lee), which is managed by the Association of Universities for Research in Astronomy under a cooperative agreement with the National Science Foundation.
This work is also based on observations obtained under programs CN2022B-42 and CN2024B-66, allocated by the Chilean Telescope Allocation Committee (CNTAC).
This material is based upon work supported by the U.S. Department of Energy (DOE), Office of Science, Office of High-Energy Physics, under Contract No. DE-AC02-05CH11231, and by the National Energy Research Scientific Computing Center, a DOE Office of Science User Facility under the same contract. Additional support for DESI was provided by the NSF, Division of Astronomical Sciences under Contract No. AST-0950945 to the NSF's National Optical-Infrared Astronomy Research Laboratory; the Science and Technology Facilities Council of the United Kingdom; the Gordon and Betty Moore Foundation; the Heising-Simons Foundation; the French Alternative Energies and Atomic Energy Commission (CEA); the National Council of Humanities, Science and Technology of Mexico (CONAHCYT); the Ministry of Science, Innovation and Universities of Spain (MICIU/AEI/10.13039/501100011033), and by the DESI Member Institutions: \url{https://www.desi.lbl.gov/collaborating-institutions}. Any opinions, findings, and conclusions or recommendations expressed in this material are those of the author(s) and do not necessarily reflect the views of the U. S. National Science Foundation, the U. S. Department of Energy, or any of the listed funding agencies.
The authors are honored to be permitted to conduct scientific research on I'oligam Du'ag (Kitt Peak), a mountain with particular significance to the Tohono O'odham Nation.

\section*{Data Availability}
The stacked spectra used in this work (the full, protocluster, and zELDA-aligned stacks at $z\approx2.4$ and 3.1, with their uncertainties), the LAE surface-density maps, the line measurements, and the code used to make Figures 1 and 3--11 from these data are available on Zenodo \citep{Puvvada2026Zenodo} at \url{https://doi.org/10.5281/zenodo.24405715}. The literature composites and photoionization-model grids shown in Figures 3--6 and 9 are available from the original publications.

\facilities{Blanco (DECam), Mayall (DESI), Subaru (HSC), CXO, XMM, VLA, Spitzer (IRAC), WISE}

\software{Astropy \citep{Astropy2013, Astropy2018, Astropy2022}, FiCUS \citep{FiCUS22, Saldana-Lopez2023}, Matplotlib \citep{Hunter2007}, NumPy \citep{Harris2020}, PyNeb \citep{Luridiana2015}, SEP \citep{Barbary2016}, zELDA \citep{GurungLopez2021, GurungLopez25}}

\bibliography{Ref}{}

@ARTICLE{liang25,
       author = {{Liang}, Yongming and {Ouchi}, Masami and {Sun}, Dongsheng and {Kashikawa}, Nobunari and {Cai}, Zheng and {Cantalupo}, Sebastiano and {Nagamine}, Kentaro and {Yajima}, Hidenobu and {Kirihara}, Takanobu and {Zhang}, Haibin and {Li}, Mingyu and {Shimakawa}, Rhythm and {Fan}, Xiaohui and {Ito}, Kei and {Tanaka}, Masayuki and {Harikane}, Yuichi and {Prochaska}, J. Xavier and {Travascio}, Andrea and {Wang}, Weichen and {Elvis}, Martin and {Fabbiano}, Giuseppina and {Arita}, Junya and {Onoue}, Masafusa and {Silverman}, John D. and {Shi}, Dong Dong and {An}, Fangxia and {Izumi}, Takuma and {Shimasaku}, Kazuhiro and {Uchiyama}, Hisakazu and {Zhu}, Chenghao},
        title = "{Cosmic Himalayas: The Highest Quasar Density Peak Identified in a 10,000 deg$^{2}$ Sky with Spatial Discrepancies between Galaxies, Quasars, and IGM H I}",
      journal = {\apj},
         year = 2025,
        month = jun,
       volume = {986},
       number = {1},
          eid = {60},
        pages = {60},
          doi = {10.3847/1538-4357/adc1bb},
archivePrefix = {arXiv},
       eprint = {2404.15963},
 primaryClass = {astro-ph.GA},
       adsurl = {https://ui.adsabs.harvard.edu/abs/2025ApJ...986...60L}
}

@ARTICLE{OkeGunn1983,
  author  = {{Oke}, J.~B. and {Gunn}, J.~E.},
  title   = "{Secondary standard stars for absolute spectrophotometry}",
  journal = {\apj},
  year    = 1983,
  volume  = {266},
  pages   = {713-717},
  doi     = {10.1086/160817},
  adsurl  = {https://ui.adsabs.harvard.edu/abs/1983ApJ...266..713O}
}

@ARTICLE{DESI2016a,
       author = {{DESI Collaboration} and {Aghamousa}, Amir and {Aguilar}, Jessica and {Ahlen}, Steve and {Alam}, Shadab and others},
        title = "{The DESI Experiment Part I: Science, Targeting, and Survey Design}",
      journal = {arXiv e-prints},
         year = 2016,
        month = oct,
          eid = {arXiv:1611.00036},
        pages = {arXiv:1611.00036},
          doi = {10.48550/arXiv.1611.00036},
archivePrefix = {arXiv},
       eprint = {1611.00036}
}

@ARTICLE{DESI2016b,
       author = {{DESI Collaboration} and {Aghamousa}, Amir and {Aguilar}, Jessica and {Ahlen}, Steve and {Alam}, Shadab and others},
        title = "{The DESI Experiment Part II: Instrument Design}",
      journal = {arXiv e-prints},
         year = 2016,
        month = oct,
          eid = {arXiv:1611.00037},
        pages = {arXiv:1611.00037},
          doi = {10.48550/arXiv.1611.00037},
archivePrefix = {arXiv},
       eprint = {1611.00037}
}

@ARTICLE{DESI2022,
       author = {{DESI Collaboration} and {Abareshi}, B. and {Aguilar}, J. and {Ahlen}, S. and {Alam}, Shadab and others},
        title = "{Overview of the Instrumentation for the Dark Energy Spectroscopic Instrument}",
      journal = {\aj},
         year = 2022,
        month = nov,
       volume = {164},
       number = {5},
          eid = {207},
        pages = {207},
          doi = {10.3847/1538-3881/ac882b},
archivePrefix = {arXiv},
       eprint = {2205.10939}
}

@ARTICLE{Miller2024,
       author = {{Miller}, Timothy N. and {Doel}, Peter and {Gutierrez}, Gaston and {Besuner}, Robert and {Brooks}, David and others},
        title = "{The Optical Corrector for the Dark Energy Spectroscopic Instrument}",
      journal = {\aj},
         year = 2024,
        month = aug,
       volume = {168},
       number = {2},
          eid = {95},
        pages = {95},
          doi = {10.3847/1538-3881/ad45fe},
archivePrefix = {arXiv},
       eprint = {2306.06310}
}

@ARTICLE{Poppett2024,
       author = {{Poppett}, Claire and {Tyas}, Luke and {Aguilar}, J. and {Bebek}, Christopher and {Bramall}, D. and others},
        title = "{Overview of the Fiber System for the Dark Energy Spectroscopic Instrument}",
      journal = {\aj},
         year = 2024,
        month = dec,
       volume = {168},
       number = {6},
          eid = {245},
        pages = {245},
          doi = {10.3847/1538-3881/ad76a4},
archivePrefix = {arXiv},
       eprint = {2101.11564}
}

@ARTICLE{Schlafly2023,
       author = {{Schlafly}, Edward F. and {Kirkby}, David and {Schlegel}, David J. and {Myers}, Adam D. and {Raichoor}, Anand and others},
        title = "{Survey Operations for the Dark Energy Spectroscopic Instrument}",
      journal = {\aj},
         year = 2023,
        month = dec,
       volume = {166},
       number = {6},
          eid = {259},
        pages = {259},
          doi = {10.3847/1538-3881/ad0832},
archivePrefix = {arXiv},
       eprint = {2306.06309}
}

@ARTICLE{DESI2024VII,
       author = {{DESI Collaboration} and {Adame}, A.~G. and {Aguilar}, J. and {Ahlen}, S. and {Alam}, S. and others},
        title = "{DESI 2024 VII: cosmological constraints from the full-shape modeling of clustering measurements}",
      journal = {\jcap},
         year = 2025,
        month = jul,
       volume = {2025},
       number = {7},
          eid = {028},
        pages = {028},
          doi = {10.1088/1475-7516/2025/07/028},
archivePrefix = {arXiv},
       eprint = {2411.12022}
}

@ARTICLE{DESI2025II,
       author = {{DESI Collaboration} and {Abdul Karim}, M. and {Aguilar}, J. and {Ahlen}, S. and {Alam}, S. and others},
        title = "{DESI DR2 Results II: Measurements of Baryon Acoustic Oscillations and Cosmological Constraints}",
      journal = {\prd},
         year = 2025,
        month = oct,
       volume = {112},
       number = {8},
          eid = {083515},
        pages = {083515},
          doi = {10.1103/tr6y-kpc6},
archivePrefix = {arXiv},
       eprint = {2503.14738}
}

@ARTICLE{hainline11,
       author = {{Hainline}, Kevin N. and {Shapley}, Alice E. and {Greene}, Jenny E. and {Steidel}, Charles C.},
        title = "{The Rest-frame Ultraviolet Spectra of UV-selected Active Galactic Nuclei at z \raisebox{-0.5ex}\textasciitilde 2-3}",
      journal = {\apj},
         year = 2011,
        month = may,
       volume = {733},
       number = {1},
          eid = {31},
        pages = {31},
          doi = {10.1088/0004-637X/733/1/31},
archivePrefix = {arXiv},
       eprint = {1012.0075},
 primaryClass = {astro-ph.CO},
       adsurl = {https://ui.adsabs.harvard.edu/abs/2011ApJ...733...31H}
}

@ARTICLE{liang21,
       author = {{Liang}, Yongming and {Kashikawa}, Nobunari and {Cai}, Zheng and {Fan}, Xiaohui and {Prochaska}, J. Xavier and {Shimasaku}, Kazuhiro and {Tanaka}, Masayuki and {Uchiyama}, Hisakazu and {Ito}, Kei and {Shimakawa}, Rhythm and {Nagamine}, Kentaro and {Shimizu}, Ikkoh and {Onoue}, Masafusa and {Toshikawa}, Jun},
        title = "{Statistical Correlation between the Distribution of Ly{\ensuremath{\alpha}} Emitters and Intergalactic Medium H I at z {\ensuremath{\sim}} 2.2 Mapped by the Subaru/Hyper Suprime-Cam}",
      journal = {\apj},
         year = 2021,
        month = jan,
       volume = {907},
       number = {1},
          eid = {3},
        pages = {3},
          doi = {10.3847/1538-4357/abcd93},
archivePrefix = {arXiv},
       eprint = {2008.01733},
 primaryClass = {astro-ph.GA},
       adsurl = {https://ui.adsabs.harvard.edu/abs/2021ApJ...907....3L}
}

@ARTICLE{cai17,
       author = {{Cai}, Zheng and {Fan}, Xiaohui and {Bian}, Fuyan and {Zabludoff}, Ann and {Yang}, Yujin and {Prochaska}, J. Xavier and {McGreer}, Ian and {Zheng}, Zhen-Ya and {Kashikawa}, Nobunari and {Wang}, Ran and {Frye}, Brenda and {Green}, Richard and {Jiang}, Linhua},
        title = "{Mapping the Most Massive Overdensities through Hydrogen (MAMMOTH). II. Discovery of the Extremely Massive Overdensity BOSS1441 at z = 2.32}",
      journal = {\apj},
         year = 2017,
        month = apr,
       volume = {839},
       number = {2},
          eid = {131},
        pages = {131},
          doi = {10.3847/1538-4357/aa6a1a},
archivePrefix = {arXiv},
       eprint = {1609.02913},
 primaryClass = {astro-ph.GA},
       adsurl = {https://ui.adsabs.harvard.edu/abs/2017ApJ...839..131C}
}

@ARTICLE{shi21,
       author = {{Shi}, Dong Dong and {Cai}, Zheng and {Fan}, Xiaohui and {Zheng}, Xian Zhong and {Huang}, Yun-Hsin and {Xu}, Jiachuan},
        title = "{Spectroscopic Confirmation of Two Extremely Massive Protoclusters, BOSS1244 and BOSS1542, at z = 2.24}",
      journal = {\apj},
         year = 2021,
        month = jul,
       volume = {915},
       number = {1},
          eid = {32},
        pages = {32},
          doi = {10.3847/1538-4357/abfec0},
archivePrefix = {arXiv},
       eprint = {2105.02248},
 primaryClass = {astro-ph.GA},
       adsurl = {https://ui.adsabs.harvard.edu/abs/2021ApJ...915...32S}
}

@ARTICLE{bautista17,
       author = {{Bautista}, Julian E. and {Busca}, Nicol{\'a}s G. and {Guy}, Julien and {Rich}, James and {Blomqvist}, Michael and {du Mas des Bourboux}, H{\'e}lion and {Pieri}, Matthew M. and {Font-Ribera}, Andreu and {Bailey}, Stephen and {Delubac}, Timoth{\'e}e and {Kirkby}, David and {Le Goff}, Jean-Marc and {Margala}, Daniel and {Slosar}, An{\v{z}}e and {Vazquez}, Jose Alberto and {Brownstein}, Joel R. and {Dawson}, Kyle S. and {Eisenstein}, Daniel J. and {Miralda-Escud{\'e}}, Jordi and {Noterdaeme}, Pasquier and {Palanque-Delabrouille}, Nathalie and {P{\^a}ris}, Isabelle and {Petitjean}, Patrick and {Ross}, Nicholas P. and {Schneider}, Donald P. and {Weinberg}, David H. and {Y{\`e}che}, Christophe},
        title = "{Measurement of baryon acoustic oscillation correlations at z = 2.3 with SDSS DR12 Ly{\ensuremath{\alpha}}-Forests}",
      journal = {\aap},
         year = 2017,
        month = jun,
       volume = {603},
          eid = {A12},
        pages = {A12},
          doi = {10.1051/0004-6361/201730533},
archivePrefix = {arXiv},
       eprint = {1702.00176},
 primaryClass = {astro-ph.CO},
       adsurl = {https://ui.adsabs.harvard.edu/abs/2017A&A...603A..12B}
}

@ARTICLE{cai16,
       author = {{Cai}, Zheng and {Fan}, Xiaohui and {Peirani}, Sebastien and {Bian}, Fuyan and {Frye}, Brenda and {McGreer}, Ian and {Prochaska}, J. Xavier and {Lau}, Marie Wingyee and {Tejos}, Nicolas and {Ho}, Shirley and {Schneider}, Donald P.},
        title = "{Mapping the Most Massive Overdensity Through Hydrogen (MAMMOTH) I: Methodology}",
      journal = {\apj},
         year = 2016,
        month = dec,
       volume = {833},
       number = {2},
          eid = {135},
        pages = {135},
          doi = {10.3847/1538-4357/833/2/135},
archivePrefix = {arXiv},
       eprint = {1512.06859},
 primaryClass = {astro-ph.GA},
       adsurl = {https://ui.adsabs.harvard.edu/abs/2016ApJ...833..135C}
}

@ARTICLE{pinarski26,
       author = {{Pinarski}, Ethan and {Ramgopal}, Govind and {Firestone}, Nicole and {Lee}, Kyoung-Soo and {Gawiser}, Eric and {Dey}, Arjun and {Raichoor}, Anand and {Valdes}, Francisco and {Ciardullo}, Robin and {Aguilar}, Jessica N. and {Ahlen}, S. and {Bianchi}, Davide and {Brooks}, D. and {Castander}, Francisco J. and {Cerdosino}, M. Candela and {Claybaugh}, T. and {Cuceu}, Andrei and {Dawson}, Kyle S. and {de la Macorra}, Axel and {Doel}, Peter and {Ferraro}, Simone and {Font-Ribera}, Andreu and {Forero-Romero}, Jaime E. and {Gazta{\~n}aga}, Enrique and {Gontcho A Gontcho}, Satya and {Guaita}, Lucia and {Gutierrez}, Gaston and {Gwyn}, Stephen and {Herrera-Alcantar}, Hiram K. and {Hwang}, Ho Seong and {Joyce}, Richard and {Juneau}, Stephanie and {Kehoe}, Robert and {Kirkby}, David and {Kisner}, Theodore and {Kremin}, Anthony and {Kumar}, Ankit and {Lamman}, Claire and {Landriau}, Martin and {Le Guillou}, Laurent and {Levi}, Michael E. and {Luo}, Yufeng and {Manera}, Marc and {Martini}, Paul and {Meisner}, Aaron and {Miquel}, Ramon and {Moustakas}, John and {Myers}, A.~D. and {Nadathur}, Seshadri and {Nagaraj}, Gautam R. and {Palanque-Delabrouille}, Nathalie and {Park}, Changbom and {Percival}, Will J. and {P{\'e}rez-R{\`a}fols}, Ignaci and {Prada}, F. and {Rossi}, G. and {Sanchez}, E. and {Sawicki}, Marcin and {Schlegel}, David and {Schubnell}, M. and {Silber}, Joseph and {Song}, Hyunmi and {Sprayberry}, David and {Tarl{\'e}}, Gregory and {Troncoso Iribarren}, Paulina and {Weaver}, B.~A. and {Yang}, Yujin and {Zabludoff}, Ann},
        title = "{ODIN: Spectroscopic Validation of Ly{\ensuremath{\alpha}}-emitting Galaxy Samples with DESI}",
      journal = {\apj},
         year = 2026,
        month = sep,
       volume = {1008},
       number = {1},
          eid = {116},
        pages = {116},
          doi = {10.3847/1538-4357/ae8f2e},
archivePrefix = {arXiv},
       eprint = {2603.09905},
 primaryClass = {astro-ph.GA},
       adsurl = {https://ui.adsabs.harvard.edu/abs/2026ApJ..1008..116P}
}

@ARTICLE{Ortiz2026,
       author = {{Ortiz}, Ashley and {Ramakrishnan}, Vandana and {Lee}, Kyoung-Soo and {Dey}, Arjun and {Guo}, Yucheng and {Pinarski}, Ethan and {Raichoor}, Anand and {Valdes}, Francisco and {Aguilar}, J. and {Ahlen}, S. and {Artale}, Maria Celeste and {Bianchi}, D. and {Bliese}, August and {Brooks}, D. and {Canning}, R. and {Cerdosino}, Maria Candela and {Claybaugh}, T. and {Cuceu}, A. and {de la Macorra}, A. and {Doel}, P. and {Forero-Romero}, J.~E. and {Gawiser}, Eric and {Gazta{\~n}aga}, E. and {Gontcho A Gontcho}, S. and {Gronwall}, Caryl and {Guaita}, Lucia and {Gutierrez}, G. and {Herrera-Alcantar}, H.~K. and {Hwang}, Ho Seong and {Jeong}, Woong-Seob and {Joyce}, R. and {Kehoe}, R. and {Kisner}, T. and {Kremin}, A. and {Kumar}, Ankit and {Lahav}, O. and {Landriau}, M. and {Lee}, Jaehyun and {Lee}, Seong-Kook and {Le Guillou}, L. and {Manera}, M. and {Meisner}, A. and {Miquel}, R. and {Moon}, Byeongha and {Moustakas}, J. and {Myers}, A.~D. and {Nadathur}, S. and {Palanque-Delabrouille}, N. and {Park}, Changbom and {Percival}, W.~J. and {P{\'e}rez-R{\`a}fols}, I. and {Prada}, F. and {Puvvada}, Eshwar and {Rossi}, G. and {Sanchez}, E. and {Schlegel}, D. and {Schubnell}, M. and {Silber}, J. and {Song}, Hyunmi and {Sprayberry}, D. and {Tarl{\'e}}, G. and {Troncoso Iribarren}, Paulina and {Uzsoy}, Ana Sof{\'\i}a M. and {Weaver}, B.~A. and {Yang}, Yujin and {Zhou}, R. and {Zou}, H.},
        title = "{ODIN: Confirmation and 3D Reconstruction of Six Massive Protoclusters at Cosmic Noon}",
      journal = {\apj},
         year = 2026,
        month = sep,
       volume = {1008},
       number = {1},
          eid = {85},
        pages = {85},
          doi = {10.3847/1538-4357/ae899d},
archivePrefix = {arXiv},
       eprint = {2603.09739},
 primaryClass = {astro-ph.GA},
       adsurl = {https://ui.adsabs.harvard.edu/abs/2026ApJ..1008...85O}
}

@ARTICLE{Lee23,
       author = {{Lee}, Kyoung-Soo and {Gawiser}, Eric and {Park}, Changbom and {Yang}, Yujin and {Valdes}, Francisco and {Lang}, Dustin and {Ramakrishnan}, Vandana and {Moon}, Byeongha and {Firestone}, Nicole and {Appleby}, Stephen and {Artale}, Maria Celeste and {Andrews}, Moira and {Bauer}, Franz and {Benda}, Barbara and {Broussard}, Adam and {Chiang}, Yi-Kuan and {Ciardullo}, Robin and {Dey}, Arjun and {Farooq}, Rameen and {Gronwall}, Caryl and {Guaita}, Lucia and {Huang}, Yun and {Hwang}, Ho Seong and {Im}, Sang Hyeok and {Jeong}, Woong-Seob and {Karthikeyan}, Shreya and {Kim}, Hwihyun and {Kim}, Seongjae and {Kumar}, Ankit and {Nagaraj}, Gautam R. and {Nantais}, Julie and {Padilla}, Nelson and {Park}, Jaehong and {Pope}, Alexandra and {Popescu}, Roxana and {Schlegel}, David and {Seo}, Eunsuk and {Singh}, Akriti and {Song}, Hyunmi and {Troncoso}, Paulina and {Vivas}, A. Katherina and {Zabludoff}, Ann and {Zenteno}, Alfredo},
        title = "{The One-hundred-deg$^{2}$ DECam Imaging in Narrowbands (ODIN): Survey Design and Science Goals}",
      journal = {\apj},
         year = 2024,
        month = feb,
       volume = {962},
       number = {1},
          eid = {36},
        pages = {36},
          doi = {10.3847/1538-4357/ad165e},
archivePrefix = {arXiv},
       eprint = {2309.10191},
 primaryClass = {astro-ph.GA},
       adsurl = {https://ui.adsabs.harvard.edu/abs/2024ApJ...962...36L}
}

@ARTICLE{Nicole24,
       author = {{Firestone}, Nicole M. and {Gawiser}, Eric and {Ramakrishnan}, Vandana and {Lee}, Kyoung-Soo and {Valdes}, Francisco and {Park}, Changbom and {Yang}, Yujin and {Ciardullo}, Robin and {Artale}, Mar{\'\i}a Celeste and {Benda}, Barbara and {Broussard}, Adam and {Eid}, Lana and {Farooq}, Rameen and {Gronwall}, Caryl and {Guaita}, Lucia and {Gwyn}, Stephen and {Hwang}, Ho Seong and {Im}, Sang Hyeok and {Jeong}, Woong-Seob and {Karthikeyan}, Shreya and {Lang}, Dustin and {Moon}, Byeongha and {Padilla}, Nelson and {Sawicki}, Marcin and {Seo}, Eunsuk and {Singh}, Akriti and {Song}, Hyunmi and {Troncoso Iribarren}, Paulina},
        title = "{ODIN: Improved Narrowband Ly{\ensuremath{\alpha}} Emitter Selection Techniques for z = 2.4, 3.1, and 4.5}",
      journal = {\apj},
         year = 2024,
        month = oct,
       volume = {974},
       number = {2},
          eid = {217},
        pages = {217},
          doi = {10.3847/1538-4357/ad71c9},
archivePrefix = {arXiv},
       eprint = {2312.16075},
 primaryClass = {astro-ph.GA},
       adsurl = {https://ui.adsabs.harvard.edu/abs/2024ApJ...974..217F}
}

@ARTICLE{DESIpipeline,
       author = {{Guy}, J. and {Bailey}, S. and {Kremin}, A. and {Alam}, Shadab and {Alexander}, D.~M. and {Allende Prieto}, C. and {BenZvi}, S. and {Bolton}, A.~S. and {Brooks}, D. and {Chaussidon}, E. and {Cooper}, A.~P. and {Dawson}, K. and {de la Macorra}, A. and {Dey}, A. and {Dey}, Biprateep and {Dhungana}, G. and {Eisenstein}, D.~J. and {Font-Ribera}, A. and {Forero-Romero}, J.~E. and {Gazta{\~n}aga}, E. and {Gontcho A Gontcho}, S. and {Green}, D. and {Honscheid}, K. and {Ishak}, M. and {Kehoe}, R. and {Kirkby}, D. and {Kisner}, T. and {Koposov}, Sergey E. and {Lan}, Ting-Wen and {Landriau}, M. and {Le Guillou}, L. and {Levi}, Michael E. and {Magneville}, C. and {Manser}, Christopher J. and {Martini}, P. and {Meisner}, Aaron M. and {Miquel}, R. and {Moustakas}, J. and {Myers}, Adam D. and {Newman}, Jeffrey A. and {Nie}, Jundan and {Palanque-Delabrouille}, N. and {Percival}, W.~J. and {Poppett}, C. and {Prada}, F. and {Raichoor}, A. and {Ravoux}, C. and {Ross}, A.~J. and {Schlafly}, E.~F. and {Schlegel}, D. and {Schubnell}, M. and {Sharples}, Ray M. and {Tarl{\'e}}, Gregory and {Weaver}, B.~A. and {Y{\'e}che}, Christophe and {Zhou}, Rongpu and {Zhou}, Zhimin and {Zou}, H.},
        title = "{The Spectroscopic Data Processing Pipeline for the Dark Energy Spectroscopic Instrument}",
      journal = {\aj},
         year = 2023,
        month = apr,
       volume = {165},
       number = {4},
          eid = {144},
        pages = {144},
          doi = {10.3847/1538-3881/acb212},
archivePrefix = {arXiv},
       eprint = {2209.14482},
 primaryClass = {astro-ph.IM},
       adsurl = {https://ui.adsabs.harvard.edu/abs/2023AJ....165..144G}
}

@ARTICLE{Vargas2014,
       author = {{Vargas}, Carlos J. and {Bish}, Hannah and {Acquaviva}, Viviana and {Gawiser}, Eric and {Finkelstein}, Steven L. and {Ciardullo}, Robin and {Ashby}, Matthew L.~N. and {Feldmeier}, John and {Ferguson}, Henry and {Gronwall}, Caryl and {Guaita}, Lucia and {Hagen}, Alex and {Koekemoer}, Anton and {Kurczynski}, Peter and {Newman}, Jeffrey A. and {Padilla}, Nelson},
        title = "{To Stack or Not to Stack: Spectral Energy Distribution Properties of Ly{\ensuremath{\alpha}}-emitting Galaxies at z = 2.1}",
      journal = {\apj},
         year = 2014,
        month = mar,
       volume = {783},
       number = {1},
          eid = {26},
        pages = {26},
          doi = {10.1088/0004-637X/783/1/26},
archivePrefix = {arXiv},
       eprint = {1309.6341},
 primaryClass = {astro-ph.CO},
       adsurl = {https://ui.adsabs.harvard.edu/abs/2014ApJ...783...26V}
}

@ARTICLE{Steidel2018,
       author = {{Steidel}, Charles C. and {Bogosavljevi{\'c}}, Milan and {Shapley}, Alice E. and {Reddy}, Naveen A. and {Rudie}, Gwen C. and {Pettini}, Max and {Trainor}, Ryan F. and {Strom}, Allison L.},
        title = "{The Keck Lyman Continuum Spectroscopic Survey (KLCS): The Emergent Ionizing Spectrum of Galaxies at z {\ensuremath{\sim}} 3}",
      journal = {\apj},
         year = 2018,
        month = dec,
       volume = {869},
       number = {2},
          eid = {123},
        pages = {123},
          doi = {10.3847/1538-4357/aaed28},
archivePrefix = {arXiv},
       eprint = {1805.06071},
 primaryClass = {astro-ph.GA},
       adsurl = {https://ui.adsabs.harvard.edu/abs/2018ApJ...869..123S}
}

@ARTICLE{Calzetti2000,
   author = {{Calzetti}, Daniela and {Armus}, Lee and {Bohlin}, Ralph C. and {Kinney}, Anne L. and 
             {Koornneef}, Jan and {Storchi-Bergmann}, Thaisa},
    title = "{The Dust Content and Opacity of Actively Star-forming Galaxies}",
  journal = {\apj},
     year = 2000,
    month = sep,
   volume = {533},
   number = {2},
    pages = {682-695},
      doi = {10.1086/308692},
   adsurl = {https://ui.adsabs.harvard.edu/abs/2000ApJ...533..682C}
}

@ARTICLE{Meurer1999,
   author = {{Meurer}, Gerhardt R. and {Heckman}, Timothy M. and {Calzetti}, Daniela},
    title = "{Dust Absorption and the Ultraviolet Luminosity Density at z ~ 3 as Calibrated by Local Starburst Galaxies}",
  journal = {\apj},
     year = 1999,
    month = oct,
   volume = {521},
   number = {1},
    pages = {64-80},
      doi = {10.1086/307523},
   adsurl = {https://ui.adsabs.harvard.edu/abs/1999ApJ...521...64M}
}

@ARTICLE{Ramakrishnan2026,
       author = {{Ramakrishnan}, Vandana and {Ortiz}, Ashley and {Moon}, Byeongha and {Jun}, Eunsoo and {Schlegel}, David and {Lee}, Kyoung-Soo and {Aguilar}, Jessica Nicole and {Artale}, Maria Celeste and {Brooks}, David and {Cerdosino}, Maria Candela and {Ciardullo}, Robin and {Claybaugh}, Todd and {Cuceu}, Andrei and {de la Macorra}, Axel and {Dey}, Arjun and {Firestone}, Nicole M. and {Font-Ribera}, Andreu and {Forero-Romero}, Jaime E. and {Gawiser}, Eric and {Gazta{\~n}aga}, Enrique and {Gronwall}, Caryl and {Guaita}, Lucia and {Gutierrez}, Gaston and {Hong}, Sungryong and {Hwang}, Ho Seong and {Im}, Sang Hyeok and {Troncoso Iribarren}, Paulina and {Jeong}, Woong-Seob and {Joyce}, Dick and {Kumar}, Ankit and {Lamman}, Claire and {Landriau}, Martin and {Lee}, Seong-Kook and {Lee}, Jaehyun and {Meisner}, Aaron and {Miquel}, Ramon and {Moustakas}, John and {Nadathur}, Seshadri and {Nagaraj}, Gautam and {Nantais}, Julie and {Padilla}, Nelson and {Park}, Changbom and {Percival}, Will and {Prada}, Francisco and {P{\'e}rez-R{\`a}fols}, Ignasi and {Rossi}, Graziano and {Sanchez}, Eusebio and {Silber}, Joseph Harry and {Song}, Hyunmi and {Sprayberry}, David and {Tarl{\'e}}, Gregory and {Valdes}, Francisco and {Yang}, Yujin and {Zabludoff}, Ann and {Zou}, Hu},
        title = "{ODIN: Characterizing the Three-dimensional Structure of Two Protocluster Complexes at z = 3.1}",
      journal = {\apj},
         year = 2026,
        month = sep,
       volume = {1008},
       number = {2},
          eid = {220},
        pages = {220},
          doi = {10.3847/1538-4357/ae8091},
       adsurl = {https://ui.adsabs.harvard.edu/abs/2026ApJ..1008..220R}
}

@ARTICLE{Ramakrishnan2025a,
       author = {{Ramakrishnan}, Vandana and {Lee}, Kyoung-Soo and {Firestone}, Nicole and {Gawiser}, Eric and {Artale}, Maria Celeste and {Gronwall}, Caryl and {Guaita}, Lucia and {Hwang}, Ho Seong and {Im}, Sang Hyeok and {Jeong}, Woong-Seob and {Kim}, Seongjae and {Kumar}, Ankit and {Lee}, Jaehyun and {Moon}, Byeongha and {Padilla}, Nelson and {Park}, Changbom and {Singh}, Akriti and {Song}, Hyunmi and {Troncoso Iribarren}, Paulina and {Yang}, Yujin},
        title = "{ODIN: High Clustering Strength of Protoclusters at Cosmic Noon}",
      journal = {\apj},
         year = 2025,
        month = apr,
       volume = {982},
       number = {2},
          eid = {74},
        pages = {74},
          doi = {10.3847/1538-4357/adb624},
archivePrefix = {arXiv},
       eprint = {2410.18341},
 primaryClass = {astro-ph.GA},
       adsurl = {https://ui.adsabs.harvard.edu/abs/2025ApJ...982...74R}
}

@ARTICLE{Ramakrishnan2024,
       author = {{Ramakrishnan}, Vandana and {Lee}, Kyoung-Soo and {Artale}, Maria Celeste and {Gawiser}, Eric and {Yang}, Yujin and {Park}, Changbom and {Chiang}, Yi-Kuan and {Ciardullo}, Robin and {Dey}, Arjun and {Gronwall}, Caryl and {Guaita}, Lucia and {Hwang}, Ho Seong and {Im}, Sang Hyeok and {Jeong}, Woong-Seob and {Kim}, Seongjae and {Kumar}, Ankit and {Lee}, Jaehyun and {Lee}, Seong-Kook and {Moon}, Byeongha and {Padilla}, Nelson and {Pope}, Alexandra and {Popescu}, Roxana and {Singh}, Akriti and {Song}, Hyunmi and {Troncoso}, Paulina and {Valdes}, Francisco and {Zabludoff}, Ann},
        title = "{ODIN: Identifying Protoclusters and Cosmic Filaments Traced by Ly{\ensuremath{\alpha}}-emitting Galaxies}",
      journal = {\apj},
         year = 2024,
        month = dec,
       volume = {977},
       number = {1},
          eid = {119},
        pages = {119},
          doi = {10.3847/1538-4357/ad83cb},
archivePrefix = {arXiv},
       eprint = {2406.08645},
 primaryClass = {astro-ph.GA},
       adsurl = {https://ui.adsabs.harvard.edu/abs/2024ApJ...977..119R}
}

@ARTICLE{Ramakrishnan2023,
       author = {{Ramakrishnan}, Vandana and {Moon}, Byeongha and {Im}, Sang Hyeok and {Farooq}, Rameen and {Lee}, Kyoung-Soo and {Gawiser}, Eric and {Yang}, Yujin and {Park}, Changbom and {Hwang}, Ho Seong and {Valdes}, Francisco and {Artale}, Maria Celeste and {Ciardullo}, Robin and {Dey}, Arjun and {Gronwall}, Caryl and {Guaita}, Lucia and {Jeong}, Woong-Seob and {Padilla}, Nelson and {Singh}, Akriti and {Zabludoff}, Ann},
        title = "{ODIN: Where Do Ly{\ensuremath{\alpha}} Blobs Live? Contextualizing Blob Environments within Large-scale Structure}",
      journal = {\apj},
         year = 2023,
        month = jul,
       volume = {951},
       number = {2},
          eid = {119},
        pages = {119},
          doi = {10.3847/1538-4357/acd341},
archivePrefix = {arXiv},
       eprint = {2302.07860},
 primaryClass = {astro-ph.GA},
       adsurl = {https://ui.adsabs.harvard.edu/abs/2023ApJ...951..119R}
}

@ARTICLE{Keenan1992,
       author = {{Keenan}, F.~P. and {Feibelman}, W.~A. and {Berrington}, K.~A.},
        title = "{Improved Calculations for the C III lambda lambda 1907,1909 and SI III lambda lambda 1883,1892 Electron Density Sensitive Emission-Line Ratios, and a Comparison with IUE Observations}",
      journal = {\apj},
         year = 1992,
        month = apr,
       volume = {389},
        pages = {443},
          doi = {10.1086/171220},
       adsurl = {https://ui.adsabs.harvard.edu/abs/1992ApJ...389..443K}
}

@ARTICLE{Kewley2019,
       author = {{Kewley}, Lisa J. and {Nicholls}, David C. and {Sutherland}, Ralph and {Rigby}, Jane R. and {Acharya}, Ayan and {Dopita}, Michael A. and {Bayliss}, Matthew B.},
        title = "{Theoretical ISM Pressure and Electron Density Diagnostics for Local and High-redshift Galaxies}",
      journal = {\apj},
         year = 2019,
        month = jul,
       volume = {880},
       number = {1},
          eid = {16},
        pages = {16},
          doi = {10.3847/1538-4357/ab16ed},
archivePrefix = {arXiv},
       eprint = {1908.05504},
 primaryClass = {astro-ph.GA},
       adsurl = {https://ui.adsabs.harvard.edu/abs/2019ApJ...880...16K}
}

@ARTICLE{Shapley2003,
  author       = {{Shapley}, Alice E. and {Steidel}, Charles C. and {Pettini}, Max and {Adelberger}, Kurt L.},
  title        = "{Rest-Frame Ultraviolet Spectra of z~3 Lyman Break Galaxies}",
  journal      = {\apj},
  year         = 2003,
  month        = may,
  volume       = {588},
  pages        = {65--89},
  doi          = {10.1086/373922},
  archivePrefix= {arXiv},
  eprint       = {astro-ph/0301230},
  primaryClass = {astro-ph},
  adsurl       = {https://ui.adsabs.harvard.edu/abs/2003ApJ...588...65S}
}

@ARTICLE{Shapley2011,
       author = {{Shapley}, Alice E.},
        title = "{Physical Properties of Galaxies from z = 2-4}",
      journal = {\araa},
         year = 2011,
       volume = {49},
        pages = {525},
          doi = {10.1146/annurev-astro-081710-102542},
archivePrefix = {arXiv},
       eprint = {1107.5060},
 primaryClass = {astro-ph.CO},
       adsurl = {https://ui.adsabs.harvard.edu/abs/2011ARA&A..49..525S}
}

@ARTICLE{Conselice2014,
       author = {{Conselice}, Christopher J.},
        title = "{The Evolution of Galaxy Structure Over Cosmic Time}",
      journal = {\araa},
         year = 2014,
       volume = {52},
        pages = {291},
          doi = {10.1146/annurev-astro-081913-040037},
archivePrefix = {arXiv},
       eprint = {1403.2783},
 primaryClass = {astro-ph.CO},
       adsurl = {https://ui.adsabs.harvard.edu/abs/2014ARA&A..52..291C}
}

@ARTICLE{SomervilleDave2015,
       author = {{Somerville}, Rachel S. and {Dav{\'e}}, Romeel},
        title = "{Physical Models of Galaxy Formation in a Cosmological Framework}",
      journal = {\araa},
         year = 2015,
       volume = {53},
        pages = {51},
          doi = {10.1146/annurev-astro-082812-140951},
archivePrefix = {arXiv},
       eprint = {1412.2712},
 primaryClass = {astro-ph.GA},
       adsurl = {https://ui.adsabs.harvard.edu/abs/2015ARA&A..53...51S}
}

@ARTICLE{Ouchi2020,
       author = {{Ouchi}, Masami and {Ono}, Yoshiaki and {Shibuya}, Takatoshi},
        title = "{Observations of the Lyman-{\ensuremath{\alpha}} Universe}",
      journal = {\araa},
         year = 2020,
       volume = {58},
        pages = {617},
          doi = {10.1146/annurev-astro-032620-021859},
archivePrefix = {arXiv},
       eprint = {2012.07960},
 primaryClass = {astro-ph.GA},
       adsurl = {https://ui.adsabs.harvard.edu/abs/2020ARA&A..58..617O}
}

@ARTICLE{Gebhardt2021,
       author = {{Gebhardt}, Karl and {Mentuch Cooper}, Erin and {Ciardullo}, Robin and {Acquaviva}, Viviana and {Bender}, Ralf and {Bowman}, William P. and {Castanheira}, Barbara G. and {Dalton}, Gavin and {Davis}, Dustin and {de Jong}, Roelof S. and others},
        title = "{The Hobby-Eberly Telescope Dark Energy Experiment (HETDEX) Survey Design, Reductions, and Detections}",
      journal = {\apj},
         year = 2021,
       volume = {923},
          eid = {217},
        pages = {217},
          doi = {10.3847/1538-4357/ac2e03},
       adsurl = {https://ui.adsabs.harvard.edu/abs/2021ApJ...923..217G}
}

@ARTICLE{Blaizot2023,
       author = {{Blaizot}, J{\'e}r{\'e}my and {Garel}, Thibault and {Verhamme}, Anne and {Katz}, Harley and {Kimm}, Taysun and {Michel-Dansac}, L{\'e}o and {Mitchell}, Peter D. and {Rosdahl}, Joakim and {Trebitsch}, Maxime},
        title = "{Simulating the diversity of shapes of the Lyman-{\ensuremath{\alpha}} line}",
      journal = {\mnras},
         year = 2023,
       volume = {523},
        pages = {3749},
          doi = {10.1093/mnras/stad1523},
archivePrefix = {arXiv},
       eprint = {2305.10047},
 primaryClass = {astro-ph.GA},
       adsurl = {https://ui.adsabs.harvard.edu/abs/2023MNRAS.523.3749B}
}

@ARTICLE{Yamada2012,
       author = {{Yamada}, T. and {Nakamura}, Y. and {Matsuda}, Y. and {Hayashino}, T. and {Yamauchi}, R. and {Morimoto}, N. and {Kousai}, K. and {Umemura}, M.},
        title = "{Panoramic Survey of Ly{\ensuremath{\alpha}} Emitters at z = 3.1}",
      journal = {\aj},
         year = 2012,
       volume = {143},
          eid = {79},
        pages = {79},
          doi = {10.1088/0004-6256/143/4/79},
archivePrefix = {arXiv},
       eprint = {1202.0087},
 primaryClass = {astro-ph.CO},
       adsurl = {https://ui.adsabs.harvard.edu/abs/2012AJ....143...79Y}
}

@ARTICLE{Higuchi2019,
       author = {{Higuchi}, Ryo and {Ouchi}, Masami and {Ono}, Yoshiaki and {Shibuya}, Takatoshi and {Toshikawa}, Jun and {Harikane}, Yuichi and {Kojima}, Takashi and {Chiang}, Yi-Kuan and {Egami}, Eiichi and {Kashikawa}, Nobunari and others},
        title = "{SILVERRUSH. VII. Subaru/HSC Identifications of Protocluster Candidates at z {\ensuremath{\sim}} 6-7: Implications for Cosmic Reionization}",
      journal = {\apj},
         year = 2019,
       volume = {879},
          eid = {28},
        pages = {28},
          doi = {10.3847/1538-4357/ab2192},
archivePrefix = {arXiv},
       eprint = {1801.00531},
 primaryClass = {astro-ph.GA},
       adsurl = {https://ui.adsabs.harvard.edu/abs/2019ApJ...879...28H}
}

@ARTICLE{Huang2022,
       author = {{Huang}, Yun and {Lee}, Kyoung-Soo and {Cucciati}, Olga and {Lemaux}, Brian C. and {Sawicki}, Marcin and {Malavasi}, Nicola and {Ramakrishnan}, Vandana and {Xue}, Rui and {Cassar{\`a}}, Letizia P. and {Chiang}, Yi-Kuan and others},
        title = "{Evaluating Ly{\ensuremath{\alpha}} Emission as a Tracer of the Largest Cosmic Structure at z {\ensuremath{\sim}} 2.47}",
      journal = {\apj},
         year = 2022,
       volume = {941},
          eid = {134},
        pages = {134},
          doi = {10.3847/1538-4357/ac9ea4},
archivePrefix = {arXiv},
       eprint = {2206.07101},
 primaryClass = {astro-ph.GA},
       adsurl = {https://ui.adsabs.harvard.edu/abs/2022ApJ...941..134H}
}

@ARTICLE{Andrews2025,
       author = {{Andrews}, Moira and {Artale}, M. Celeste and {Kumar}, Ankit and {Lee}, Kyoung-Soo and {Florek}, Tess and {Anand}, Kaustub and {Cerdosino}, Candela and {Ciardullo}, Robin and {Firestone}, Nicole and {Gawiser}, Eric and others},
        title = "{Galaxy populations in protoclusters at cosmic noon}",
      journal = {\aap},
         year = 2025,
       volume = {698},
          eid = {A280},
        pages = {A280},
          doi = {10.1051/0004-6361/202452628},
archivePrefix = {arXiv},
       eprint = {2410.08412},
 primaryClass = {astro-ph.GA},
       adsurl = {https://ui.adsabs.harvard.edu/abs/2025A&A...698A.280A}
}

@ARTICLE{Scoville2007,
       author = {{Scoville}, N. and {Aussel}, H. and {Brusa}, M. and {Capak}, P. and {Carollo}, C.~M. and {Elvis}, M. and {Giavalisco}, M. and {Guzzo}, L. and {Hasinger}, G. and {Impey}, C. and others},
        title = "{The Cosmic Evolution Survey (COSMOS): Overview}",
      journal = {\apjs},
         year = 2007,
       volume = {172},
       number = {1},
        pages = {1},
          doi = {10.1086/516585},
archivePrefix = {arXiv},
       eprint = {astro-ph/0612305},
       adsurl = {https://ui.adsabs.harvard.edu/abs/2007ApJS..172....1S}
}

@ARTICLE{Pierre2004,
       author = {{Pierre}, M. and {Valtchanov}, I. and {Altieri}, B. and {Andreon}, S. and {Bolzonella}, M. and {Bremer}, M. and {Disseau}, L. and {Dos Santos}, S. and {Gandhi}, P. and {Jean}, C. and others},
        title = "{The XMM-LSS survey. Survey design and first results}",
      journal = {\jcap},
         year = 2004,
       volume = {2004},
       number = {9},
          eid = {011},
        pages = {011},
          doi = {10.1088/1475-7516/2004/09/011},
archivePrefix = {arXiv},
       eprint = {astro-ph/0305191},
       adsurl = {https://ui.adsabs.harvard.edu/abs/2004JCAP...09..011P}
}

@ARTICLE{Lan2023,
       author = {{Lan}, Ting-Wen and {Tojeiro}, R. and {Armengaud}, E. and {Prochaska}, J. Xavier and {Davis}, T.~M. and {Alexander}, David M. and {Raichoor}, A. and {Zhou}, Rongpu and {Y{\`e}che}, Christophe and {Balland}, C. and others},
        title = "{The DESI Survey Validation: Results from Visual Inspection of Bright Galaxies, Luminous Red Galaxies, and Emission-line Galaxies}",
      journal = {\apj},
         year = 2023,
       volume = {943},
       number = {1},
          eid = {68},
        pages = {68},
          doi = {10.3847/1538-4357/aca5fa},
archivePrefix = {arXiv},
       eprint = {2208.08516},
 primaryClass = {astro-ph.CO},
       adsurl = {https://ui.adsabs.harvard.edu/abs/2023ApJ...943...68L}
}

@ARTICLE{Cerdosino2026,
       author = {{Cerdosino}, M. Candela and {Padilla}, Nelson and {O'Mill}, Ana Laura and {Gawiser}, Eric and {Firestone}, Nicole M. and {Artale}, Maria Celeste and {Lee}, Kyoung-Soo and {Park}, Changbom and {Yang}, Yujin and {Gronwall}, Caryl and others},
        title = "{ODIN: Using multiplicity of Lyman-alpha emitters to assess star formation activity in dark matter halos}",
      journal = {\aap},
         year = 2026,
       volume = {706},
          eid = {A24},
        pages = {A24},
          doi = {10.1051/0004-6361/202557085},
archivePrefix = {arXiv},
       eprint = {2511.01981},
 primaryClass = {astro-ph.GA}
}

@ARTICLE{Ebina2025,
       author = {{Ebina}, Haruki and {White}, Martin and {Raichoor}, Anand and {Dey}, Arjun and {Schlegel}, David and {Lang}, Dustin and {Luo}, Y. and {Aguilar}, J. and {Ahlen}, S. and {Anand}, A. and others},
        title = "{Clustering analysis of medium-band selected high-redshift galaxies}",
      journal = {\jcap},
         year = 2026,
          volume = {2026},
       number = {3},
          eid = {019},
        pages = {019},
          doi = {10.1088/1475-7516/2026/03/019},
archivePrefix = {arXiv},
       eprint = {2509.26467},
 primaryClass = {astro-ph.CO},
       adsurl = {https://ui.adsabs.harvard.edu/abs/2026JCAP...03..019E}
}

@ARTICLE{Stanley2019,
       author = {{Stanley}, F. and {Jolly}, J.~B. and {K{\"o}nig}, S. and {Knudsen}, K.~K.},
        title = "{A spectral stacking analysis to search for faint outflow signatures in z {\ensuremath{\sim}} 6 quasars}",
      journal = {\aap},
         year = 2019,
        month = nov,
       volume = {631},
          eid = {A78},
        pages = {A78},
          doi = {10.1051/0004-6361/201834530},
archivePrefix = {arXiv},
       eprint = {1908.11395},
}

@ARTICLE{Yen2016,
  author       = {{Yen}, Hsi-Wei and {Koch}, Patrick M. and {Liu}, Hauyu Baobab and {Puspitaningrum}, Evaria and {Hirano}, Naomi and {Lee}, Chin-Fei and {Takakuwa}, Shigehisa},
  title        = "{Stacking Spectra in Protoplanetary Disks: Detecting Intensity Profiles from Hidden Molecular Lines in HD 163296}",
  journal      = {\apj},
  year         = 2016,
  month        = dec,
  volume       = {832},
  number       = {2},
  eid          = {204},
  pages        = {204},
  doi          = {10.3847/0004-637X/832/2/204},
  archivePrefix= {arXiv},
  eprint       = {1610.01780},
  primaryClass = {astro-ph.SR},
  adsurl       = {https://ui.adsabs.harvard.edu/abs/2016ApJ...832..204Y}
}

@ARTICLE{DESIDR1,
       author = {{DESI Collaboration} and {Abdul Karim}, M. and {Adame}, A.~G. and {Aguado}, D. and {Aguilar}, J. and others},
        title = "{Data Release 1 of the Dark Energy Spectroscopic Instrument}",
      journal = {\aj},
         year = 2026,
        month = apr,
       volume = {171},
       number = {5},
          eid = {285},
        pages = {285},
          doi = {10.3847/1538-3881/ae4c43},
archivePrefix = {arXiv},
       eprint = {2503.14745}
}

@ARTICLE{Donley2012,
       author = {{Donley}, J.~L. and {Koekemoer}, A.~M. and {Brusa}, M. and {Capak}, P. and {Cardamone}, C.~N. and {Civano}, F. and {Ilbert}, O. and {Impey}, C.~D. and {Kartaltepe}, J.~S. and {Miyaji}, T. and {Salvato}, M. and {Sanders}, D.~B. and {Trump}, J.~R. and {Zamorani}, G.},
        title = "{Identifying Luminous Active Galactic Nuclei in Deep Surveys: Revised IRAC Selection Criteria}",
      journal = {\apj},
         year = 2012,
        month = apr,
       volume = {748},
       number = {2},
          eid = {142},
        pages = {142},
          doi = {10.1088/0004-637X/748/2/142},
archivePrefix = {arXiv},
       eprint = {1201.3899},
 primaryClass = {astro-ph.CO},
       adsurl = {https://ui.adsabs.harvard.edu/abs/2012ApJ...748..142D}
}

@ARTICLE{SE96,
       author = {{Bertin}, E. and {Arnouts}, S.},
        title = "{SExtractor: Software for source extraction.}",
      journal = {\aaps},
         year = 1996,
        month = jun,
       volume = {117},
        pages = {393-404},
          doi = {10.1051/aas:1996164},
       adsurl = {https://ui.adsabs.harvard.edu/abs/1996A&AS..117..393B}
}

@article{Nakajima2014,
  author = {Nakajima, Kimihiko and Ouchi, Masami},
  title = {Ionization State of Interstellar Medium in High-Redshift Galaxies: A Possible Explanation for the Weak Nebular Lines in z > 7 Galaxies},
  journal = {\mnras},
  volume = {442},
  number = {1},
  pages = {900--916},
  year = {2014},
  doi = {10.1093/mnras/stu902}
}

@article{Jaskot2016,
  author = {Jaskot, A. E. and Ravindranath, S.},
  title = {UV Emission Line Diagnostics of Low-metallicity Star-forming Galaxies},
  journal = {\apj},
  volume = {833},
  number = {2},
  pages = {136},
  year = {2016},
  doi = {10.3847/1538-4357/833/2/136}
}

@ARTICLE{Steidel1996,
       author = {{Steidel}, Charles C. and {Giavalisco}, Mauro and {Pettini}, Max and {Dickinson}, Mark and {Adelberger}, Kurt L.},
        title = "{Spectroscopic Confirmation of a Population of Normal Star-forming Galaxies at Redshifts Z > 3}",
      journal = {\apjl},
         year = 1996,
        month = may,
       volume = {462},
        pages = {L17},
          doi = {10.1086/310029},
archivePrefix = {arXiv},
       eprint = {astro-ph/9602024},
 primaryClass = {astro-ph},
       adsurl = {https://ui.adsabs.harvard.edu/abs/1996ApJ...462L..17S}
}

@ARTICLE{Berry2012,
       author = {{Berry}, Michael and {Gawiser}, Eric and {Guaita}, Lucia and {Padilla}, Nelson and {Treister}, Ezequiel and {Blanc}, Guillermo A. and {Ciardullo}, Robin and {Francke}, Harold and {Gronwall}, Caryl},
        title = "{Stacked Rest-frame Ultraviolet Spectra of Ly{\ensuremath{\alpha}}-emitting and Continuum-selected Galaxies at 2 < z < 3.5}",
      journal = {\apj},
         year = 2012,
        month = apr,
       volume = {749},
       number = {1},
          eid = {4},
        pages = {4},
          doi = {10.1088/0004-637X/749/1/4},
archivePrefix = {arXiv},
       eprint = {1201.5630},
 primaryClass = {astro-ph.CO},
       adsurl = {https://ui.adsabs.harvard.edu/abs/2012ApJ...749....4B}
}

@ARTICLE{Chisholm2019,
       author = {{Chisholm}, J. and {Rigby}, J.~R. and {Bayliss}, M. and {Berg}, D.~A. and {Dahle}, H. and {Gladders}, M. and {Sharon}, K.},
        title = "{Constraining the Metallicities, Ages, Star Formation Histories, and Ionizing Continua of Extragalactic Massive Star Populations}",
      journal = {\apj},
         year = 2019,
        month = sep,
       volume = {882},
       number = {2},
          eid = {182},
        pages = {182},
          doi = {10.3847/1538-4357/ab3104},
archivePrefix = {arXiv},
       eprint = {1905.04314},
}

@article{Bond1996,
  author = {Bond, J. R. and Kofman, L. and Pogosyan, D.},
  title = {How filaments of galaxies are woven into the cosmic web},
  journal = {\nat},
  volume = {380},
  pages = {603--606},
  year = {1996},
  doi = {10.1038/380603a0}
}

@ARTICLE{Springel2006,
       author = {{Springel}, Volker and {Frenk}, Carlos S. and {White}, Simon D.~M.},
        title = "{The large-scale structure of the Universe}",
      journal = {\nat},
         year = 2006,
        month = apr,
       volume = {440},
       number = {7088},
        pages = {1137-1144},
          doi = {10.1038/nature04805},
archivePrefix = {arXiv},
       eprint = {astro-ph/0604561},
 primaryClass = {astro-ph},
       adsurl = {https://ui.adsabs.harvard.edu/abs/2006Natur.440.1137S}
}

@ARTICLE{MadauDickinson2014,
       author = {{Madau}, Piero and {Dickinson}, Mark},
        title = "{Cosmic Star-Formation History}",
      journal = {\araa},
         year = 2014,
        month = aug,
       volume = {52},
        pages = {415-486},
          doi = {10.1146/annurev-astro-081811-125615},
archivePrefix = {arXiv},
       eprint = {1403.0007},
 primaryClass = {astro-ph.CO},
       adsurl = {https://ui.adsabs.harvard.edu/abs/2014ARA&A..52..415M}
}

@ARTICLE{Erb2014,
       author = {{Erb}, Dawn K. and {Steidel}, Charles C. and {Trainor}, Ryan F. and {Bogosavljevi{\'c}}, Milan and {Shapley}, Alice E. and {Nestor}, Daniel B. and {Kulas}, Kristin R. and {Law}, David R. and {Strom}, Allison L. and {Rudie}, Gwen C. and {Reddy}, Naveen A. and {Pettini}, Max and {Konidaris}, Nicholas P. and {Mace}, Gregory and {Matthews}, Keith and {McLean}, Ian S.},
        title = "{The Ly{\ensuremath{\alpha}} Properties of Faint Galaxies at z \raisebox{-0.5ex}\textasciitilde 2-3 with Systemic Redshifts and Velocity Dispersions from Keck-MOSFIRE}",
      journal = {\apj},
         year = 2014,
        month = nov,
       volume = {795},
       number = {1},
          eid = {33},
        pages = {33},
          doi = {10.1088/0004-637X/795/1/33},
archivePrefix = {arXiv},
       eprint = {1408.3638},
 primaryClass = {astro-ph.GA},
       adsurl = {https://ui.adsabs.harvard.edu/abs/2014ApJ...795...33E}
}

@ARTICLE{Lemaux2020,
       author = {{Lemaux}, B.~C. and {Le F{\`e}vre}, O. and {Cucciati}, O. and {Ribeiro}, B. and {Tasca}, L.~A.~M. and {Zamorani}, G. and {Ilbert}, O. and {Thomas}, R. and {Bardelli}, S. and {Cassata}, P. and {Hathi}, N.~P. and {Pforr}, J. and {Smol{\v{c}}i{\'c}}, V. and {Delvecchio}, I. and {Novak}, M. and {Berta}, S. and {McCracken}, H.~J. and {Koekemoer}, A. and {Amor{\'\i}n}, R. and {Garilli}, B. and {Maccagni}, D. and {Schaerer}, D. and {Zucca}, E.},
        title = "{The VIMOS Ultra-Deep Survey: Emerging from the dark, a massive proto-cluster at z   4.57}",
      journal = {\aap},
         year = 2018,
        month = jul,
       volume = {615},
          eid = {A77},
        pages = {A77},
          doi = {10.1051/0004-6361/201730870},
archivePrefix = {arXiv},
       eprint = {1703.10170},
 primaryClass = {astro-ph.GA},
       adsurl = {https://ui.adsabs.harvard.edu/abs/2018A&A...615A..77L}
}

@ARTICLE{Steidel2005,
       author = {{Steidel}, Charles C. and {Adelberger}, Kurt L. and {Shapley}, Alice E. and {Erb}, Dawn K. and {Reddy}, Naveen A. and {Pettini}, Max},
        title = "{Spectroscopic Identification of a Protocluster at z=2.300: Environmental Dependence of Galaxy Properties at High Redshift}",
      journal = {\apj},
         year = 2005,
        month = jun,
       volume = {626},
       number = {1},
        pages = {44-50},
          doi = {10.1086/429989},
archivePrefix = {arXiv},
       eprint = {astro-ph/0502432},
 primaryClass = {astro-ph},
       adsurl = {https://ui.adsabs.harvard.edu/abs/2005ApJ...626...44S}
}

@ARTICLE{Overzier2016,
       author = {{Overzier}, Roderik A.},
        title = "{The realm of the galaxy protoclusters. A review}",
      journal = {\aapr},
         year = 2016,
        month = nov,
       volume = {24},
       number = {1},
          eid = {14},
        pages = {14},
          doi = {10.1007/s00159-016-0100-3},
archivePrefix = {arXiv},
       eprint = {1610.05201},
 primaryClass = {astro-ph.GA},
       adsurl = {https://ui.adsabs.harvard.edu/abs/2016A&ARv..24...14O}
}

@article{Verhamme2006,
  author       = {Verhamme, Anne and Schaerer, Daniel and Maselli, Antonella},
  title        = {Three-dimensional Ly$\alpha$ radiation transfer. I. Understanding Ly$\alpha$ line profile morphologies},
  journal      = {\aap},
  volume       = {460},
  number       = {2},
  pages        = {397-413},
  year         = {2006},
  doi          = {10.1051/0004-6361:20065554}
}

@article{Kulas2012,
  author       = {Kulas, Kris and Shapley, Alice E. and Kollmeier, Juna A. and Zheng, Zheng and Steidel, Charles C. and Hainline, Kevin N.},
  title        = {Constraints on the Circumgalactic Medium of Lyman Break Galaxies at $z \sim 2.3$ from Ly$\alpha$ Spectroscopy},
  journal      = {\apj},
  volume       = {745},
  number       = {1},
  pages        = {33},
  year         = {2012},
  doi          = {10.1088/0004-637X/745/1/33}
}

@ARTICLE{newman25,
       author = {{Newman}, Andrew B. and {Qezlou}, Mahdi and {Rudie}, Gwen C. and {Chartab}, Nima and {Blanc}, Guillermo A. and {Kelson}, Daniel D. and {Bird}, Simeon and {Casey}, Caitlin and {Congiu}, Enrico and {Cucciati}, Olga and {Hung}, Denise and {Lemaux}, Brian C. and {P{\'e}rez}, Victoria and {Zavala}, Jorge},
        title = "{LATIS: A Sample of IGM-selected Protoclusters and Protogroups at z {\ensuremath{\sim}} 2.5}",
      journal = {\apj},
         year = 2025,
        month = jul,
       volume = {988},
       number = {1},
          eid = {47},
        pages = {47},
          doi = {10.3847/1538-4357/ade0b2},
archivePrefix = {arXiv},
       eprint = {2507.10948},
 primaryClass = {astro-ph.GA},
       adsurl = {https://ui.adsabs.harvard.edu/abs/2025ApJ...988...47N}
}

@ARTICLE{ravoux20,
       author = {{Ravoux}, C. and {Armengaud}, E. and {Walther}, M. and {Etourneau}, T. and {Pomar{\`e}de}, D. and {Palanque-Delabrouille}, N. and {Y{\`e}che}, C. and {Bautista}, J. and {du Mas des Bourboux}, H. and {Chabanier}, S. and {Dawson}, K. and {Le Goff}, J.-M. and {Lyke}, B. and {Myers}, A.~D. and {Petitjean}, P. and {Pieri}, M.~M. and {Rich}, J. and {Rossi}, G. and {Schneider}, D.~P.},
        title = "{A tomographic map of the large-scale matter distribution using the eBOSS{\textemdash}Stripe 82 Ly{\ensuremath{\alpha}} forest}",
      journal = {\jcap},
         year = 2020,
        month = jul,
       volume = {2020},
       number = {7},
          eid = {010},
        pages = {010},
          doi = {10.1088/1475-7516/2020/07/010},
archivePrefix = {arXiv},
       eprint = {2004.01448},
 primaryClass = {astro-ph.CO},
       adsurl = {https://ui.adsabs.harvard.edu/abs/2020JCAP...07..010R}
}

@ARTICLE{Harikane2019,
       author = {{Harikane}, Yuichi and {Ouchi}, Masami and {Ono}, Yoshiaki and {Fujimoto}, Seiji and {Donevski}, Darko and {Shibuya}, Takatoshi and {Faisst}, Andreas L. and {Goto}, Tomotsugu and {Hatsukade}, Bunyo and {Kashikawa}, Nobunari and {Kohno}, Kotaro and {Hashimoto}, Takuya and {Higuchi}, Ryo and {Inoue}, Akio K. and {Lin}, Yen-Ting and {Martin}, Crystal L. and {Overzier}, Roderik and {Smail}, Ian and {Toshikawa}, Jun and {Umehata}, Hideki and {Ao}, Yiping and {Chapman}, Scott and {Clements}, David L. and {Im}, Myungshin and {Jing}, Yipeng and {Kawaguchi}, Toshihiro and {Lee}, Chien-Hsiu and {Lee}, Minju M. and {Lin}, Lihwai and {Matsuoka}, Yoshiki and {Marinello}, Murilo and {Nagao}, Tohru and {Onodera}, Masato and {Toft}, Sune and {Wang}, Wei-Hao},
        title = "{SILVERRUSH. VIII. Spectroscopic Identifications of Early Large-scale Structures with Protoclusters over 200 Mpc at z {\ensuremath{\sim}} 6-7: Strong Associations of Dusty Star-forming Galaxies}",
      journal = {\apj},
         year = 2019,
        month = oct,
       volume = {883},
       number = {2},
          eid = {142},
        pages = {142},
          doi = {10.3847/1538-4357/ab2cd5},
archivePrefix = {arXiv},
       eprint = {1902.09555},
 primaryClass = {astro-ph.GA},
       adsurl = {https://ui.adsabs.harvard.edu/abs/2019ApJ...883..142H}
}

@article{Toshikawa2018,
    author = {Toshikawa, Jun and Uchiyama, Hisakazu and Kashikawa, Nobunari and Ouchi, Masami and Overzier, Roderik and Ono, Yoshiaki and Harikane, Yuichi and Ishikawa, Shogo and Kodama, Tadayuki and Matsuda, Yuichi and Lin, Yen-Ting and Onoue, Masafusa and Tanaka, Masayuki and Nagao, Tohru and Akiyama, Masayuki and Komiyama, Yutaka and Goto, Tomotsugu and Lee, Chien-Hsiu},
    title = {GOLDRUSH. III. A systematic search for protoclusters at zÂ âˆ¼Â 4 based on the \&gt;100Â deg2 area},
    journal = {\pasj},
    volume = {70},
    number = {SP1},
    pages = {S12},
    year = {2018},
    month = {01},
    issn = {0004-6264},
    doi = {10.1093/pasj/psx102},
    url = {https://doi.org/10.1093/pasj/psx102},
    eprint = {https://academic.oup.com/pasj/article-pdf/70/SP1/S12/54675211/pasj_70_sp1_s12.pdf},
}

@ARTICLE{Gronke2016,
       author = {{Gronke}, M. and {Dijkstra}, M.},
        title = "{Lyman-{\ensuremath{\alpha}} Spectra from Multiphase Outflows, and their Connection to Shell Models}",
      journal = {\apj},
         year = 2016,
        month = jul,
       volume = {826},
       number = {1},
          eid = {14},
        pages = {14},
          doi = {10.3847/0004-637X/826/1/14},
archivePrefix = {arXiv},
       eprint = {1604.06805},
 primaryClass = {astro-ph.GA},
       adsurl = {https://ui.adsabs.harvard.edu/abs/2016ApJ...826...14G}
}

@ARTICLE{Gronke2015,
       author = {{Gronke}, M. and {Bull}, P. and {Dijkstra}, M.},
        title = "{A Systematic Study of Lyman-{\ensuremath{\alpha}} Transfer through Outflowing Shells: Model Parameter Estimation}",
      journal = {\apj},
         year = 2015,
        month = oct,
       volume = {812},
       number = {2},
          eid = {123},
        pages = {123},
          doi = {10.1088/0004-637X/812/2/123},
archivePrefix = {arXiv},
       eprint = {1506.03836},
 primaryClass = {astro-ph.GA},
       adsurl = {https://ui.adsabs.harvard.edu/abs/2015ApJ...812..123G}
}

@ARTICLE{Shimasaku2003,
       author = {{Shimasaku}, K. and {Ouchi}, M. and {Okamura}, S. and {Kashikawa}, N. and {Doi}, M. and {Furusawa}, H. and {Hamabe}, M. and {Hayashino}, T. and {Kawabata}, K. and {Kimura}, M. and {Kodaira}, K. and {Komiyama}, Y. and {Matsuda}, Y. and {Miyazaki}, M. and {Miyazaki}, S. and {Nakata}, F. and {Ohta}, K. and {Ohyama}, Y. and {Sekiguchi}, M. and {Shioya}, Y. and {Tamura}, H. and {Taniguchi}, Y. and {Yagi}, M. and {Yamada}, T. and {Yasuda}, N.},
        title = "{Subaru Deep Survey. IV. Discovery of a Large-Scale Structure at Redshift \raisebox{-0.5ex}\textasciitilde=5}",
      journal = {\apjl},
         year = 2003,
        month = apr,
       volume = {586},
       number = {2},
        pages = {L111-L114},
          doi = {10.1086/374880},
archivePrefix = {arXiv},
       eprint = {astro-ph/0302466},
 primaryClass = {astro-ph},
       adsurl = {https://ui.adsabs.harvard.edu/abs/2003ApJ...586L.111S}
}

@ARTICLE{Nilsson2009,
       author = {{Nilsson}, K.~K. and {Tapken}, C. and {M{\o}ller}, P. and {Freudling}, W. and {Fynbo}, J.~P.~U. and {Meisenheimer}, K. and {Laursen}, P. and {{\"O}stlin}, G.},
        title = "{Evolution in the properties of Lyman-{\ensuremath{\alpha}} emitters from redshifts z \raisebox{-0.5ex}\textasciitilde 3 to z \raisebox{-0.5ex}\textasciitilde 2}",
      journal = {\aap},
         year = 2009,
        month = apr,
       volume = {498},
       number = {1},
        pages = {13-23},
          doi = {10.1051/0004-6361/200810881},
archivePrefix = {arXiv},
       eprint = {0812.3152},
 primaryClass = {astro-ph},
       adsurl = {https://ui.adsabs.harvard.edu/abs/2009A&A...498...13N}
}

@ARTICLE{Shimakawa2017,
       author = {{Shimakawa}, Rhythm and {Kodama}, Tadayuki and {Hayashi}, Masao and {Tanaka}, Ichi and {Matsuda}, Yuichi and {Kashikawa}, Nobunari and {Shibuya}, Takatoshi and {Tadaki}, Ken-ichi and {Koyama}, Yusei and {Suzuki}, Tomoko L. and {Yamamoto}, Moegi},
        title = "{Direct evidence for Ly{\ensuremath{\alpha}} depletion in the protocluster core}",
      journal = {\mnras},
         year = 2017,
        month = jun,
       volume = {468},
       number = {1},
        pages = {L21-L25},
          doi = {10.1093/mnrasl/slx019},
archivePrefix = {arXiv},
       eprint = {1702.00100},
 primaryClass = {astro-ph.GA},
       adsurl = {https://ui.adsabs.harvard.edu/abs/2017MNRAS.468L..21S}
}

@ARTICLE{OkeKorycansky1982,
       author = {{Oke}, J.~B. and {Korycansky}, D.~G.},
        title = "{The mean absorption of QSO spectra by the intergalactic medium}",
      journal = {\apj},
         year = 1982,
       volume = {255},
        pages = {11-18},
          doi = {10.1086/159797},
}

@ARTICLE{Zuo1993,
       author = {{Zuo}, Lin},
        title = "{A semi-analytic method for calculating D A evolution.}",
      journal = {\aap},
         year = 1993,
        month = nov,
       volume = {278},
        pages = {343-350},
       adsurl = {https://ui.adsabs.harvard.edu/abs/1993A&A...278..343Z}
}

@ARTICLE{FaucherGiguere2008,
       author = {{Faucher-Gigu{\`e}re}, Claude-Andr{\'e} and {Lidz}, Adam and {Hernquist}, Lars and {Zaldarriaga}, Matias},
        title = "{Evolution of the Intergalactic Opacity: Implications for the Ionizing Background, Cosmic Star Formation, and Quasar Activity}",
      journal = {\apj},
         year = 2008,
        month = nov,
       volume = {688},
       number = {1},
        pages = {85-107},
          doi = {10.1086/592289},
archivePrefix = {arXiv},
       eprint = {0807.4177},
 primaryClass = {astro-ph},
       adsurl = {https://ui.adsabs.harvard.edu/abs/2008ApJ...688...85F}
}

@article{Madau1995,
  author       = {Madau, Piero},
  title        = {Radiative Transfer in a Clumpy Universe: The Colors of High-Redshift Galaxies},
  journal      = {\apj},
  year         = {1995},
  volume       = {441},
  pages        = {18--27},
  doi          = {10.1086/175332}
}

@ARTICLE{Lee2016,
       author = {{Lee}, Khee-Gan and {Hennawi}, Joseph F. and {White}, Martin and {Prochaska}, J. Xavier and {Font-Ribera}, Andreu and {Schlegel}, David J. and {Rich}, R. Michael and {Suzuki}, Nao and {Stark}, Casey W. and {Le F{\`e}vre}, Olivier and {Nugent}, Peter E. and {Salvato}, Mara and {Zamorani}, Gianni},
        title = "{Shadow of a Colossus: A z = 2.44 Galaxy Protocluster Detected in 3D Ly{\ensuremath{\alpha}} Forest Tomographic Mapping of the COSMOS Field}",
      journal = {\apj},
         year = 2016,
        month = feb,
       volume = {817},
       number = {2},
          eid = {160},
        pages = {160},
          doi = {10.3847/0004-637X/817/2/160},
archivePrefix = {arXiv},
       eprint = {1509.02833},
 primaryClass = {astro-ph.CO},
       adsurl = {https://ui.adsabs.harvard.edu/abs/2016ApJ...817..160L}
}

@ARTICLE{Miller2021,
       author = {{Miller}, Joel S.~A. and {Bolton}, James S. and {Hatch}, Nina A.},
        title = "{Searching for the shadows of giants - II. The effect of local ionization on the Ly {\ensuremath{\alpha}} absorption signatures of protoclusters at redshift z   2.4}",
      journal = {\mnras},
         year = 2021,
        month = oct,
       volume = {506},
       number = {4},
        pages = {6001-6013},
          doi = {10.1093/mnras/stab2083},
archivePrefix = {arXiv},
       eprint = {2107.07307},
 primaryClass = {astro-ph.CO},
       adsurl = {https://ui.adsabs.harvard.edu/abs/2021MNRAS.506.6001M}
}

@article{Inoue2014,
  author       = {Inoue, Akio K. and Shimizu, Ikkoh and Iwata, Ikuru and Tanaka, Masayuki},
  title        = {An updated analytic model for attenuation by the intergalactic medium},
  journal      = {\mnras},
  year         = {2014},
  volume       = {442},
  number       = {2},
  pages        = {1805--1820},
  doi          = {10.1093/mnras/stu936},
  eprint       = {1404.4631},
  archivePrefix= {arXiv},
  primaryClass = {astro-ph.CO}
}

@ARTICLE{Becker2013,
       author = {{Becker}, George D. and {Bolton}, James S.},
        title = "{New measurements of the ionizing ultraviolet background over 2 < z < 5 and implications for hydrogen reionization}",
      journal = {\mnras},
         year = 2013,
        month = dec,
       volume = {436},
       number = {2},
        pages = {1023-1039},
          doi = {10.1093/mnras/stt1610},
archivePrefix = {arXiv},
       eprint = {1307.2259},
 primaryClass = {astro-ph.CO},
       adsurl = {https://ui.adsabs.harvard.edu/abs/2013MNRAS.436.1023B}
}

@ARTICLE{Erb2010,
       author = {{Erb}, Dawn K. and {Pettini}, Max and {Shapley}, Alice E. and {Steidel}, Charles C. and {Law}, David R. and {Reddy}, Naveen A.},
        title = "{Physical Conditions in a Young, Unreddened, Low-metallicity Galaxy at High Redshift}",
      journal = {\apj},
         year = 2010,
        month = aug,
       volume = {719},
       number = {2},
        pages = {1168-1190},
          doi = {10.1088/0004-637X/719/2/1168},
archivePrefix = {arXiv},
       eprint = {1006.5456},
 primaryClass = {astro-ph.CO},
       adsurl = {https://ui.adsabs.harvard.edu/abs/2010ApJ...719.1168E}
}

@ARTICLE{Finley2017,
       author = {{Finley}, Hayley and {Bouch{\'e}}, Nicolas and {Contini}, Thierry and {Paalvast}, Mieke and {Boogaard}, Leindert and {Maseda}, Michael and {Bacon}, Roland and {Blaizot}, J{\'e}r{\'e}my and {Brinchmann}, Jarle and {Epinat}, Beno{\^\i}t and {Feltre}, Anna and {Marino}, Raffaella Anna and {Muzahid}, Sowgat and {Richard}, Johan and {Schaye}, Joop and {Verhamme}, Anne and {Weilbacher}, Peter M. and {Wisotzki}, Lutz},
        title = "{The MUSE Hubble Ultra Deep Field Survey. VII. Fe II* emission in star-forming galaxies}",
      journal = {\aap},
         year = 2017,
        month = dec,
       volume = {608},
          eid = {A7},
        pages = {A7},
          doi = {10.1051/0004-6361/201731499},
archivePrefix = {arXiv},
       eprint = {1710.09195},
 primaryClass = {astro-ph.GA},
       adsurl = {https://ui.adsabs.harvard.edu/abs/2017A&A...608A...7F}
}

@ARTICLE{Maseda2017,
   author = {{Maseda}, M.~V. and {Brinchmann}, J. and {Franx}, M. and {Bacon}, R. and {Bouwens}, R.~J. and {Schmidt}, K.~B. and {Boogaard}, L.~A. and {Contini}, T. and {Feltre}, A. and {Inami}, H. and {Kollatschny}, W. and {Marino}, R.~A. and {Richard}, J. and {Verhamme}, A. and {Wisotzki}, L.},
    title = "{The MUSE Hubble Ultra Deep Field Survey. IV. Global properties of C III] emitters}",
  journal = {\aap},
     year = 2017,
   volume = {608},
      eid = {A4},
    pages = {A4},
      doi = {10.1051/0004-6361/201730985}
}

@ARTICLE{Gawiser2006,
       author = {{Gawiser}, E. and {van Dokkum}, P.~G. and {Gronwall}, C. and {Ciardullo}, R. and {Blanc}, G.~A. and {Castander}, F.~J. and {Feldmeier}, J. and {Francke}, H. and {Franx}, M. and {Haberzettl}, L. and {Herrera}, D. and {Hickey}, T. and {Infante}, L. and {Lira}, P. and {Maza}, J. and {Quadri}, R. and {Richardson}, A. and {Schawinski}, K. and {Schirmer}, M. and {Taylor}, E.~N. and {Treister}, E. and {Urry}, C.~M. and {Virani}, S.~N.},
        title = "{The Physical Nature of Ly{\ensuremath{\alpha}}-emitting Galaxies at z=3.1}",
      journal = {\apjl},
         year = 2006,
        month = may,
       volume = {642},
       number = {1},
        pages = {L13-L16},
          doi = {10.1086/504467},
archivePrefix = {arXiv},
       eprint = {astro-ph/0603244},
 primaryClass = {astro-ph},
       adsurl = {https://ui.adsabs.harvard.edu/abs/2006ApJ...642L..13G},
}

@ARTICLE{Gronwall2007,
       author = {{Gronwall}, C. and {Ciardullo}, R. and {Hickey}, T. and {Gawiser}, E. and {Feldmeier}, J.~J. and {van Dokkum}, P.~G. and {Urry}, C.~M. and {Herrera}, D. and {Lehmer}, B.~D. and {Infante}, L. and {Orsi}, A. and {Marchesini}, D. and {Blanc}, G.~A. and {Francke}, H. and {Lira}, P. and {Treister}, E.},
        title = "{Ly{\ensuremath{\alpha}} Emission-Line Galaxies at z=3.1 in the Extended Chandra Deep Field-South}",
      journal = {\apj},
         year = 2007,
        month = sep,
       volume = {667},
       number = {1},
        pages = {79-91},
          doi = {10.1086/520324},
archivePrefix = {arXiv},
       eprint = {0705.3917},
 primaryClass = {astro-ph},
       adsurl = {https://ui.adsabs.harvard.edu/abs/2007ApJ...667...79G},
}

@ARTICLE{Guaita2010,
       author = {{Guaita}, L. and {Gawiser}, E. and {Padilla}, N. and {Francke}, H. and {Bond}, N.~A. and {Gronwall}, C. and {Ciardullo}, R. and {Feldmeier}, J.~J. and {Sinawa}, S. and {Blanc}, G.~A. and {Virani}, S.},
        title = "{Ly{\ensuremath{\alpha}}-emitting Galaxies at z = 2.1 in ECDF-S: Building Blocks of Typical Present-day Galaxies?}",
      journal = {\apj},
         year = 2010,
        month = apr,
       volume = {714},
       number = {1},
        pages = {255-269},
          doi = {10.1088/0004-637X/714/1/255},
archivePrefix = {arXiv},
       eprint = {0910.2244},
 primaryClass = {astro-ph.CO},
       adsurl = {https://ui.adsabs.harvard.edu/abs/2010ApJ...714..255G},
}

@ARTICLE{Im2024,
       author = {{Im}, Sang Hyeok and {Hwang}, Ho Seong and {Park}, Jaehong and {Lee}, Jaehyun and {Song}, Hyunmi and {Appleby}, Stephen and {Dubois}, Yohan and {Few}, C. Gareth and {Gibson}, Brad K. and {Kim}, Juhan and {Kim}, Yonghwi and {Park}, Changbom and {Pichon}, Christophe and {Shin}, Jihye and {Snaith}, Owain N. and {Artale}, M. Celeste and {Gawiser}, Eric and {Guaita}, Lucia and {Jeong}, Woong-Seob and {Lee}, Kyoung-Soo and {Padilla}, Nelson and {Ramakrishnan}, Vandana and {Troncoso}, Paulina and {Yang}, Yujin},
        title = "{Testing Ly{\ensuremath{\alpha}} Emitters and Lyman-break Galaxies as Tracers of Large-scale Structures at High Redshifts}",
      journal = {\apj},
         year = 2024,
        month = sep,
       volume = {972},
       number = {2},
        pages = {196},
          doi = {10.3847/1538-4357/ad67d2},
archivePrefix = {arXiv},
       eprint = {2407.18602},
 primaryClass = {astro-ph.GA},
       adsurl = {https://ui.adsabs.harvard.edu/abs/2024ApJ...972..196I},
}

@ARTICLE{Astropy2013,
       author = {{Astropy Collaboration} and {Robitaille}, Thomas P. and {Tollerud}, Erik J. and others},
        title = "{Astropy: A community Python package for astronomy}",
      journal = {\aap},
         year = 2013,
        month = oct,
       volume = {558},
          eid = {A33},
        pages = {A33},
          doi = {10.1051/0004-6361/201322068},
archivePrefix = {arXiv},
       eprint = {1307.6212},
}

@ARTICLE{Cardelli1989,
       author = {{Cardelli}, Jason A. and {Clayton}, Geoffrey C. and {Mathis}, John S.},
        title = "{The relationship between infrared, optical, and ultraviolet extinction}",
      journal = {\apj},
         year = 1989,
        month = oct,
       volume = {345},
        pages = {245-256},
          doi = {10.1086/167900},
       adsurl = {https://ui.adsabs.harvard.edu/abs/1989ApJ...345..245C},
}

@ARTICLE{Astropy2018,
       author = {{Astropy Collaboration} and {Price-Whelan}, A.~M. and {Sip{\H{o}}cz}, B.~M. and others},
        title = "{The Astropy Project: Building an Open-science Project and Status of the v2.0 Core Package}",
      journal = {\aj},
         year = 2018,
        month = sep,
       volume = {156},
       number = {3},
          eid = {123},
        pages = {123},
          doi = {10.3847/1538-3881/aabc4f},
archivePrefix = {arXiv},
       eprint = {1801.02634},
}

@ARTICLE{Astropy2022,
       author = {{Astropy Collaboration} and {Price-Whelan}, Adrian M. and {Lim}, Pey Lian and others},
        title = "{The Astropy Project: Sustaining and Growing a Community-oriented Open-source Project and the Latest Major Release (v5.0) of the Core Package}",
      journal = {\apj},
         year = 2022,
        month = aug,
       volume = {935},
       number = {2},
          eid = {167},
        pages = {167},
          doi = {10.3847/1538-4357/ac7c74},
archivePrefix = {arXiv},
       eprint = {2206.14220},
}

@ARTICLE{Steidel2010,
       author = {{Steidel}, Charles C. and {Erb}, Dawn K. and {Shapley}, Alice E. and {Pettini}, Max and {Reddy}, Naveen and {Bogosavljevi{\'c}}, Milan and {Rudie}, Gwen C. and {Rakic}, Olivera},
        title = "{The Structure and Kinematics of the Circumgalactic Medium from Far-ultraviolet Spectra of z \raisebox{-0.5ex}\textasciitilde= 2-3 Galaxies}",
      journal = {\apj},
         year = 2010,
        month = jul,
       volume = {717},
       number = {1},
        pages = {289-322},
          doi = {10.1088/0004-637X/717/1/289},
archivePrefix = {arXiv},
       eprint = {1003.0679},
 primaryClass = {astro-ph.CO},
       adsurl = {https://ui.adsabs.harvard.edu/abs/2010ApJ...717..289S}
}

@ARTICLE{Muzahid2020,
       author = {{Muzahid}, Sowgat and {Schaye}, Joop and {Marino}, Raffaella Anna and {Cantalupo}, Sebastiano and {Brinchmann}, Jarle and {Contini}, Thierry and {Wendt}, Martin and {Wisotzki}, Lutz and {Zabl}, Johannes and {Bouch{\'e}}, Nicolas and {Akhlaghi}, Mohammad and {Chen}, Hsiao-Wen and {Claeyssens}, Ad{\'e}la{\^\i}de and {Johnson}, Sean and {Leclercq}, Floriane and {Maseda}, Michael and {Matthee}, Jorryt and {Richard}, Johan and {Urrutia}, Tanya and {Verhamme}, Anne},
        title = "{MUSEQuBES: calibrating the redshifts of Ly {\ensuremath{\alpha}} emitters using stacked circumgalactic medium absorption profiles}",
      journal = {\mnras},
         year = 2020,
        month = aug,
       volume = {496},
       number = {2},
        pages = {1013-1022},
          doi = {10.1093/mnras/staa1347},
archivePrefix = {arXiv},
       eprint = {1910.03593},
 primaryClass = {astro-ph.GA},
       adsurl = {https://ui.adsabs.harvard.edu/abs/2020MNRAS.496.1013M}
}

@ARTICLE{GurungLopez2021,
       author = {{Gurung-L{\'o}pez}, Siddhartha and {Gronke}, Max and {Saito}, Shun and {Bonoli}, Silvia and {Orsi}, {\'A}lvaro A.},
        title = "{ZELDA: fitting Lyman-alpha line profiles using deep learning}",
      journal = {\mnras},
         year = 2022,
        month = mar,
       volume = {510},
       number = {3},
        pages = {4525-4555},
          doi = {10.1093/mnras/stab3554},
archivePrefix = {arXiv},
       eprint = {2109.01680},
}

@ARTICLE{FLAREON2019,
       author = {{Gurung-L{\'o}pez}, Siddhartha and {Orsi}, {\'A}lvaro A. and {Bonoli}, Silvia},
        title = "{FLAREON: a fast computation of Ly {\ensuremath{\alpha}} escape fractions and line profiles}",
      journal = {\mnras},
         year = 2019,
        month = nov,
       volume = {490},
       number = {1},
        pages = {733-740},
          doi = {10.1093/mnras/stz2591},
archivePrefix = {arXiv},
       eprint = {1811.09630},
 primaryClass = {astro-ph.GA},
       adsurl = {https://ui.adsabs.harvard.edu/abs/2019MNRAS.490..733G}
}

@ARTICLE{GurungLopez25,
       author = {{Gurung-L{\'o}pez}, Siddhartha and {Byrohl}, Chris and {Gronke}, Max and {Spinoso}, Daniele and {Torralba}, Alberto and {Fern{\'a}ndez-Soto}, Alberto and {Arnalte-Mur}, Pablo and {Mart{\'\i}nez}, Vicent J.},
        title = "{zELDA II: Reconstruction of galactic Lyman-alpha spectra attenuated by the intergalactic medium using neural networks}",
      journal = {\aap},
         year = 2025,
        month = jun,
       volume = {698},
          eid = {A139},
        pages = {A139},
          doi = {10.1051/0004-6361/202453547},
archivePrefix = {arXiv},
       eprint = {2501.04077},
 primaryClass = {astro-ph.GA},
       adsurl = {https://ui.adsabs.harvard.edu/abs/2025A&A...698A.139G}
}

@ARTICLE{Herrera2025,
       author = {{Herrera}, Danisbel and {Gawiser}, Eric and {Benda}, Barbara and {Firestone}, Nicole and {Ramakrishnan}, Vandana and {Moon}, Byeongha and {Lee}, Kyoung-Soo and {Park}, Changbom and {Valdes}, Francisco and {Yang}, Yujin and {Artale}, M. Celeste and {Ciardullo}, Robin and {Gronwall}, Caryl and {Guaita}, Lucia and {Hwang}, Ho Seong and {Kennedy}, Jacob and {Kumar}, Ankit and {Zabludoff}, Ann},
        title = "{ODIN: Clustering Analysis of 14,000 Ly{\ensuremath{\alpha}}-emitting Galaxies at z = 2.4, 3.1, and 4.5}",
      journal = {\apjl},
         year = 2025,
        month = aug,
       volume = {988},
       number = {2},
          eid = {L57},
        pages = {L57},
          doi = {10.3847/2041-8213/adec82},
archivePrefix = {arXiv},
       eprint = {2503.17824},
}

@ARTICLE{Feltre2016,
       author = {{Feltre}, A. and {Charlot}, S. and {Gutkin}, J.},
        title = "{Nuclear activity versus star formation: emission-line diagnostics at ultraviolet and optical wavelengths}",
      journal = {\mnras},
         year = 2016,
        month = mar,
       volume = {456},
       number = {3},
        pages = {3354-3374},
          doi = {10.1093/mnras/stv2794},
archivePrefix = {arXiv},
       eprint = {1511.08217},
 primaryClass = {astro-ph.GA},
       adsurl = {https://ui.adsabs.harvard.edu/abs/2016MNRAS.456.3354F}
}

@ARTICLE{Gutkin2016,
       author = {{Gutkin}, Julia and {Charlot}, St{\'e}phane and {Bruzual}, Gustavo},
        title = "{Modelling the nebular emission from primeval to present-day star-forming galaxies}",
      journal = {\mnras},
         year = 2016,
        month = oct,
       volume = {462},
       number = {2},
        pages = {1757-1774},
          doi = {10.1093/mnras/stw1716},
archivePrefix = {arXiv},
       eprint = {1607.06086},
 primaryClass = {astro-ph.GA},
       adsurl = {https://ui.adsabs.harvard.edu/abs/2016MNRAS.462.1757G}
}

@ARTICLE{Leitherer2001,
       author = {{Leitherer}, Claus and {Le{\~a}o}, Jo{\~a}o R.~S. and {Heckman}, Timothy M. and {Lennon}, Daniel J. and {Pettini}, Max and {Robert}, Carmelle},
        title = "{Ultraviolet Line Spectra of Metal-poor Star-forming Galaxies}",
      journal = {\apj},
         year = 2001,
        month = apr,
       volume = {550},
       number = {2},
        pages = {724-736},
          doi = {10.1086/319814},
archivePrefix = {arXiv},
       eprint = {astro-ph/0012358},
 primaryClass = {astro-ph},
       adsurl = {https://ui.adsabs.harvard.edu/abs/2001ApJ...550..724L}
}

@ARTICLE{Kewley2013,
       author = {{Kewley}, Lisa J. and {Maier}, Christian and {Yabe}, Kiyoto and {Ohta}, Kouji and {Akiyama}, Masayuki and {Dopita}, Michael A. and {Yuan}, Tiantian},
        title = "{The Cosmic BPT Diagram: Confronting Theory with Observations}",
      journal = {\apjl},
         year = 2013,
        month = sep,
       volume = {774},
       number = {1},
          eid = {L10},
        pages = {L10},
          doi = {10.1088/2041-8205/774/1/L10},
archivePrefix = {arXiv},
       eprint = {1307.0514},
 primaryClass = {astro-ph.CO},
       adsurl = {https://ui.adsabs.harvard.edu/abs/2013ApJ...774L..10K}
}

@ARTICLE{Sanders2020,
       author = {{Sanders}, Ryan L. and {Shapley}, Alice E. and {Reddy}, Naveen A. and {Kriek}, Mariska and {Siana}, Brian and {Coil}, Alison L. and {Mobasher}, Bahram and {Shivaei}, Irene and {Freeman}, William R. and {Azadi}, Mojegan and {Price}, Sedona H. and {Leung}, Gene and {Fetherolf}, Tara and {de Groot}, Laura and {Zick}, Tom and {Fornasini}, Francesca M. and {Barro}, Guillermo},
        title = "{The MOSDEF survey: direct-method metallicities and ISM conditions at z {\ensuremath{\sim}} 1.5-3.5}",
      journal = {\mnras},
         year = 2020,
        month = jan,
       volume = {491},
       number = {1},
        pages = {1427-1455},
          doi = {10.1093/mnras/stz3032},
archivePrefix = {arXiv},
       eprint = {1907.00013},
 primaryClass = {astro-ph.GA},
       adsurl = {https://ui.adsabs.harvard.edu/abs/2020MNRAS.491.1427S}
}

@ARTICLE{Malavasi2021,
       author = {{Malavasi}, Nicola and {Lee}, Kyoung-Soo and {Dey}, Arjun and {Xue}, Rui and {Huang}, Yun and {Shi}, Ke},
        title = "{Ly{\ensuremath{\alpha}} Line Properties at z = 3.78 and Their Environmental Dependence: A Case Study around a Massive Protocluster}",
      journal = {\apj},
         year = 2021,
        month = nov,
       volume = {921},
       number = {2},
          eid = {103},
        pages = {103},
          doi = {10.3847/1538-4357/ac1c6e},
archivePrefix = {arXiv},
       eprint = {2103.12750},
 primaryClass = {astro-ph.GA},
       adsurl = {https://ui.adsabs.harvard.edu/abs/2021ApJ...921..103M}
}

@ARTICLE{Steidel2016,
       author = {{Steidel}, Charles C. and {Strom}, Allison L. and {Pettini}, Max and {Rudie}, Gwen C. and {Reddy}, Naveen A. and {Trainor}, Ryan F.},
        title = "{Reconciling the Stellar and Nebular Spectra of High-redshift Galaxies}",
      journal = {\apj},
         year = 2016,
        month = aug,
       volume = {826},
       number = {2},
          eid = {159},
        pages = {159},
          doi = {10.3847/0004-637X/826/2/159},
archivePrefix = {arXiv},
       eprint = {1605.07186},
 primaryClass = {astro-ph.GA},
       adsurl = {https://ui.adsabs.harvard.edu/abs/2016ApJ...826..159S}
}

@ARTICLE{Darvish15,
       author = {{Darvish}, Behnam and {Mobasher}, Bahram and {Sobral}, David and {Scoville}, Nicholas and {Aragon-Calvo}, Miguel},
        title = "{A Comparative Study of Density Field Estimation for Galaxies: New Insights into the Evolution of Galaxies with Environment in COSMOS out to z{\ensuremath{\sim}}3}",
      journal = {\apj},
         year = 2015,
        month = jun,
       volume = {805},
       number = {2},
          eid = {121},
        pages = {121},
          doi = {10.1088/0004-637X/805/2/121},
archivePrefix = {arXiv},
       eprint = {1503.07879},
 primaryClass = {astro-ph.GA},
       adsurl = {https://ui.adsabs.harvard.edu/abs/2015ApJ...805..121D}
}

@ARTICLE{Kumail24,
       author = {{Zaidi}, Kumail and {Marchesini}, Danilo and {Papovich}, Casey and {Antwi-Danso}, Jacqueline and {Nonino}, Mario and {Annunziatella}, Marianna and {Brammer}, Gabriel and {Esdaile}, James and {Glazebrook}, Karl and {Iyer}, Kartheik and {Labb{\'e}}, Ivo and {Marsan}, Z. Cemile and {Muzzin}, Adam and {Wake}, David A.},
        title = "{The FENIKS Survey: Multiwavelength Photometric Catalog in the UDS Field, and Catalogs of Photometric Redshifts and Stellar Population Properties}",
      journal = {\apj},
         year = 2024,
        month = jul,
       volume = {969},
       number = {2},
          eid = {84},
        pages = {84},
          doi = {10.3847/1538-4357/ad45fa},
archivePrefix = {arXiv},
       eprint = {2401.03107},
 primaryClass = {astro-ph.GA},
       adsurl = {https://ui.adsabs.harvard.edu/abs/2024ApJ...969...84Z}
}

@ARTICLE{Stern2012,
       author = {{Stern}, Daniel and {Assef}, Roberto J. and {Benford}, Dominic J. and {Blain}, Andrew and {Cutri}, Roc and {Dey}, Arjun and {Eisenhardt}, Peter and {Griffith}, Roger L. and {Jarrett}, T.~H. and {Lake}, Sean and {Masci}, Frank and {Petty}, Sara and {Stanford}, S.~A. and {Tsai}, Chao-Wei and {Wright}, E.~L. and {Yan}, Lin and {Harrison}, Fiona and {Madsen}, Kristin},
        title = "{Mid-infrared Selection of Active Galactic Nuclei with the Wide-Field Infrared Survey Explorer. I. Characterizing WISE-selected Active Galactic Nuclei in COSMOS}",
      journal = {\apj},
         year = 2012,
        month = jul,
       volume = {753},
       number = {1},
          eid = {30},
        pages = {30},
          doi = {10.1088/0004-637X/753/1/30},
archivePrefix = {arXiv},
       eprint = {1205.0811},
 primaryClass = {astro-ph.CO},
       adsurl = {https://ui.adsabs.harvard.edu/abs/2012ApJ...753...30S}
}

@ARTICLE{Chen18,
       author = {{Chen}, C. -T.~J. and {Brandt}, W.~N. and {Luo}, B. and {Ranalli}, P. and {Yang}, G. and {Alexander}, D.~M. and {Bauer}, F.~E. and {Kelson}, D.~D. and {Lacy}, M. and {Nyland}, K. and {Tozzi}, P. and {Vito}, F. and {Cirasuolo}, M. and {Gilli}, R. and {Jarvis}, M.~J. and {Lehmer}, B.~D. and {Paolillo}, M. and {Schneider}, D.~P. and {Shemmer}, O. and {Smail}, I. and {Sun}, M. and {Tanaka}, M. and {Vaccari}, M. and {Vignali}, C. and {Xue}, Y.~Q. and {Banerji}, M. and {Chow}, K.~E. and {H{\"a}u{\ss}ler}, B. and {Norris}, R.~P. and {Silverman}, J.~D. and {Trump}, J.~R.},
        title = "{The XMM-SERVS survey: new XMM-Newton point-source catalogue for the XMM-LSS field}",
      journal = {\mnras},
         year = 2018,
        month = aug,
       volume = {478},
       number = {2},
        pages = {2132-2163},
          doi = {10.1093/mnras/sty1036},
archivePrefix = {arXiv},
       eprint = {1804.07763},
 primaryClass = {astro-ph.GA},
       adsurl = {https://ui.adsabs.harvard.edu/abs/2018MNRAS.478.2132C}
}

@ARTICLE{VLACOSMOS,
       author = {{Smol{\v{c}}i{\'c}}, V. and {Novak}, M. and {Bondi}, M. and {Ciliegi}, P. and {Mooley}, K.~P. and {Schinnerer}, E. and {Zamorani}, G. and {Navarrete}, F. and {Bourke}, S. and {Karim}, A. and {Vardoulaki}, E. and {Leslie}, S. and {Delhaize}, J. and {Carilli}, C.~L. and {Myers}, S.~T. and {Baran}, N. and {Delvecchio}, I. and {Miettinen}, O. and {Banfield}, J. and {Balokovi{\'c}}, M. and {Bertoldi}, F. and {Capak}, P. and {Frail}, D.~A. and {Hallinan}, G. and {Hao}, H. and {Herrera Ruiz}, N. and {Horesh}, A. and {Ilbert}, O. and {Intema}, H. and {Jeli{\'c}}, V. and {Kl{\"o}ckner}, H.-R. and {Krpan}, J. and {Kulkarni}, S.~R. and {McCracken}, H. and {Laigle}, C. and {Middleberg}, E. and {Murphy}, E.~J. and {Sargent}, M. and {Scoville}, N.~Z. and {Sheth}, K.},
        title = "{The VLA-COSMOS 3 GHz Large Project: Continuum data and source catalog release}",
      journal = {\aap},
         year = 2017,
        month = jun,
       volume = {602},
          eid = {A1},
        pages = {A1},
          doi = {10.1051/0004-6361/201628704},
archivePrefix = {arXiv},
       eprint = {1703.09713},
 primaryClass = {astro-ph.GA},
       adsurl = {https://ui.adsabs.harvard.edu/abs/2017A&A...602A...1S}
}

@ARTICLE{COSMOS20,
       author = {{Weaver}, J.~R. and {Kauffmann}, O.~B. and {Ilbert}, O. and {McCracken}, H.~J. and {Moneti}, A. and {Toft}, S. and {Brammer}, G. and {Shuntov}, M. and {Davidzon}, I. and {Hsieh}, B.~C. and {Laigle}, C. and {Anastasiou}, A. and {Jespersen}, C.~K. and {Vinther}, J. and {Capak}, P. and {Casey}, C.~M. and {McPartland}, C.~J.~R. and {Milvang-Jensen}, B. and {Mobasher}, B. and {Sanders}, D.~B. and {Zalesky}, L. and {Arnouts}, S. and {Aussel}, H. and {Dunlop}, J.~S. and {Faisst}, A. and {Franx}, M. and {Furtak}, L.~J. and {Fynbo}, J.~P.~U. and {Gould}, K.~M.~L. and {Greve}, T.~R. and {Gwyn}, S. and {Kartaltepe}, J.~S. and {Kashino}, D. and {Koekemoer}, A.~M. and {Kokorev}, V. and {Le F{\`e}vre}, O. and {Lilly}, S. and {Masters}, D. and {Magdis}, G. and {Mehta}, V. and {Peng}, Y. and {Riechers}, D.~A. and {Salvato}, M. and {Sawicki}, M. and {Scarlata}, C. and {Scoville}, N. and {Shirley}, R. and {Silverman}, J.~D. and {Sneppen}, A. and {Smol{\v{c}}i{\'c}}, V. and {Steinhardt}, C. and {Stern}, D. and {Tanaka}, M. and {Taniguchi}, Y. and {Teplitz}, H.~I. and {Vaccari}, M. and {Wang}, W. -H. and {Zamorani}, G.},
        title = "{COSMOS2020: A Panchromatic View of the Universe to z{\ensuremath{\sim}}10 from Two Complementary Catalogs}",
      journal = {\apjs},
         year = 2022,
        month = jan,
       volume = {258},
       number = {1},
          eid = {11},
        pages = {11},
          doi = {10.3847/1538-4365/ac3078},
archivePrefix = {arXiv},
       eprint = {2110.13923},
 primaryClass = {astro-ph.GA},
       adsurl = {https://ui.adsabs.harvard.edu/abs/2022ApJS..258...11W}
}

@ARTICLE{Barbary2016,
       author = {{Barbary}, Kyle},
        title = "{SEP: Source Extractor as a library}",
      journal = {The Journal of Open Source Software},
         year = 2016,
        month = oct,
       volume = {1},
       number = {6},
          eid = {58},
        pages = {58},
          doi = {10.21105/joss.00058},
       adsurl = {https://ui.adsabs.harvard.edu/abs/2016JOSS....1...58B}
}

@ARTICLE{Chiang2017,
       author = {{Chiang}, Yi-Kuan and {Overzier}, Roderik A. and {Gebhardt}, Karl and {Henriques}, Bruno},
        title = "{Galaxy Protoclusters as Drivers of Cosmic Star Formation History in the First 2 Gyr}",
      journal = {\apjl},
         year = 2017,
        month = aug,
       volume = {844},
       number = {2},
          eid = {L23},
        pages = {L23},
          doi = {10.3847/2041-8213/aa7e7b},
archivePrefix = {arXiv},
       eprint = {1705.01634},
 primaryClass = {astro-ph.GA},
       adsurl = {https://ui.adsabs.harvard.edu/abs/2017ApJ...844L..23C}
}

@ARTICLE{Koyama2013,
       author = {{Koyama}, Yusei and {Kodama}, Tadayuki and {Tadaki}, Ken-ichi and {Hayashi}, Masao and {Tanaka}, Masayuki and {Smail}, Ian and {Tanaka}, Ichi and {Kurk}, Jaron},
        title = "{Massive starburst galaxies in a z = 2.16 proto-cluster unveiled by panoramic H{\ensuremath{\alpha}} mapping}",
      journal = {\mnras},
         year = 2013,
        month = jan,
       volume = {428},
       number = {2},
        pages = {1551-1564},
          doi = {10.1093/mnras/sts133},
archivePrefix = {arXiv},
       eprint = {1210.0972},
 primaryClass = {astro-ph.CO},
       adsurl = {https://ui.adsabs.harvard.edu/abs/2013MNRAS.428.1551K}
}

@ARTICLE{Byler2018,
       author = {{Byler}, Nell and {Dalcanton}, Julianne J. and {Conroy}, Charlie and {Johnson}, Benjamin D. and {Levesque}, Emily M. and {Berg}, Danielle A.},
        title = "{Stellar and Nebular Diagnostics in the Ultraviolet for Star-forming Galaxies}",
      journal = {\apj},
         year = 2018,
        month = aug,
       volume = {863},
       number = {1},
          eid = {14},
        pages = {14},
          doi = {10.3847/1538-4357/aacd50},
archivePrefix = {arXiv},
       eprint = {1804.07771},
 primaryClass = {astro-ph.GA},
       adsurl = {https://ui.adsabs.harvard.edu/abs/2018ApJ...863...14B},
}

@ARTICLE{Prinja2013,
       author = {{Prinja}, R.~K. and {Massa}, D.~L.},
        title = "{Ultraviolet diagnostic of porosity-free mass-loss estimates in B stars}",
      journal = {\aap},
         year = 2013,
        month = nov,
       volume = {559},
          eid = {A15},
        pages = {A15},
          doi = {10.1051/0004-6361/201321799},
       adsurl = {https://ui.adsabs.harvard.edu/abs/2013A&A...559A..15P},
}

@ARTICLE{Chiang2013,
       author = {{Chiang}, Yi-Kuan and {Overzier}, Roderik and {Gebhardt}, Karl},
        title = "{Ancient Light from Young Cosmic Cities: Physical and Observational Signatures of Galaxy Proto-clusters}",
      journal = {\apj},
         year = 2013,
        month = dec,
       volume = {779},
       number = {2},
          eid = {127},
        pages = {127},
          doi = {10.1088/0004-637X/779/2/127},
archivePrefix = {arXiv},
       eprint = {1310.2938},
 primaryClass = {astro-ph.CO},
       adsurl = {https://ui.adsabs.harvard.edu/abs/2013ApJ...779..127C}
}

@ARTICLE{Dey_Lee2016,
       author = {{Dey}, Arjun and {Lee}, Kyoung-Soo and {Reddy}, Naveen and {Cooper}, Michael and {Inami}, Hanae and {Hong}, Sungryong and {Gonzalez}, Anthony H. and {Jannuzi}, Buell T.},
        title = "{Spectroscopic Confirmation of a Protocluster at z {\ensuremath{\approx}} 3.786}",
      journal = {\apj},
         year = 2016,
        month = may,
       volume = {823},
       number = {1},
          eid = {11},
        pages = {11},
          doi = {10.3847/0004-637X/823/1/11},
archivePrefix = {arXiv},
       eprint = {1604.08627},
 primaryClass = {astro-ph.GA},
       adsurl = {https://ui.adsabs.harvard.edu/abs/2016ApJ...823...11D}
}

@ARTICLE{FiCUS22,
       author = {{Chisholm}, J. and {Saldana-Lopez}, A. and {Flury}, S. and {Schaerer}, D. and {Jaskot}, A. and {Amor{\'\i}n}, R. and {Atek}, H. and {Finkelstein}, S.~L. and {Fleming}, B. and {Ferguson}, H. and {Fern{\'a}ndez}, V. and {Giavalisco}, M. and {Hayes}, M. and {Heckman}, T. and {Henry}, A. and {Ji}, Z. and {Marques-Chaves}, R. and {Mauerhofer}, V. and {McCandliss}, S. and {Oey}, M.~S. and {{\"O}stlin}, G. and {Rutkowski}, M. and {Scarlata}, C. and {Thuan}, T. and {Trebitsch}, M. and {Wang}, B. and {Worseck}, G. and {Xu}, X.},
        title = "{The far-ultraviolet continuum slope as a Lyman Continuum escape estimator at high redshift}",
      journal = {\mnras},
         year = 2022,
        month = dec,
       volume = {517},
       number = {4},
        pages = {5104-5120},
          doi = {10.1093/mnras/stac2874},
archivePrefix = {arXiv},
       eprint = {2207.05771},
 primaryClass = {astro-ph.GA},
       adsurl = {https://ui.adsabs.harvard.edu/abs/2022MNRAS.517.5104C}
}

@ARTICLE{Verhamme2015,
       author = {{Verhamme}, A. and {Orlitov{\'a}}, I. and {Schaerer}, D. and {Hayes}, M.},
        title = "{Using Lyman-alpha to detect galaxies that leak Lyman continuum}",
      journal = {\aap},
         year = 2015,
        month = jun,
       volume = {578},
          eid = {A7},
        pages = {A7},
          doi = {10.1051/0004-6361/201423978},
archivePrefix = {arXiv},
       eprint = {1404.2958},
 primaryClass = {astro-ph.GA},
       adsurl = {https://ui.adsabs.harvard.edu/abs/2015A&A...578A...7V},
}

@ARTICLE{Verhamme2018,
       author = {{Verhamme}, A. and {Garel}, T. and {Ventou}, E. and {Contini}, T. and
         {Bouch{\'e}}, N. and {Herenz}, E.~C. and {Richard}, J. and {Bacon}, R. and
         {Schmidt}, K.~B. and {Maseda}, M. and {Marino}, R.~A. and {Brinchmann}, J. and
         {Cantalupo}, S. and {Caruana}, J. and {Cl{\'e}ment}, B. and {Diener}, C. and
         {Drake}, A.~B. and {Hashimoto}, T. and {Inami}, H. and {Kerutt}, J. and
         {Kollatschny}, W. and {Leclercq}, F. and {Patr{\'i}cio}, V. and {Schaye}, J. and
         {Wisotzki}, L. and {Zabl}, J.},
        title = "{Recovering the systemic redshift of galaxies from their Lyman-alpha line profile}",
      journal = {\mnras},
         year = 2018,
        month = jul,
       volume = {478},
       number = {1},
        pages = {L60-L64},
          doi = {10.1093/mnrasl/sly058},
archivePrefix = {arXiv},
       eprint = {1804.01883},
 primaryClass = {astro-ph.GA},
       adsurl = {https://ui.adsabs.harvard.edu/abs/2018MNRAS.478L..60V},
}

@ARTICLE{SB99,
       author = {{Leitherer}, Claus and {Ortiz Ot{\'a}lvaro}, Paula A. and {Bresolin}, Fabio and {Kudritzki}, Rolf-Peter and {Lo Faro}, Barbara and {Pauldrach}, Adalbert W.~A. and {Pettini}, Max and {Rix}, Samantha A.},
        title = "{A Library of Theoretical Ultraviolet Spectra of Massive, Hot Stars for Evolutionary Synthesis}",
      journal = {\apjs},
         year = 2010,
        month = aug,
       volume = {189},
       number = {2},
        pages = {309-335},
          doi = {10.1088/0067-0049/189/2/309},
archivePrefix = {arXiv},
       eprint = {1006.5624},
 primaryClass = {astro-ph.SR},
       adsurl = {https://ui.adsabs.harvard.edu/abs/2010ApJS..189..309L}
}

@ARTICLE{BPASS,
       author = {{Eldridge}, J.~J. and {Stanway}, E.~R. and {Xiao}, L. and {McClelland}, L.~A.~S. and {Taylor}, G. and {Ng}, M. and {Greis}, S.~M.~L. and {Bray}, J.~C.},
        title = "{Binary Population and Spectral Synthesis Version 2.1: Construction, Observational Verification, and New Results}",
      journal = {\pasa},
         year = 2017,
        month = nov,
       volume = {34},
          eid = {e058},
        pages = {e058},
          doi = {10.1017/pasa.2017.51},
archivePrefix = {arXiv},
       eprint = {1710.02154},
 primaryClass = {astro-ph.SR},
       adsurl = {https://ui.adsabs.harvard.edu/abs/2017PASA...34...58E}
}

@ARTICLE{R16,
       author = {{Reddy}, Naveen A. and {Steidel}, Charles C. and {Pettini}, Max and {Bogosavljevi{\'c}}, Milan},
        title = "{Spectroscopic Measurements of the Far-ultraviolet Dust Attenuation Curve at z {\ensuremath{\sim}} 3}",
      journal = {\apj},
         year = 2016,
        month = sep,
       volume = {828},
       number = {2},
          eid = {107},
        pages = {107},
          doi = {10.3847/0004-637X/828/2/107},
archivePrefix = {arXiv},
       eprint = {1606.00434},
}

@ARTICLE{Senchyna2017,
       author = {{Senchyna}, Peter and {Stark}, Daniel P. and {Vidal-Garc{\'\i}a}, Alba and {Chevallard}, Jacopo and {Charlot}, St{\'e}phane and {Mainali}, Ramesh and {Jones}, Tucker and {Wofford}, Aida and {Feltre}, Anna and {Gutkin}, Julia},
        title = "{Ultraviolet spectra of extreme nearby star-forming regions - approaching a local reference sample for JWST}",
      journal = {\mnras},
         year = 2017,
        month = dec,
       volume = {472},
       number = {3},
        pages = {2608-2632},
          doi = {10.1093/mnras/stx2059},
archivePrefix = {arXiv},
       eprint = {1706.00881},
 primaryClass = {astro-ph.GA},
       adsurl = {https://ui.adsabs.harvard.edu/abs/2017MNRAS.472.2608S}
}

@ARTICLE{Senchyna2019,
       author = {{Senchyna}, Peter and {Stark}, Daniel P. and {Chevallard}, Jacopo and {Charlot}, St{\'e}phane and {Jones}, Tucker and {Vidal-Garc{\'\i}a}, Alba},
        title = "{Extremely metal-poor galaxies with HST/COS: laboratories for models of low-metallicity massive stars and high-redshift galaxies}",
      journal = {\mnras},
         year = 2019,
        month = sep,
       volume = {488},
       number = {3},
        pages = {3492-3506},
          doi = {10.1093/mnras/stz1907},
archivePrefix = {arXiv},
       eprint = {1904.01615},
 primaryClass = {astro-ph.GA},
       adsurl = {https://ui.adsabs.harvard.edu/abs/2019MNRAS.488.3492S}
}

@ARTICLE{Nakajima2018,
       author = {{Nakajima}, K. and {Schaerer}, D. and {Le F{\`e}vre}, O. and {Amor{\'\i}n}, R. and {Talia}, M. and {Lemaux}, B.~C. and {Tasca}, L.~A.~M. and {Vanzella}, E. and {Zamorani}, G. and {Bardelli}, S. and {Grazian}, A. and {Guaita}, L. and {Hathi}, N.~P. and {Pentericci}, L. and {Zucca}, E.},
        title = "{The VIMOS Ultra Deep Survey: Nature, ISM properties, and ionizing spectra of CIII]{\ensuremath{\lambda}}1909 emitters at z = 2-4}",
      journal = {\aap},
         year = 2018,
        month = may,
       volume = {612},
          eid = {A94},
        pages = {A94},
          doi = {10.1051/0004-6361/201731935},
archivePrefix = {arXiv},
       eprint = {1709.03990},
 primaryClass = {astro-ph.GA},
       adsurl = {https://ui.adsabs.harvard.edu/abs/2018A&A...612A..94N}
}

@ARTICLE{Saldana-Lopez2023,
       author = {{Saldana-Lopez}, A. and {Schaerer}, D. and {Chisholm}, J. and {Calabr{\`o}}, A. and {Pentericci}, L. and {Cullen}, F. and {Saxena}, A. and {Amor{\'\i}n}, R. and {Carnall}, A.~C. and {Fontanot}, F. and {Fynbo}, J.~P.~U. and {Guaita}, L. and {Hathi}, N.~P. and {Hibon}, P. and {Ji}, Z. and {McLeod}, D.~J. and {Pompei}, E. and {Zamorani}, G.},
        title = "{The VANDELS survey: the ionizing properties of star-forming galaxies at 3 {\ensuremath{\leq}} z {\ensuremath{\leq}} 5 using deep rest-frame ultraviolet spectroscopy}",
      journal = {\mnras},
         year = 2023,
        month = jul,
       volume = {522},
       number = {4},
        pages = {6295-6325},
          doi = {10.1093/mnras/stad1283},
archivePrefix = {arXiv},
       eprint = {2211.01351},
 primaryClass = {astro-ph.GA},
       adsurl = {https://ui.adsabs.harvard.edu/abs/2023MNRAS.522.6295S}
}

@ARTICLE{SMC,
       author = {{Prevot}, M.~L. and {Lequeux}, J. and {Maurice}, E. and {Prevot}, L. and {Rocca-Volmerange}, B.},
        title = "{The typical interstellar extinction in the Small Magellanic Cloud.}",
      journal = {\aap},
         year = 1984,
        month = mar,
       volume = {132},
        pages = {389-392},
       adsurl = {https://ui.adsabs.harvard.edu/abs/1984A&A...132..389P}
}

@ARTICLE{Kroupa,
       author = {{Kroupa}, Pavel},
        title = "{On the variation of the initial mass function}",
      journal = {\mnras},
         year = 2001,
        month = apr,
       volume = {322},
       number = {2},
        pages = {231-246},
          doi = {10.1046/j.1365-8711.2001.04022.x},
archivePrefix = {arXiv},
       eprint = {astro-ph/0009005},
 primaryClass = {astro-ph},
       adsurl = {https://ui.adsabs.harvard.edu/abs/2001MNRAS.322..231K}
}

@ARTICLE{Muldrew2018,
       author = {{Muldrew}, Stuart I. and {Hatch}, Nina A. and {Cooke}, Elizabeth A.},
        title = "{Galaxy evolution in protoclusters}",
      journal = {\mnras},
         year = 2018,
       volume = {473},
       number = {2},
        pages = {2335-2347},
          doi = {10.1093/mnras/stx2454}
}

@ARTICLE{Huang2021,
       author = {{Huang}, Yun and {Lee}, Kyoung-Soo and {Shi}, Ke and
         {Malavasi}, Nicola and {Xue}, Rui and {Dey}, Arjun},
        title = "{The Role of Dust, UV Luminosity, and Large-scale Environment on the Escape of Ly{\ensuremath{\alpha}} Photons: A Case Study of a Protocluster Field at z = 3.1}",
      journal = {\apj},
         year = 2021,
       volume = {921},
       number = {1},
          eid = {4},
        pages = {4},
          doi = {10.3847/1538-4357/ac1acc}
}

@ARTICLE{Guaita2011,
   author = {{Guaita}, L. and {Acquaviva}, V. and {Padilla}, N. and {Gawiser}, E. and {Bond}, N.~A. and others},
    title = "{Ly{\ensuremath{\alpha}}-emitting Galaxies at z = 2.1: Stellar Masses, Dust, and Star Formation Histories from Spectral Energy Distribution Fitting}",
  journal = {\apj},
     year = 2011,
   volume = {733},
      eid = {114},
    pages = {114},
      doi = {10.1088/0004-637X/733/2/114}
}

@ARTICLE{Matsuda2012,
       author = {{Matsuda}, Y. and {Yamada}, T. and {Hayashino}, T. and {Yamauchi}, R. and
         {Nakamura}, Y. and {Morimoto}, N. and {Ouchi}, M. and {Ono}, Y. and
         {Umemura}, M. and {Mori}, M.},
        title = "{Diffuse Ly{\ensuremath{\alpha}} haloes around Ly{\ensuremath{\alpha}} emitters at z = 3: do dark matter distributions determine the Ly{\ensuremath{\alpha}} spatial extents?}",
      journal = {\mnras},
         year = 2012,
       volume = {425},
       number = {2},
        pages = {878-883},
          doi = {10.1111/j.1365-2966.2012.21143.x}
}

@ARTICLE{Kikuta2023,
       author = {{Kikuta}, Satoshi and {Matsuda}, Yuichi and {Inoue}, Shigeki and
         {Steidel}, Charles C. and {Cen}, Renyue and {Zheng}, Zheng and
         {Yajima}, Hidenobu and {Momose}, Rieko and {Imanishi}, Masatoshi and
         {Komiyama}, Yutaka},
        title = "{UV and Ly{\ensuremath{\alpha}} Halos of Ly{\ensuremath{\alpha}} Emitters across Environments at z = 2.84}",
      journal = {\apj},
         year = 2023,
       volume = {947},
       number = {2},
          eid = {75},
        pages = {75},
          doi = {10.3847/1538-4357/acbf30}
}

@ARTICLE{Chartab2021,
       author = {{Chartab}, Nima and {Mobasher}, Bahram and {Shapley}, Alice E. and
         {Shivaei}, Irene and {Sanders}, Ryan L. and {Coil}, Alison L. and
         {Kriek}, Mariska and {Reddy}, Naveen A. and others},
        title = "{The MOSDEF Survey: Environmental Dependence of the Gas-phase Metallicity of Galaxies at 1.4 {\ensuremath{\leq}} z {\ensuremath{\leq}} 2.6}",
      journal = {\apj},
         year = 2021,
        month = feb,
       volume = {908},
       number = {2},
          eid = {120},
        pages = {120},
          doi = {10.3847/1538-4357/abd71f}
}

@ARTICLE{PerezMartinez2024,
       author = {{P{\'e}rez-Mart{\'\i}nez}, J.~M. and {Kodama}, T. and {Koyama}, Y. and
         {Shimakawa}, R. and {Suzuki}, T.~L. and {Daikuhara}, K. and
         {Adachi}, K. and {Onodera}, M. and {Tanaka}, I.},
        title = "{Enhanced star formation and metallicity deficit in the USS 1558{\textendash}003 forming protocluster at z = 2.53}",
      journal = {\mnras},
         year = 2024,
        month = feb,
       volume = {527},
       number = {4},
        pages = {10221-10238},
          doi = {10.1093/mnras/stad3805}
}

@ARTICLE{AnnaSofia2025,
       author = {{Uzsoy}, Ana Sof{\'\i}a M. and {Dey}, Arjun and {Raichoor}, Anand and
         {Finkbeiner}, Douglas P. and {Ramakrishnan}, Vandana and {Lee}, Kyoung-Soo and
         {Gawiser}, Eric and others},
        title = "{Effect of Local Environment on Ly{\ensuremath{\alpha}} Line Profile in DESI/ODIN LAEs}",
      journal = {\apj},
         year = 2026,
        month = oct,
       volume = {1010},
       number = {1},
          eid = {76},
        pages = {76},
          doi = {10.3847/1538-4357/aea6d8},
archivePrefix = {arXiv},
       eprint = {2511.17498},
 primaryClass = {astro-ph.GA}
}

@ARTICLE{Duval2014,
       author = {{Duval}, F. and {Schaerer}, D. and {{\"O}stlin}, G. and {Laursen}, P.},
        title = "{Lyman {\ensuremath{\alpha}} line and continuum radiative transfer in a clumpy interstellar medium}",
      journal = {\aap},
         year = 2014,
        month = feb,
       volume = {562},
          eid = {A52},
        pages = {A52},
          doi = {10.1051/0004-6361/201220455},
archivePrefix = {arXiv},
       eprint = {1302.7042},
 primaryClass = {astro-ph.GA},
       adsurl = {https://ui.adsabs.harvard.edu/abs/2014A&A...562A..52D}
}

@ARTICLE{Wright10,
       author = {{Wright}, Edward L. and {Eisenhardt}, Peter R.~M. and {Mainzer}, Amy K. and {Ressler}, Michael E. and {Cutri}, Roc M. and {Jarrett}, Thomas and {Kirkpatrick}, J. Davy and {Padgett}, Deborah and {McMillan}, Robert S. and {Skrutskie}, Michael and {Stanford}, S.~A. and {Cohen}, Martin and {Walker}, Russell G. and {Mather}, John C. and {Leisawitz}, David and {Gautier}, III, Thomas N. and {McLean}, Ian and {Benford}, Dominic and {Lonsdale}, Carol J. and {Blain}, Andrew and {Mendez}, Bryan and {Irace}, William R. and {Duval}, Valerie and {Liu}, Fengchuan and {Royer}, Don and {Heinrichsen}, Ingolf and {Howard}, Joan and {Shannon}, Mark and {Kendall}, Martha and {Walsh}, Amy L. and {Larsen}, Mark and {Cardon}, Joel G. and {Schick}, Scott and {Schwalm}, Mark and {Abid}, Mohamed and {Fabinsky}, Beth and {Naes}, Larry and {Tsai}, Chao-Wei},
        title = "{The Wide-field Infrared Survey Explorer (WISE): Mission Description and Initial On-orbit Performance}",
      journal = {\aj},
         year = 2010,
        month = dec,
       volume = {140},
       number = {6},
        pages = {1868-1881},
          doi = {10.1088/0004-6256/140/6/1868},
archivePrefix = {arXiv},
       eprint = {1008.0031},
 primaryClass = {astro-ph.IM},
       adsurl = {https://ui.adsabs.harvard.edu/abs/2010AJ....140.1868W}
}

@ARTICLE{Muldrew15,
       author = {{Muldrew}, Stuart I. and {Hatch}, Nina A. and {Cooke}, Elizabeth A.},
        title = "{What are protoclusters? - Defining high-redshift galaxy clusters and protoclusters}",
      journal = {\mnras},
         year = 2015,
        month = sep,
       volume = {452},
       number = {3},
        pages = {2528-2539},
          doi = {10.1093/mnras/stv1449},
archivePrefix = {arXiv},
       eprint = {1506.08835},
 primaryClass = {astro-ph.CO},
       adsurl = {https://ui.adsabs.harvard.edu/abs/2015MNRAS.452.2528M}
}

@ARTICLE{Cucciati18,
       author = {{Cucciati}, O. and {Lemaux}, B.~C. and {Zamorani}, G. and {Le F{\`e}vre}, O. and {Tasca}, L.~A.~M. and {Hathi}, N.~P. and {Lee}, K. -G. and {Bardelli}, S. and {Cassata}, P. and {Garilli}, B. and {Le Brun}, V. and {Maccagni}, D. and {Pentericci}, L. and {Thomas}, R. and {Vanzella}, E. and {Zucca}, E. and {Lubin}, L.~M. and {Amorin}, R. and {Cassar{\`a}}, L.~P. and {Cimatti}, A. and {Talia}, M. and {Vergani}, D. and {Koekemoer}, A. and {Pforr}, J. and {Salvato}, M.},
        title = "{The progeny of a cosmic titan: a massive multi-component proto-supercluster in formation at z = 2.45 in VUDS}",
      journal = {\aap},
         year = 2018,
        month = nov,
       volume = {619},
          eid = {A49},
        pages = {A49},
          doi = {10.1051/0004-6361/201833655},
archivePrefix = {arXiv},
       eprint = {1806.06073},
 primaryClass = {astro-ph.CO},
       adsurl = {https://ui.adsabs.harvard.edu/abs/2018A&A...619A..49C}
}

@ARTICLE{Shi19,
       author = {{Shi}, Ke and {Huang}, Yun and {Lee}, Kyoung-Soo and {Toshikawa}, Jun and {Bowen}, Kathryn N. and {Malavasi}, Nicola and {Lemaux}, B.~C. and {Cucciati}, Olga and {Le Fevre}, Olivier and {Dey}, Arjun},
        title = "{How Do Galaxies Trace a Large-scale Structure? A Case Study around a Massive Protocluster at Z = 3.13}",
      journal = {\apj},
         year = 2019,
        month = jul,
       volume = {879},
       number = {1},
          eid = {9},
        pages = {9},
          doi = {10.3847/1538-4357/ab2118},
archivePrefix = {arXiv},
       eprint = {1905.06337},
 primaryClass = {astro-ph.GA},
       adsurl = {https://ui.adsabs.harvard.edu/abs/2019ApJ...879....9S}
}

@ARTICLE{Davis23,
       author = {{Davis}, Dustin and {Gebhardt}, Karl and {Cooper}, Erin Mentuch and {Bowman}, William P. and {Garcia Castanheira}, Barbara and {Chisholm}, John and {Ciardullo}, Robin and {Fabricius}, Maximilian and {Farrow}, Daniel J. and {Finkelstein}, Steven L. and {Gronwall}, Caryl and {Gawiser}, Eric and {Hill}, Gary J. and {Hopp}, Ulrich and {House}, Lindsay R. and {Jeong}, Donghui and {Kollatschny}, Wolfram and {Komatsu}, Eiichiro and {Liu}, Chenxu and {Niemeyer}, Maja Lujan and {Saldana-Lopez}, Alberto and {Saito}, Shun and {Schneider}, Donald P. and {Snigula}, Jan and {Tuttle}, Sarah and {Weiss}, Laurel H. and {Wisotzki}, Lutz and {Zeimann}, Gregory},
        title = "{HETDEX Public Source Catalog 1-Stacking 50,000 Lyman Alpha Emitters}",
      journal = {\apj},
         year = 2023,
        month = sep,
       volume = {954},
       number = {2},
          eid = {209},
        pages = {209},
          doi = {10.3847/1538-4357/ace4c2},
archivePrefix = {arXiv},
       eprint = {2307.03096},
 primaryClass = {astro-ph.GA},
       adsurl = {https://ui.adsabs.harvard.edu/abs/2023ApJ...954..209D}
}

@ARTICLE{Aihara14,
       author = {{Aihara}, Hiroaki and {AlSayyad}, Yusra and {Ando}, Makoto and {Armstrong}, Robert and {Bosch}, James and {Egami}, Eiichi and {Furusawa}, Hisanori and {Furusawa}, Junko and {Goulding}, Andy and {Harikane}, Yuichi and {Hikage}, Chiaki and {Ho}, Paul T.~P. and {Hsieh}, Bau-Ching and {Huang}, Song and {Ikeda}, Hiroyuki and {Imanishi}, Masatoshi and {Ito}, Kei and {Iwata}, Ikuru and {Jaelani}, Anton T. and {Kakuma}, Ryota and {Kawana}, Kojiro and {Kikuta}, Satoshi and {Kobayashi}, Umi and {Koike}, Michitaro and {Komiyama}, Yutaka and {Li}, Xiangchong and {Liang}, Yongming and {Lin}, Yen-Ting and {Luo}, Wentao and {Lupton}, Robert and {Lust}, Nate B. and {MacArthur}, Lauren A. and {Matsuoka}, Yoshiki and {Mineo}, Sogo and {Miyatake}, Hironao and {Miyazaki}, Satoshi and {More}, Surhud and {Murata}, Ryoma and {Namiki}, Shigeru V. and {Nishizawa}, Atsushi J. and {Oguri}, Masamune and {Okabe}, Nobuhiro and {Okamoto}, Sakurako and {Okura}, Yuki and {Ono}, Yoshiaki and {Onodera}, Masato and {Onoue}, Masafusa and {Osato}, Ken and {Ouchi}, Masami and {Shibuya}, Takatoshi and {Strauss}, Michael A. and {Sugiyama}, Naoshi and {Suto}, Yasushi and {Takada}, Masahiro and {Takagi}, Yuhei and {Takata}, Tadafumi and {Takita}, Satoshi and {Tanaka}, Masayuki and {Terai}, Tsuyoshi and {Toba}, Yoshiki and {Uchiyama}, Hisakazu and {Utsumi}, Yousuke and {Wang}, Shiang-Yu and {Wang}, Wenting and {Yamada}, Yoshihiko},
        title = "{Second data release of the Hyper Suprime-Cam Subaru Strategic Program}",
      journal = {\pasj},
         year = 2019,
        month = dec,
       volume = {71},
       number = {6},
          eid = {114},
        pages = {114},
          doi = {10.1093/pasj/psz103},
archivePrefix = {arXiv},
       eprint = {1905.12221},
 primaryClass = {astro-ph.IM},
       adsurl = {https://ui.adsabs.harvard.edu/abs/2019PASJ...71..114A}
}

@ARTICLE{Lang16,
       author = {{Lang}, Dustin and {Hogg}, David W. and {Schlegel}, David J.},
        title = "{WISE Photometry for 400 Million SDSS Sources}",
      journal = {\aj},
         year = 2016,
        month = feb,
       volume = {151},
       number = {2},
          eid = {36},
        pages = {36},
          doi = {10.3847/0004-6256/151/2/36},
archivePrefix = {arXiv},
       eprint = {1410.7397},
 primaryClass = {astro-ph.IM},
       adsurl = {https://ui.adsabs.harvard.edu/abs/2016AJ....151...36L}
}

@ARTICLE{Dey19,
       author = {{Dey}, Arjun and {Schlegel}, David J. and {Lang}, Dustin and {Blum}, Robert and {Burleigh}, Kaylan and {Fan}, Xiaohui and {Findlay}, Joseph R. and {Finkbeiner}, Doug and {Herrera}, David and {Juneau}, St{\'e}phanie and {Landriau}, Martin and {Levi}, Michael and {McGreer}, Ian and {Meisner}, Aaron and {Myers}, Adam D. and {Moustakas}, John and {Nugent}, Peter and {Patej}, Anna and {Schlafly}, Edward F. and {Walker}, Alistair R. and {Valdes}, Francisco and {Weaver}, Benjamin A. and {Y{\`e}che}, Christophe and {Zou}, Hu and {Zhou}, Xu and {Abareshi}, Behzad and {Abbott}, T.~M.~C. and {Abolfathi}, Bela and {Aguilera}, C. and {Alam}, Shadab and {Allen}, Lori and {Alvarez}, A. and {Annis}, James and {Ansarinejad}, Behzad and {Aubert}, Marie and {Beechert}, Jacqueline and {Bell}, Eric F. and {BenZvi}, Segev Y. and {Beutler}, Florian and {Bielby}, Richard M. and {Bolton}, Adam S. and {Brice{\~n}o}, C{\'e}sar and {Buckley-Geer}, Elizabeth J. and {Butler}, Karen and {Calamida}, Annalisa and {Carlberg}, Raymond G. and {Carter}, Paul and {Casas}, Ricard and {Castander}, Francisco J. and {Choi}, Yumi and {Comparat}, Johan and {Cukanovaite}, Elena and {Delubac}, Timoth{\'e}e and {DeVries}, Kaitlin and {Dey}, Sharmila and {Dhungana}, Govinda and {Dickinson}, Mark and {Ding}, Zhejie and {Donaldson}, John B. and {Duan}, Yutong and {Duckworth}, Christopher J. and {Eftekharzadeh}, Sarah and {Eisenstein}, Daniel J. and {Etourneau}, Thomas and {Fagrelius}, Parker A. and {Farihi}, Jay and {Fitzpatrick}, Mike and {Font-Ribera}, Andreu and {Fulmer}, Leah and {G{\"a}nsicke}, Boris T. and {Gaztanaga}, Enrique and {George}, Koshy and {Gerdes}, David W. and {Gontcho}, Satya Gontcho A. and {Gorgoni}, Claudio and {Green}, Gregory and {Guy}, Julien and {Harmer}, Diane and {Hernandez}, M. and {Honscheid}, Klaus and {Huang}, Lijuan Wendy and {James}, David J. and {Jannuzi}, Buell T. and {Jiang}, Linhua and {Joyce}, Richard and {Karcher}, Armin and {Karkar}, Sonia and {Kehoe}, Robert and {Kneib}, Jean-Paul and {Kueter-Young}, Andrea and {Lan}, Ting-Wen and {Lauer}, Tod R. and {Le Guillou}, Laurent and {Le Van Suu}, Auguste and {Lee}, Jae Hyeon and {Lesser}, Michael and {Perreault Levasseur}, Laurence and {Li}, Ting S. and {Mann}, Justin L. and {Marshall}, Robert and {Mart{\'\i}nez-V{\'a}zquez}, C.~E. and {Martini}, Paul and {du Mas des Bourboux}, H{\'e}lion and {McManus}, Sean and {Meier}, Tobias Gabriel and {M{\'e}nard}, Brice and {Metcalfe}, Nigel and {Mu{\~n}oz-Guti{\'e}rrez}, Andrea and {Najita}, Joan and {Napier}, Kevin and {Narayan}, Gautham and {Newman}, Jeffrey A. and {Nie}, Jundan and {Nord}, Brian and {Norman}, Dara J. and {Olsen}, Knut A.~G. and {Paat}, Anthony and {Palanque-Delabrouille}, Nathalie and {Peng}, Xiyan and {Poppett}, Claire L. and {Poremba}, Megan R. and {Prakash}, Abhishek and {Rabinowitz}, David and {Raichoor}, Anand and {Rezaie}, Mehdi and {Robertson}, A.~N. and {Roe}, Natalie A. and {Ross}, Ashley J. and {Ross}, Nicholas P. and {Rudnick}, Gregory and {Safonova}, Sasha and {Saha}, Abhijit and {S{\'a}nchez}, F. Javier and {Savary}, Elodie and {Schweiker}, Heidi and {Scott}, Adam and {Seo}, Hee-Jong and {Shan}, Huanyuan and {Silva}, David R. and {Slepian}, Zachary and {Soto}, Christian and {Sprayberry}, David and {Staten}, Ryan and {Stillman}, Coley M. and {Stupak}, Robert J. and {Summers}, David L. and {Sien Tie}, Suk and {Tirado}, H. and {Vargas-Maga{\~n}a}, Mariana and {Vivas}, A. Katherina and {Wechsler}, Risa H. and {Williams}, Doug and {Yang}, Jinyi and {Yang}, Qian and {Yapici}, Tolga and {Zaritsky}, Dennis and {Zenteno}, A. and {Zhang}, Kai and {Zhang}, Tianmeng and {Zhou}, Rongpu and {Zhou}, Zhimin},
        title = "{Overview of the DESI Legacy Imaging Surveys}",
      journal = {\aj},
         year = 2019,
        month = may,
       volume = {157},
       number = {5},
          eid = {168},
        pages = {168},
          doi = {10.3847/1538-3881/ab089d},
archivePrefix = {arXiv},
       eprint = {1804.08657},
 primaryClass = {astro-ph.IM},
       adsurl = {https://ui.adsabs.harvard.edu/abs/2019AJ....157..168D}
}

@ARTICLE{RuhlmannKleider2024,
       author = {{Ruhlmann-Kleider}, Vanina and {Y{\`e}che}, Christophe and {Magneville}, Christophe and {Coquinot}, Henri and {Armengaud}, Eric and {Palanque-Delabrouille}, Nathalie and {Raichoor}, Anand and {Aguilar}, Jessica Nicole and {Ahlen}, Steven and {Arnouts}, St{\'e}phane and others},
        title = "{High redshift LBGs from deep broadband imaging for future spectroscopic surveys}",
      journal = {\jcap},
         year = 2024,
       volume = {2024},
       number = {8},
          eid = {059},
        pages = {059},
          doi = {10.1088/1475-7516/2024/08/059},
archivePrefix = {arXiv},
       eprint = {2404.03569},
 primaryClass = {astro-ph.CO},
       adsurl = {https://ui.adsabs.harvard.edu/abs/2024JCAP...08..059R}
}

@ARTICLE{Ciardullo2012,
       author = {{Ciardullo}, Robin and {Gronwall}, Caryl and {Wolf}, Christopher and {McCathran}, Emily and {Bond}, Nicholas A. and others},
        title = "{The Evolution of Ly{\ensuremath{\alpha}}-emitting Galaxies between z = 2.1 and z = 3.1}",
      journal = {\apj},
         year = 2012,
       volume = {744},
       number = {2},
          eid = {110},
        pages = {110},
          doi = {10.1088/0004-637X/744/2/110},
archivePrefix = {arXiv},
       eprint = {1109.4685},
 primaryClass = {astro-ph.CO},
       adsurl = {https://ui.adsabs.harvard.edu/abs/2012ApJ...744..110C}
}

@ARTICLE{Steidel2003,
       author = {{Steidel}, Charles C. and {Adelberger}, Kurt L. and {Shapley}, Alice E. and {Pettini}, Max and {Dickinson}, Mark and {Giavalisco}, Mauro},
        title = "{Lyman Break Galaxies at Redshift z {\ensuremath{\sim}} 3: Survey Description and Full Data Set}",
      journal = {\apj},
         year = 2003,
       volume = {592},
       number = {2},
        pages = {728},
          doi = {10.1086/375772},
archivePrefix = {arXiv},
       eprint = {astro-ph/0305378},
       adsurl = {https://ui.adsabs.harvard.edu/abs/2003ApJ...592..728S}
}

@ARTICLE{Steidel1998,
       author = {{Steidel}, Charles C. and {Adelberger}, Kurt L. and {Dickinson}, Mark and {Giavalisco}, Mauro and {Pettini}, Max and {Kellogg}, Melinda},
        title = "{A Large Structure of Galaxies at Redshift z {\ensuremath{\sim}} 3 and Its Cosmological Implications}",
      journal = {\apj},
         year = 1998,
       volume = {492},
       number = {2},
        pages = {428},
          doi = {10.1086/305073},
archivePrefix = {arXiv},
       eprint = {astro-ph/9708125},
       adsurl = {https://ui.adsabs.harvard.edu/abs/1998ApJ...492..428S}
}

@ARTICLE{White2024,
       author = {{White}, Martin and {Raichoor}, A. and {Dey}, Arjun and {Garrison}, Lehman H. and {Gawiser}, Eric and {Lang}, D. and {Lee}, Kyoung-Soo and {Myers}, A.~D. and {Schlegel}, D. and {Valdes}, F. and others},
        title = "{The clustering of Lyman Alpha Emitting galaxies at z = 2--3}",
      journal = {\jcap},
         year = 2024,
       volume = {2024},
       number = {8},
          eid = {020},
        pages = {020},
          doi = {10.1088/1475-7516/2024/08/020},
archivePrefix = {arXiv},
       eprint = {2406.01803},
 primaryClass = {astro-ph.CO},
       adsurl = {https://ui.adsabs.harvard.edu/abs/2024JCAP...08..020W}
}

@ARTICLE{Luridiana2015,
       author = {{Luridiana}, V. and {Morisset}, C. and {Shaw}, R.~A.},
        title = "{PyNeb: a new tool for analyzing emission lines. I. Code description and validation of results}",
      journal = {\aap},
         year = 2015,
       volume = {573},
          eid = {A42},
        pages = {A42},
          doi = {10.1051/0004-6361/201323152},
archivePrefix = {arXiv},
       eprint = {1410.6662},
 primaryClass = {astro-ph.IM},
       adsurl = {https://ui.adsabs.harvard.edu/abs/2015A&A...573A..42L}
}

@ARTICLE{Sanders2016,
       author = {{Sanders}, Ryan L. and {Shapley}, Alice E. and {Kriek}, Mariska and {Reddy}, Naveen A. and {Freeman}, William R. and others},
        title = "{The MOSDEF Survey: Electron Density and Ionization Parameter at z {\ensuremath{\sim}} 2.3}",
      journal = {\apj},
         year = 2016,
       volume = {816},
       number = {1},
          eid = {23},
        pages = {23},
          doi = {10.3847/0004-637X/816/1/23},
archivePrefix = {arXiv},
       eprint = {1509.03636},
 primaryClass = {astro-ph.GA},
       adsurl = {https://ui.adsabs.harvard.edu/abs/2016ApJ...816...23S}
}

@ARTICLE{Im2026,
       author = {{Im}, Sang Hyeok and {Hwang}, Ho Seong and {Lee}, Jeong Hwan and {Ciardullo}, Robin and {Gawiser}, Eric and {Gronwall}, Caryl and {Guaita}, Lucia and {Jeong}, Woong-Seob and {Kumar}, Ankit and {Lee}, Kyoung-Soo and others},
        title = "{ODIN: Rest-frame Optical Morphologies and Star Formation Activity of Ly{\ensuremath{\alpha}} Emitters at z = 2.4, 3.1, and 4.5}",
      journal = {\apj},
         year = 2026,
       volume = {1009},
       number = {1},
          eid = {7},
        pages = {7},
          doi = {10.3847/1538-4357/ae990e},
archivePrefix = {arXiv},
       eprint = {2605.29344},
 primaryClass = {astro-ph.GA},
       adsurl = {https://ui.adsabs.harvard.edu/abs/2026ApJ..1009....7I}
}

@ARTICLE{Calzetti1994,
       author = {{Calzetti}, Daniela and {Kinney}, Anne L. and {Storchi-Bergmann}, Thaisa},
        title = "{Dust Extinction of the Stellar Continua in Starburst Galaxies: The Ultraviolet and Optical Extinction Law}",
      journal = {\apj},
         year = 1994,
       volume = {429},
        pages = {582},
          doi = {10.1086/174346},
       adsurl = {https://ui.adsabs.harvard.edu/abs/1994ApJ...429..582C}
}

@ARTICLE{DESI2024IV,
       author = {{DESI Collaboration} and {Adame}, A.~G. and {Aguilar}, J. and {Ahlen}, S. and {Alam}, S. and others},
        title = "{DESI 2024 IV: Baryon Acoustic Oscillations from the Lyman alpha forest}",
      journal = {\jcap},
         year = 2025,
       volume = {2025},
       number = {1},
          eid = {124},
        pages = {124},
          doi = {10.1088/1475-7516/2025/01/124},
archivePrefix = {arXiv},
       eprint = {2404.03001},
 primaryClass = {astro-ph.CO},
       adsurl = {https://ui.adsabs.harvard.edu/abs/2025JCAP...01..124A}
}

@ARTICLE{DESI2025I,
       author = {{DESI Collaboration} and {Abdul Karim}, M. and {Aguilar}, J. and {Ahlen}, S. and {Alam}, S. and others},
        title = "{DESI DR2 results. I. Baryon acoustic oscillations from the Lyman alpha forest}",
      journal = {\prd},
         year = 2025,
       volume = {112},
       number = {8},
          eid = {083514},
        pages = {083514},
          doi = {10.1103/2wwn-xjm5},
archivePrefix = {arXiv},
       eprint = {2503.14739},
 primaryClass = {astro-ph.CO},
       adsurl = {https://ui.adsabs.harvard.edu/abs/2025PhRvD.112h3514A}
}

@ARTICLE{Evans2024,
       author = {{Evans}, Ian N. and {Evans}, Janet D. and {Mart{\'\i}nez-Galarza}, J. Rafael and others},
        title = "{The Chandra Source Catalog Release 2 Series}",
      journal = {\apjs},
         year = 2024,
       volume = {274},
       number = {2},
          eid = {22},
        pages = {22},
          doi = {10.3847/1538-4365/ad6319},
archivePrefix = {arXiv},
       eprint = {2407.10799},
 primaryClass = {astro-ph.HE},
       adsurl = {https://ui.adsabs.harvard.edu/abs/2024ApJS..274...22E}
}

@ARTICLE{Baldwin1981,
       author = {{Baldwin}, J.~A. and {Phillips}, M.~M. and {Terlevich}, R.},
        title = "{Classification parameters for the emission-line spectra of extragalactic objects.}",
      journal = {\pasp},
         year = 1981,
       volume = {93},
        pages = {5},
          doi = {10.1086/130766},
       adsurl = {https://ui.adsabs.harvard.edu/abs/1981PASP...93....5B}
}

@ARTICLE{Firestone2025,
       author = {{Firestone}, Nicole M. and {Gawiser}, Eric and {Iyer}, Kartheik G. and {Lee}, Kyoung-Soo and {Ramakrishnan}, Vandana and {Valdes}, Francisco and others},
        title = "{ODIN: Star Formation Histories Reveal Formative Starbursts Experienced by Ly{\ensuremath{\alpha}}-emitting Galaxies at Cosmic Noon}",
      journal = {\apjl},
         year = 2025,
       volume = {986},
          eid = {L8},
        pages = {L8},
          doi = {10.3847/2041-8213/adbf8c},
archivePrefix = {arXiv},
       eprint = {2501.08568},
 primaryClass = {astro-ph.GA},
       adsurl = {https://ui.adsabs.harvard.edu/abs/2025ApJ...986L...8F}
}

@ARTICLE{Song2020,
       author = {{Song}, Hyunmi and {Seon}, Kwang-Il and {Hwang}, Ho Seong},
        title = "{Ly{\ensuremath{\alpha}} Radiative Transfer: Modeling Spectrum and Surface Brightness Profiles of Ly{\ensuremath{\alpha}}-emitting Galaxies at z = 3-6}",
      journal = {\apj},
         year = 2020,
       volume = {901},
       number = {1},
          eid = {41},
        pages = {41},
          doi = {10.3847/1538-4357/abac02},
archivePrefix = {arXiv},
       eprint = {2007.08172},
 primaryClass = {astro-ph.GA},
       adsurl = {https://ui.adsabs.harvard.edu/abs/2020ApJ...901...41S}
}

@ARTICLE{Yu2025,
       author = {{Yu}, Sangeun and {Song}, Hyunmi and {Seon}, Kwang-il},
        title = "{Ly{\ensuremath{\alpha}} Radiative Transfer Modeling for 163 MUSE Ly{\ensuremath{\alpha}}-emitting Galaxies at z = 3-6}",
      journal = {\apj},
         year = 2025,
       volume = {988},
       number = {1},
          eid = {103},
        pages = {103},
          doi = {10.3847/1538-4357/ade2da},
archivePrefix = {arXiv},
       eprint = {2506.08290},
 primaryClass = {astro-ph.GA},
       adsurl = {https://ui.adsabs.harvard.edu/abs/2025ApJ...988..103Y}
}

@ARTICLE{Chan2026,
       author = {{Chan}, Jui-Kuan and {Lan}, Ting-Wen and {Prochaska}, J. Xavier and {Saito}, Shun and {Aguilar}, J. and others},
        title = "{Unveiling Hidden Lyman Alpha Emitters in the DESI DR1 Data}",
      journal = {arXiv e-prints},
         year = 2026,
          eid = {arXiv:2605.12503},
        pages = {arXiv:2605.12503},
archivePrefix = {arXiv},
       eprint = {2605.12503},
 primaryClass = {astro-ph.GA},
       adsurl = {https://ui.adsabs.harvard.edu/abs/2026arXiv260512503C}
}

@ARTICLE{SFD98,
       author = {{Schlegel}, David J. and {Finkbeiner}, Douglas P. and {Davis}, Marc},
        title = "{Maps of Dust Infrared Emission for Use in Estimation of Reddening and Cosmic Microwave Background Radiation Foregrounds}",
      journal = {\apj},
         year = 1998,
       volume = {500},
       number = {2},
        pages = {525},
          doi = {10.1086/305772},
archivePrefix = {arXiv},
       eprint = {astro-ph/9710327},
       adsurl = {https://ui.adsabs.harvard.edu/abs/1998ApJ...500..525S}
}

@ARTICLE{Cullen2019,
       author = {{Cullen}, F. and {McLure}, R.~J. and {Dunlop}, J.~S. and {Khochfar}, S. and {Dav{\'e}}, R. and {Amor{\'\i}n}, R. and {Bolzonella}, M. and {Carnall}, A.~C. and {Castellano}, M. and {Cimatti}, A. and {Cirasuolo}, M. and {Cresci}, G. and {Fynbo}, J.~P.~U. and {Fontanot}, F. and {Gargiulo}, A. and {Garilli}, B. and {Guaita}, L. and {Hathi}, N. and {Hibon}, P. and {Mannucci}, F. and {Marchi}, F. and {McLeod}, D.~J. and {Pentericci}, L. and {Pozzetti}, L. and {Shapley}, A.~E. and {Talia}, M. and {Zamorani}, G.},
        title = "{The VANDELS survey: the stellar metallicities of star-forming galaxies at 2.5 {\ensuremath{<}} z {\ensuremath{<}} 5.0}",
      journal = {\mnras},
         year = 2019,
        month = aug,
       volume = {487},
       number = {2},
        pages = {2038},
          doi = {10.1093/mnras/stz1402},
archivePrefix = {arXiv},
       eprint = {1903.11081},
}

@ARTICLE{Chartab2024,
       author = {{Chartab}, Nima and {Newman}, Andrew B. and {Rudie}, Gwen C. and {Blanc}, Guillermo A. and {Kelson}, Daniel D.},
        title = "{LATIS: The Stellar Mass-Metallicity Relation of Star-forming Galaxies at z {\ensuremath{\sim}} 2.5}",
      journal = {\apj},
         year = 2024,
        month = jan,
       volume = {960},
       number = {1},
          eid = {73},
        pages = {73},
          doi = {10.3847/1538-4357/ad0554},
archivePrefix = {arXiv},
       eprint = {2310.12200},
}

@ARTICLE{Firestone2026,
       author = {{Firestone}, Nicole and {Gawiser}, Eric and {Iyer}, Kartheik G. and {Olsen}, Charlotte and {Basu-Zych}, Antara and {Broussard}, Adam and {Kurczynski}, Peter and {Lee}, Kyoung-Soo and {Mentuch Cooper}, Erin and {Ciardullo}, Robin and {Farrow}, Daniel J. and {Finkelstein}, Steven L. and {Gronwall}, Caryl and {Hwang}, Ho Seong and {Moon}, Byeongha and {Saito}, Shun and {Schneider}, Donald P.},
        title = "{HETDEX: Star Formation Stochasticity Diagram of Lyman Alpha Emitting Galaxies at Cosmic Noon Confirms Three Archetypes}",
      journal = {arXiv e-prints},
         year = 2026,
        month = jul,
          eid = {arXiv:2607.23062},
        pages = {arXiv:2607.23062},
archivePrefix = {arXiv},
       eprint = {2607.23062},
}

@ARTICLE{Harris2020,
       author = {{Harris}, Charles R. and {Millman}, K. Jarrod and {van der Walt}, St{\'e}fan J. and others},
        title = "{Array programming with NumPy}",
      journal = {\nat},
         year = 2020,
        month = sep,
       volume = {585},
       number = {7825},
        pages = {357-362},
          doi = {10.1038/s41586-020-2649-2},
archivePrefix = {arXiv},
       eprint = {2006.10256},
}

@ARTICLE{Hunter2007,
       author = {{Hunter}, J.~D.},
        title = "{Matplotlib: A 2D Graphics Environment}",
      journal = {Computing in Science and Engineering},
         year = 2007,
        month = may,
       volume = {9},
       number = {3},
        pages = {90-95},
          doi = {10.1109/MCSE.2007.55},
}

@ARTICLE{Silber2023,
       author = {{Silber}, Joseph Harry and {Fagrelius}, Parker and {Fanning}, Kevin and {Schubnell}, Michael and {Aguilar}, Jessica Nicole and {Ahlen}, Steven and others},
        title = "{The Robotic Multiobject Focal Plane System of the Dark Energy Spectroscopic Instrument (DESI)}",
      journal = {\aj},
         year = 2023,
        month = jan,
       volume = {165},
       number = {1},
          eid = {9},
        pages = {9},
          doi = {10.3847/1538-3881/ac9ab1},
archivePrefix = {arXiv},
       eprint = {2205.09014}
}

@ARTICLE{Ebina2026,
   author = {{Ebina}, H. and {White}, M. and {Zhou}, R. and {Dey}, A. and {Schlegel}, D. and others},
    title = "{The 3D clustering of Lyman alpha emitters measured with DESI}",
  journal = {\jcap},
     year = 2026,
   volume = {2026},
   number = {9},
      eid = {079},
    pages = {079},
      doi = {10.1088/1475-7516/2026/09/079},
   eprint = {2606.24852}
}

@ARTICLE{Reddy2016b,
   author = {{Reddy}, N.~A. and {Steidel}, C.~C. and {Pettini}, M. and {Bogosavljevi{\'c}}, M. and {Shapley}, A.~E.},
    title = "{The Connection between Reddening, Gas Covering Fraction, and the Escape of Ionizing Radiation at High Redshift}",
  journal = {\apj},
     year = 2016,
   volume = {828},
      eid = {108},
    pages = {108},
      doi = {10.3847/0004-637X/828/2/108}
}

@ARTICLE{Du2018,
   author = {{Du}, X. and {Shapley}, A.~E. and {Reddy}, N.~A. and {Jones}, T. and {Stark}, D.~P. and others},
    title = "{The Redshift Evolution of Rest-UV Spectroscopic Properties in Lyman-break Galaxies at z {\ensuremath{\sim}} 2--4}",
  journal = {\apj},
     year = 2018,
   volume = {860},
      eid = {75},
    pages = {75},
      doi = {10.3847/1538-4357/aabfcf}
}

@ARTICLE{Reddy2026AURORA,
   author = {{Reddy}, N.~A. and {Shapley}, A.~E. and {Sanders}, R.~L. and {Topping}, M.~W. and others},
    title = "{The AURORA Survey: Multiple Balmer and Paschen Emission Lines for Individual Star-forming Galaxies at z = 1.5--4.4. I. A Diversity of Nebular Attenuation Curves and Evidence for Non-unity Dust Covering Fractions}",
  journal = {\apj},
     year = 2026,
   volume = {999},
   number = {1},
      eid = {15},
    pages = {15},
      doi = {10.3847/1538-4357/ae38da},
   eprint = {2506.17396}
}

@ARTICLE{Steidel2000,
       author = {{Steidel}, Charles C. and {Adelberger}, Kurt L. and {Shapley}, Alice E. and {Pettini}, Max and {Dickinson}, Mark and {Giavalisco}, Mauro},
        title = "{Ly{\ensuremath{\alpha}} Imaging of a Proto-Cluster Region at {\ensuremath{\langle}}z{\ensuremath{\rangle}} = 3.09}",
      journal = {\apj},
         year = 2000,
       volume = {532},
       number = {1},
        pages = {170-182},
          doi = {10.1086/308568},
archivePrefix = {arXiv},
       eprint = {astro-ph/9910144}
}

@ARTICLE{Prescott2008,
       author = {{Prescott}, Moire K.~M. and {Kashikawa}, Nobunari and {Dey}, Arjun and {Matsuda}, Yuichi},
        title = "{The Overdense Environment of a Large Ly{\ensuremath{\alpha}} Nebula at z {\ensuremath{\approx}} 2.7}",
      journal = {\apjl},
         year = 2008,
       volume = {678},
       number = {2},
        pages = {L77},
          doi = {10.1086/588606},
archivePrefix = {arXiv},
       eprint = {0803.4230}
}

@ARTICLE{Prescott2009,
       author = {{Prescott}, Moire K.~M. and {Dey}, Arjun and {Jannuzi}, Buell T.},
        title = "{The Discovery of a Large Ly{\ensuremath{\alpha}}+He II Nebula at z {\ensuremath{\approx}} 1.67: A Candidate Low Metallicity Region?}",
      journal = {\apj},
         year = 2009,
       volume = {702},
       number = {1},
        pages = {554-566},
          doi = {10.1088/0004-637X/702/1/554},
archivePrefix = {arXiv},
       eprint = {0906.4785}
}

@ARTICLE{MatsudaShima1984,
       author = {{Matsuda}, Takuya and {Shima}, Eiji},
        title = "{Topology of Supercluster-Void Structure}",
      journal = {Progress of Theoretical Physics},
         year = 1984,
       volume = {71},
       number = {4},
        pages = {855-858},
          doi = {10.1143/PTP.71.855}
}

@ARTICLE{Marinoni2002,
       author = {{Marinoni}, Christian and {Davis}, Marc and {Newman}, Jeffrey A. and {Coil}, Alison L.},
        title = "{Three-dimensional Identification and Reconstruction of Galaxy Systems within Flux-limited Redshift Surveys}",
      journal = {\apj},
         year = 2002,
       volume = {580},
       number = {1},
        pages = {122-143},
          doi = {10.1086/343092},
archivePrefix = {arXiv},
       eprint = {astro-ph/0112370}
}

@ARTICLE{Cooper2005,
       author = {{Cooper}, Michael C. and {Newman}, Jeffrey A. and {Madgwick}, Darren S. and {Gerke}, Brian F. and {Yan}, Renbin and {Davis}, Marc},
        title = "{Measuring Galaxy Environments with Deep Redshift Surveys}",
      journal = {\apj},
         year = 2005,
       volume = {634},
       number = {2},
        pages = {833-848},
          doi = {10.1086/432868},
archivePrefix = {arXiv},
       eprint = {astro-ph/0506518}
}

@ARTICLE{Topping2020Individual,
       author = {{Topping}, Michael W. and {Shapley}, Alice E. and {Reddy}, Naveen A. and
         {Sanders}, Ryan L. and {Coil}, Alison L. and {Kriek}, Mariska and
         {Mobasher}, Bahram and {Siana}, Brian},
        title = "{The MOSDEF-LRIS Survey: The connection between massive stars and ionized gas in individual galaxies at z {\ensuremath{\sim}} 2}",
      journal = {\mnras},
         year = 2020,
        month = dec,
       volume = {499},
       number = {2},
        pages = {1652-1665},
          doi = {10.1093/mnras/staa2941},
archivePrefix = {arXiv},
       eprint = {2008.02282},
       adsurl = {https://ui.adsabs.harvard.edu/abs/2020MNRAS.499.1652T}
}

@ARTICLE{Reddy2022MOSDEFLRIS,
       author = {{Reddy}, Naveen A. and {Topping}, Michael W. and {Shapley}, Alice E. and
         {Steidel}, Charles C. and {Sanders}, Ryan L. and {Du}, Xinnan and others},
        title = "{The Effects of Stellar Population and Gas Covering Fraction on the Emergent Ly{\ensuremath{\alpha}} Emission of High-redshift Galaxies}",
      journal = {\apj},
         year = 2022,
        month = feb,
       volume = {926},
       number = {1},
          eid = {31},
        pages = {31},
          doi = {10.3847/1538-4357/ac3b4c},
archivePrefix = {arXiv},
       eprint = {2108.05363},
       adsurl = {https://ui.adsabs.harvard.edu/abs/2022ApJ...926...31R}
}

@ARTICLE{Reddy2023MOSDEFDensity,
       author = {{Reddy}, Naveen A. and {Sanders}, Ryan L. and {Shapley}, Alice E. and
         {Topping}, Michael W. and {Kriek}, Mariska and {Coil}, Alison L. and
         {Mobasher}, Bahram and {Siana}, Brian and {Rezaee}, Saeed},
        title = "{The Impact of Star-formation-rate Surface Density on the Electron Density and Ionization Parameter of High-redshift Galaxies}",
      journal = {\apj},
         year = 2023,
        month = jul,
       volume = {951},
       number = {1},
          eid = {56},
        pages = {56},
          doi = {10.3847/1538-4357/acd0b1},
archivePrefix = {arXiv},
       eprint = {2302.10213},
       adsurl = {https://ui.adsabs.harvard.edu/abs/2023ApJ...951...56R}
}

@misc{Puvvada2026Zenodo,
       author = {{Puvvada}, Eshwar and {Gao}, Zhuoran and {Lee}, Kyoung-Soo and {Dey}, Arjun and {Raichoor}, Anand and {Davis}, Dustin and {Ramakrishnan}, Vandana and {Ortiz}, Ashley and others},
        title = "{Data for ``ODIN: Stellar Populations in Lyman-{\ensuremath{\alpha}} Emitters---A Composite Study across Environments and Redshifts''}",
 howpublished = {Zenodo},
         year = 2026,
          doi = {10.5281/zenodo.24405715}
}
\bibliographystyle{aasjournal}

\appendix

\section{The 2D Density Maps and Redshift Distributions of Protoclusters}\label{appendix:the_other_density_maps}
\begin{figure*}[htbp]
\centering
\includegraphics[width=0.9\textwidth]{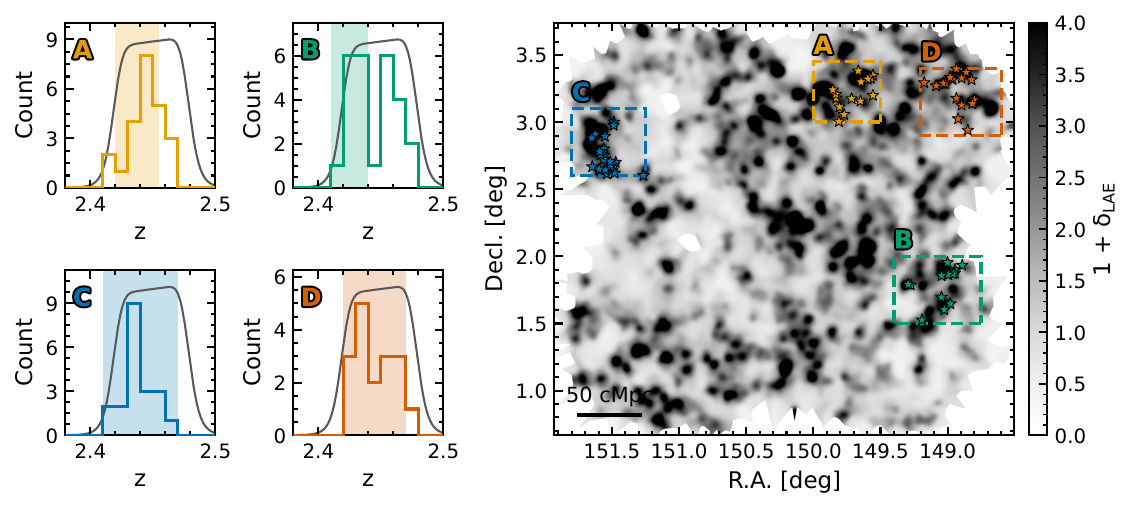}

\caption{
Same as Figure \ref{fig:N501_SDmap}, but for the COSMOS field at $z \approx 2.4$, using the N419 narrow-band sample. Four overdense sub-regions (A-D) are highlighted. Shaded regions in the redshift histograms indicate the protocluster membership window. A 50 cMpc (comoving) scale bar is shown for reference.
}
\label{fig:N419COS_SDmap}
\end{figure*}

\begin{figure*}[htbp]
\centering
\includegraphics[width=0.9\textwidth]{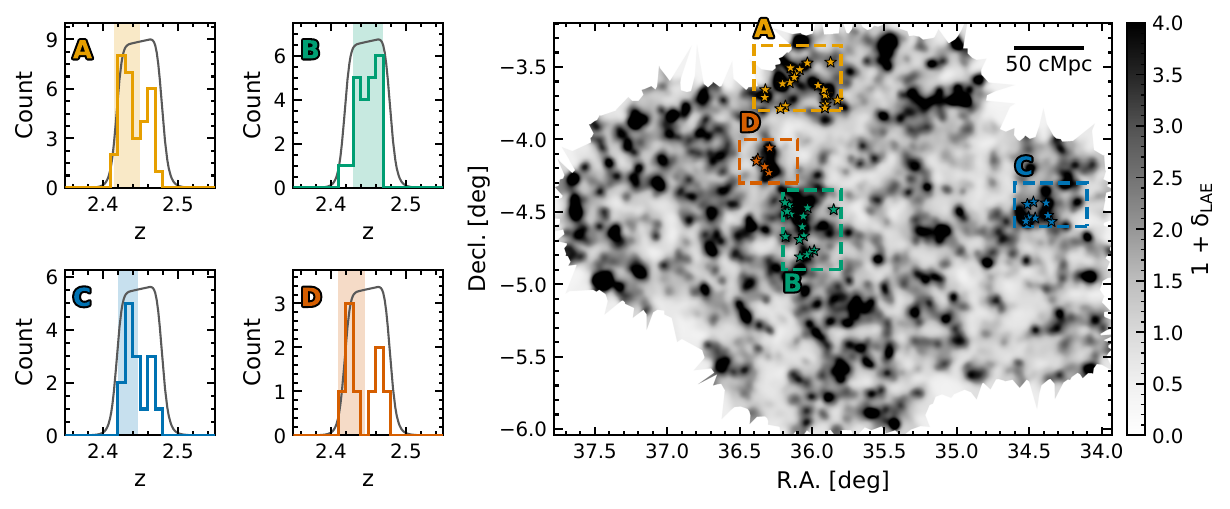}

\caption{
Same as Figure \ref{fig:N501_SDmap}, but for the XMM-LSS field at $z \approx 2.4$, using the N419 narrow-band sample. Four overdense sub-regions (A-D) are highlighted. Shaded regions in the redshift histograms indicate the protocluster membership window. A 50 cMpc (comoving) scale bar is shown for reference.
}

\label{fig:N419XMM_SDmap}
\end{figure*}

The protoclusters identified in the COSMOS/\textit{N419} and XMM-LSS/\textit{N419} samples (Figures~\ref{fig:N419COS_SDmap} and \ref{fig:N419XMM_SDmap}) were selected using the same hybrid 2D+3D procedure described in Section~\ref{sec:environment_of_LAE}. In the COSMOS/\textit{N419} sample, COSMOS-z2.4-A corresponds to a structure reported by \citet{Ortiz2026}, while COSMOS-z2.4-B, C, and D are not among their reported structures. In the XMM-LSS/\textit{N419} sample, XMM-z2.4-A is likewise reported by \citet{Ortiz2026}, and our XMM-z2.4-B and D both fall within a single structure that they designate XMM-z2.4-B, while XMM-z2.4-C is not among their structures. The systems absent from \citet{Ortiz2026} have lower projected overdensity contrast; they either lie outside the regions reconstructed in 3D or fall below the sensitivity of a reconstruction from sparse DESI sampling. Likewise, the merging of our XMM-z2.4-B and D into a single structure may reflect the limited resolution of a 3D reconstruction from sparse spectroscopy, whereas the 2D map separates the two overdensities on the sky. Our hybrid sample thus includes every structure reported by \citet{Ortiz2026} in these fields, together with several lower-contrast systems.

\section{Three-Dimensional Segmentation Method}\label{appendix:3Dmethod}

To assess the robustness of our hybrid protocluster identification, we implemented a three-dimensional segmentation technique using the 2D positions and redshifts of spectroscopically confirmed LAEs. For each field, we constructed a 3D density cube spanning RA, Dec, and redshift. We identified high-density voxels as those exceeding the 99th percentile of the overall density distribution, then grouped above-threshold voxels that touch one another (i.e., a linking length of one voxel) into distinct structures, as in source detection in astronomical images \citep{Ramakrishnan2026, Ortiz2026}. To avoid spurious detections, we required each structure to have a minimum volume of 270~cMpc$^3$ (a sphere of radius $\approx$4.0~cMpc), consistent with the expected scale of protocluster cores at $z \sim 2$-3 \citep[e.g.,][]{Chiang2013, Muldrew15}. Each segmented structure was assigned a unique label, and LAEs were matched to these structures using a maximum projected separation of $2\arcsec$ and a redshift tolerance of $\Delta z \leq 0.01$. We then cross-compared the resulting 3D-selected protocluster candidates to those obtained via our hybrid method (Section~\ref{sec:environment_of_LAE}). In both the \emph{N419} and \emph{N501} samples, we found that approximately 90\% of the LAEs selected via the hybrid approach were also recovered by the 3D segmentation, providing a strong validation of the hybrid approach.

\end{document}